%% file: main.tex
\pdfoutput=1
\documentclass[11pt]{article}
\usepackage[letterpaper,margin=1in]{geometry}
\usepackage[T1]{fontenc}
\usepackage{tabularx}
\usepackage{lmodern,amsmath,amssymb,amsthm,bm,mathtools,booktabs,longtable,graphicx,microtype,placeins}
\usepackage[ruled,vlined,linesnumbered]{algorithm2e}
\usepackage{xcolor,array,caption}
\usepackage[colorlinks=true,allcolors=blue]{hyperref}
\input{macros}

\hypersetup{
  pdftitle={\algoname: Robust and Undetectable Image Watermarking},
  pdfauthor={Syamantak Kumar, Brian Jiang, Noah Golowich, Purnamrita Sarkar}
}
\title{EigenMark: Robust and Undetectable Image Watermarking}
\author{
Syamantak Kumar\thanks{Department of Computer Science, The University of Texas at Austin,
\href{mailto:syamantak@utexas.edu}{\texttt{syamantak@utexas.edu}}}
\and Brian Jiang\thanks{Department of Computer Science, The University of Texas at Austin,
\href{mailto:bj9365@my.utexas.edu}{\texttt{bj9365@my.utexas.edu}}}
\and Noah Golowich\thanks{Department of Computer Science, The University of Texas at Austin,
\href{mailto:noah.golowich@austin.utexas.edu}{\texttt{noah.golowich@austin.utexas.edu}}}
\and Purnamrita Sarkar\thanks{Department of Statistics and Data Science, The University of Texas at Austin,
\href{mailto:purna.sarkar@austin.utexas.edu}{\texttt{purna.sarkar@austin.utexas.edu}}}
}
\date{}
\begin{document}
\hypersetup{pageanchor=false}
\pagenumbering{gobble}
\maketitle
\begin{abstract}
We study robust and computationally undetectable image
watermarking for diffusion models. Recent schemes
embed a watermark in the initial Gaussian latent and detect it by
recovering this latent via diffusion inversion, but geometric edits such as cropping and resizing an image can preserve visible image content while substantially
perturbing the recovered latent, making watermark detection
difficult. We introduce EigenMark, a watermarking scheme
that builds on the pseudorandom error-correcting code (PRC) watermark of Gunn, Zhao, and Song~\cite{prc} by embedding codewords within a
\textit{stable subspace}---a lower-dimensional subspace of the latent space that exhibits small recovery error after a wide array of image edits.

Motivated by the observation that different image edits
affect different latent directions, we analyze how
editing perturbations propagate through diffusion inversion.
Under a Gaussian data model, we show that inversion can
attenuate perturbations along directions with large data
variance. To adapt directly to the combined distortions of editing and
inversion, we learn stable subspaces from empirical latent recovery
errors by exploiting the approximate sparsity of their covariance in
the Fourier basis. EigenMark embeds a PRC codeword only in the signs
of this learned subspace while leaving the orthogonal subspace as untouched Gaussian noise. Under a Gaussian
recovery-error model with unequal coordinate error variances, we prove
that restricting the PRC to lower-error coordinates can achieve
detection probability tending to~$1$, whereas watermarking all latent
coordinates has asymptotic detection power no better than its
false-positive rate. Our construction preserves the marginal distribution of generated images (distortion-freeness) and inherits computational undetectability
under the PRC security assumptions.

We compare EigenMark against commonly used watermarking
algorithms and demonstrate substantial improvements in
robustness while maintaining comparable image quality and keeping key-free classifiers near chance. Across 16 edits (at a $1\%$ false-positive rate), the average true-positive rate improves over the watermark of Gunn et~al.\ from
66.6\% to 95.0\% on Microsoft Common Objects in Context
(MS-COCO)~\cite{coco} and from 67.3\% to 96.3\% on
Stable Diffusion Prompts~\cite{sdp}.

\end{abstract}
\thispagestyle{empty}
\clearpage
\tableofcontents
\thispagestyle{empty}
\clearpage
\pagenumbering{arabic}
\hypersetup{pageanchor=true}
\input{paper_sections/introduction}
\input{paper_sections/preliminaries}
\input{paper_sections/main_results}

\input{paper_sections/experiments}

\input{paper_sections/conclusion}
\section*{Acknowledgements}
We are grateful to Sam Gunn for helpful discussions and for sharing his insights. SK received support from the Amazon AI PhD Fellowship. PS is grateful for NSF grants 2217069 and CCF-2505865.

\section*{AI Use Statement}
We used generative AI tools to assist with the analysis, experiments,
and writing of this paper. The authors take full responsibility for its contents.
\clearpage
\begingroup
\small
\bibliographystyle{alpha}
\bibliography{references}
\endgroup
\clearpage\appendix
\input{paper_sections/additional_preliminaries}
\input{paper_sections/gaussian_inversion_appendix}
\input{paper_sections/gaussian_prc_appendix}
\input{paper_sections/basis_estimation_appendix}

\input{paper_sections/rank_calibration}
\input{paper_sections/computational_guarantee}
\input{paper_sections/implementation_details}
\input{paper_sections/experimental_details}
\input{paper_sections/additional_experiments}

\input{paper_sections/related_work_appendix}
\end{document}

%% file: macros.tex
\input{tian_notation}
\newcommand{\vxi}{\bm\xi}

\newcommand{\msig}{\bm{\Sigma}}
\newcommand{\mSigma}{\msig}
\newcommand{\E}{\mathbb E}\newcommand{\Prob}{\mathbb P}
\newcommand{\Normal}{\mathcal N}
\newcommand{\imagunit}{\mathrm{i}}
\newcommand{\signagree}{\chi}
\newcommand{\scoreestimate}{\widehat{\vs}}
\newcommand{\wmkey}{\mathsf{K}}
\newcommand{\wmkeyval}{\mathsf{sk}}
\newcommand{\WMKeyGen}{\mathsf{KeyGen}}
\newcommand{\WMSample}{\mathsf{Sample}}
\newcommand{\WMDetect}{\mathsf{Detect}}
\newcommand{\algoname}{\ensuremath{\mathsf{EigenMark}}}
\newcommand{\GZSPRC}{\mbox{GZS-PRC}}
\newcommand{\WMScore}{\mathsf{Score}}

\newcommand{\Law}{\mathcal{L}}
\newcommand{\defeq}{\coloneqq}
\newcommand{\eqdist}{\overset{\mathrm d}{=}}
\DeclareMathOperator{\Unif}{Unif}
\newcommand{\Gen}{G_p}\newcommand{\Rec}{\mathsf{Inv}}

\DeclareMathOperator{\sgn}{sign}\DeclareMathOperator{\Cov}{Cov}
\DeclareMathOperator{\diag}{diag}\DeclareMathOperator{\erf}{erf}
\newtheorem{theorem}{Theorem}
\newtheorem{proposition}[theorem]{Proposition}
\newtheorem{lemma}[theorem]{Lemma}
\newtheorem{corollary}[theorem]{Corollary}
\theoremstyle{definition}
\newtheorem{definition}{Definition}
\newtheorem{model}{Model}

\newtheorem{assumption}{Assumption}
\SetKwInput{KwInput}{Input}\SetKwInput{KwOutput}{Output}

\newcommand{\vdelta}{\bm\delta}

\newcommand{\vmu}{\bm\mu}

\DeclareMathOperator{\Var}{Var}

\theoremstyle{remark}

\newcommand{\sigmalow}{\sigma_{\mathrm{low}}}
\newcommand{\sigmahigh}{\sigma_{\mathrm{high}}}
\newcommand{\sigmadetect}{\sigma_{\mathrm{detect}}}
\newcommand{\sigmadetectcoord}[1]{\sigma_{\mathrm{detect},#1}}

\newcommand{\PRC}{\mathsf{PRC}}
\newcommand{\PRCKeyGen}{\PRC.\mathsf{KeyGen}}
\newcommand{\PRCEncode}{\PRC.\mathsf{Encode}}
\newcommand{\PRCDetect}{\PRC.\mathsf{Detect}}
\newcommand{\prcotp}{\mathsf{otp}}
\newcommand{\atanh}{\operatorname{atanh}}

%% file: tian_notation.tex
\newcommand{\R}{\mathbb{R}}
\newcommand{\C}{\mathbb{C}}

\newcommand{\Id}{\mathbf{I}}
\newcommand{\zeros}{\mathbf{0}}
\newcommand{\ones}{\mathbf{1}}
\newcommand{\ma}{{\mathbf{A}}}
\newcommand{\mb}{{\mathbf{B}}}
\newcommand{\mc}{{\mathbf{C}}}
\newcommand{\md}{{\mathbf{D}}}

\newcommand{\mf}{{\mathbf{F}}}

\newcommand{\mm}{{\mathbf{M}}}

\renewcommand{\mp}{{\mathbf{P}}}
\newcommand{\mq}{{\mathbf{Q}}}
\newcommand{\mr}{{\mathbf{R}}}

\newcommand{\muu}{{\mathbf{U}}}

\newcommand{\mx}{{\mathbf{X}}}

\newcommand{\vc}{{\mathbf{c}}}

\newcommand{\ve}{{\mathbf{e}}}

\newcommand{\vh}{{\mathbf{h}}}

\newcommand{\vs}{{\mathbf{s}}}

\newcommand{\vu}{{\mathbf{u}}}
\newcommand{\vv}{{\mathbf{v}}}

\newcommand{\vx}{{\mathbf{x}}}
\newcommand{\vy}{{\mathbf{y}}}
\newcommand{\vz}{{\mathbf{z}}}
\newcommand{\calT}{{\mathcal{T}}}
\newcommand{\calH}{{\mathcal{H}}}
\newcommand{\calD}{{\mathcal{D}}}
\newcommand{\calO}{{\mathcal{O}}}

\newcommand{\normtwo}[1]{\left\lVert#1\right\rVert_2}

\newcommand{\normF}[1]{\left\lVert#1\right\rVert_{\mathrm{F}}}

\DeclareMathOperator{\Tr}{Tr}

%% file: paper_sections/introduction.tex
\section{Introduction}\label{sec:intro}
Recent advances in diffusion models have brought us to a point where the ability to generate highly realistic images can almost be taken for granted. It has also made establishing provenance or origin of an image crucially important~\cite{ldm,nisttransparency}. Watermarking offers a way to establish the provenance of generated
images by embedding a signal that can subsequently be detected
from the image itself, complementing provenance records and passive detection~\cite{nisttransparency,universaldetection}. The widespread deployment of watermarking systems such as Google's
SynthID~\cite{synthidimage}, together with emerging regulatory
requirements for identifying AI-generated content~\cite{euaiact},
underscores the need for reliable watermarking methods.

In this paper, we build an image watermarking algorithm which has the three following desirable properties. A watermarking algorithm has two main parts, one part is encoding the watermark and the second is detecting it. Images routinely undergo edits like compression, cropping, change of brightness, etc. So \emph{robustness} requires that detection survive a specified class of transformations while controlling false positives~\cite{cox1997,waves}. Embedding a watermark should also preserve generation quality and diversity. We therefore seek \emph{distortion-free watermarks}, for which
the marginal distribution of the generated image, averaged over
the random key, remains unchanged for any given prompt~\cite{shade}.
A complementary property is \emph{computational
undetectability}, which requires that no computationally efficient
adversary without access to the secret key can distinguish
watermarked outputs from unwatermarked outputs, even when observing
many generated images~\cite{prc}.\footnote{Although the pseudorandom error-correcting code construction~\cite{prccodes} underlying the watermark of Gunn, Zhao, and Song~\cite{prc} can achieve asymptotic computational undetectability with suitable parameters (namely, when the secret key uses parity checks of super-constant sparsity), their practical instantiation chooses keys with constant sparsity $t=3$ to favor robustness. This choice of key technically admits a polynomial-time distinguishing attack; we discuss this issue further below.}

Gunn, Zhao, and Song~\cite{prc} introduced the first computationally
undetectable image watermark using  pseudorandom
error-correcting codes (PRCs)~\cite{prccodes}. Their construction
embeds a PRC codeword in the signs of the initial Gaussian latent
$\vz\sim\Normal(\zeros,\Id_d)$ from which a diffusion model generates
an image. Detection of the watermark uses \emph{diffusion inversion}, which approximately
reverses the generation process to recover an estimate $\widehat\vz$
of the initial latent from the observed image. The PRC detector
then tests this recovered latent for the watermark.
Their construction withstands many attacks, but Francati et~al.~\cite{codinglimits} show that geometric edits such as crop-resize (cropping part of an image and resizing it back to its original dimensions)
can preserve visible content while disrupting the recovered signs.

There are well-known alternative watermarking schemes which have stronger detection rates for crop-resize type attacks. For example, Tree-Ring~\cite{tree} embeds concentric ring patterns in the
Fourier transform of the initial diffusion latent and detects
them after recovering the latent through diffusion inversion. RingID~\cite{ring} extends Tree-Ring by embedding ring patterns
and Gaussian noise patterns in different channels of the initial
latent. Together, these patterns improve robustness to image edits and
help identify which registered watermark key was used. However, these methods are not distortion free, i.e., they change the marginal distribution of the generated image. Our experiments show that simple classifiers can distinguish
images carrying these watermarks from unwatermarked images
using representations of the recovered latent, even \textit{without
access to the watermark key.}

Therefore, the challenge is to extend robustness while retaining the distributional and computational undetectability guarantees. This leads to our central question:
\begin{center}
\emph{Can we design a distortion-free image watermark that is robust to a broad class of edits and computationally undetectable without the secret key?}
\end{center}

Prior work suggests that low-frequency watermark patterns, which embed signals in the slowly varying, coarse-scale frequency components of an image rather than in fine-grained local details,
are
often more resilient to certain image edits than high-frequency
patterns~\cite{cox1997,vine}. This motivates us to ask whether
\textit{restricting watermark embedding and detection to a suitable
subspace} can improve robustness.

\subsection{Our contributions}
\hspace*{1em}\textbf{Learning stable watermark subspaces.}
We introduce \algoname{}, which embeds a PRC codeword in a low-error orthonormal subspace of the initial Gaussian latent rather than across all $d$ coordinates. Concretely, given a suite of image edits, we measure the latent recovery errors $\widehat\vz-\vz$ after editing and diffusion inversion on training images, estimate their second-moment matrix in the Fourier basis, and take its bottom eigenvectors as a \textit{stable subspace} of directions least distorted by editing and inversion. We then select the subspace dimension $s$ on validation data to balance code length against coordinate reliability. To generate a watermarked image, \algoname{} replaces only the signs of the initial latent's $s$ coordinates in this subspace with a length-$s$ PRC codeword while leaving the orthogonal component as independent Gaussian noise; at detection time, it inverts the image, projects the recovered latent onto the same subspace, and runs the PRC detector. Because the subspace is fixed independently of the secret key and the orthogonal coordinates remain untouched, the initial latent retains its exact standard Gaussian distribution, preserving distortion-freeness and the PRC's computational undetectability while concentrating the watermark in reliably recovered directions.\footnote{Our experiments use parity-check sparsity \(t=3\) to favor
robustness. Gunn et al.~\cite[Appendix~C.3]{prc}
discuss the limits of concrete undetectability at this setting, and
Wang et al.~\cite{prccryptanalysis} analyze the concrete security
of LDPC-based PRCs.}

\textbf{Detection in reliable coordinates. }
Restricting the watermark to a subspace leaves fewer latent coordinates available to carry the PRC codeword, raising the question of whether using fewer, more reliable coordinates improves detection over watermarking all coordinates. To analyze this tradeoff, we study the watermark detector of Gunn, Zhao, and Song~\cite{prc} under a simple Gaussian recovery-error model in which each coordinate of $\widehat\vz$ equals the corresponding coordinate of $\vz$ plus independent Gaussian noise. When all coordinates have the same noise variance, we establish conditions under which the detector identifies watermarked images with probability tending to~$1$ as the dimension grows (Theorem~\ref{type2:thm:iso}). When coordinates have unequal noise variances, we show that coordinate reliability can outweigh using more coordinates: there is a regime in which embedding the watermark only in the lower-noise coordinates achieves detection probability tending to~$1$, whereas watermarking all coordinates has detection probability converging to its false-positive rate on unwatermarked images (Theorem~\ref{type2:thm:separation}).

\textbf{Empirical robustness and distinguishability. }
Across 16 image edits,
\algoname{}
improves mean detection over the watermark of Gunn, Zhao, and Song~\cite{prc}
from $66.6\%$ to $95.0\%$ on MS-COCO and from $67.3\%$ to
$96.3\%$ on SDP, at thresholds targeting a $1\%$ false-positive
rate. The gains are particularly pronounced under geometric
transformations. Our construction maintains comparable image
quality, while classifiers trained to distinguish watermarked
from unwatermarked images without access to the secret key
perform near chance.

\subsection{Related work}
Other notable image watermarking methods include Gaussian Shading
and Gaussian Shading++~\cite{shade,shadepp}, which embed watermarks
directly in the original latent coordinates.
GaussMarker~\cite{gaussmarker} combines spatial and Fourier
watermarks with a learned latent restorer.
SERUM~\cite{serum} mixes a watermark pattern into the initial
noise and trains an image-level detector, while
DiffMark~\cite{diffmark} injects learned perturbations during
late denoising and extracts watermarks without diffusion inversion.
Shallow Diffuse~\cite{shallowdiffuse} exploits the approximate
low-rank structure of the Jacobian of the posterior mean predictor
to embed Fourier watermarks at intermediate diffusion timesteps
while preserving image consistency.
The latter four methods target robustness to image transformations
but do not establish exact distribution preservation or
computational undetectability.

Our construction builds on PRC watermarks~\cite{prccodes,prc}
and frequency-based embedding~\cite{cox1997,tree,ring,sfw}.
While the former provide formal security guarantees, they remain
vulnerable to certain geometric transformations; the latter
offer improved geometric robustness but do not establish
computational undetectability.

Our approach seeks to combine these complementary strengths
by learning stable subspaces for PRC-based watermarking.
Unlike Shallow Diffuse, which exploits the insensitivity of the
posterior mean predictor to watermark perturbations, we learn
watermark directions from recovery errors induced jointly by
image editing and diffusion inversion, and select their number using parity-check survival
on validation data.
The construction leaves the diffusion process unchanged, preserves
the marginal latent distribution, and retains computational
undetectability under the PRC security assumptions.
Appendix~\ref{app:related-work} compares the embedding,
distributional, and robustness objectives in more detail.

%% file: paper_sections/preliminaries.tex
\section{Preliminaries and notation}\label{sec:preliminaries}

\paragraph{Notation.}
We use bold lowercase letters for vectors and bold uppercase letters
for matrices, retaining boldface for entries such as $\vx_j$ and
$\ma_{ij}$. For integers $a\le b$ and $n\ge1$, write
$[a,b]\defeq\{a,a+1,\ldots,b\}$ and $[n]\defeq[1,n]$.
We write $\zeros$ for a zero vector or matrix of the required dimensions
and $\Id_d$ for the $d$-dimensional identity matrix. For $J\subseteq[d]$,
$\ones_J$ is its indicator vector. For an event $E$, $\ones\{E\}$
equals one if $E$ holds and zero otherwise.

We write $\normtwo{\cdot}$ and $\normF{\cdot}$ for the Euclidean and
Frobenius norms, respectively, and $\Tr$ for the trace. For
$\vx\in\R^d$, $\diag(\vx)\in\R^{d\times d}$ has diagonal entries
$\vx_1,\ldots,\vx_d$ and zero off-diagonal entries; we also write
$\diag(\vx_1,\ldots,\vx_d)$ for this matrix. For $\vx,\vy\in\R^d$,
the entrywise product and absolute value are defined by
$(\vx\odot\vy)_j\defeq\vx_j\vy_j$ and
$(|\vx|)_j\defeq|\vx_j|$ for $j\in[d]$, with the same conventions
for matrices. We write $\ma\succ0$ when $\ma$ is symmetric positive
definite. In this case, $\ma^{1/2}$ is its symmetric positive definite
square root and $\ma^{-1/2}\defeq(\ma^{1/2})^{-1}$.

We use $\Prob$, $\E$, $\Var$, and $\Cov$ for probability, expectation,
variance, and covariance, respectively, and $\Law(X)$ for the
distribution of $X$. Equality and convergence in distribution are
denoted by $\eqdist$ and $\Rightarrow$. The Gaussian distribution
$\Normal(\vmu,\mSigma)$ has mean $\vmu$ and covariance $\mSigma$,
and $\Phi$ is the standard normal distribution function. Noise
standard deviations are denoted by $\sigma$ and variances by
$\sigma^2$. For a finite set $A$, $\Unif(A)$ is the uniform
distribution on $A$.

For $x\in\R$, the sign and error functions are
\[
\sgn(x)\defeq\begin{cases}
    1,&x>0,\\
    0,&x=0,\\
    -1,&x<0,
\end{cases}
\qquad
\erf(x)\defeq\frac{2}{\sqrt{\pi}}\int_0^x e^{-t^2}\,dt.
\]
The inverse hyperbolic tangent is
$\atanh(x)\defeq\frac12\log\frac{1+x}{1-x}$ for $|x|<1$.
The imaginary unit is $\imagunit$, with $\imagunit^2=-1$,
and complex conjugation is defined by
$\overline{a+b\imagunit}\defeq a-b\imagunit$ for $a,b\in\R$.
Logarithms are natural unless a base is displayed. For positive
sequences, $a_n\sim b_n$ means $a_n/b_n\to1$, while $a_n\asymp b_n$
means that this ratio is bounded above and below by positive constants
for all sufficiently large $n$.

\subsection{Diffusion generation and inversion}\label{sec:diffusion}

Diffusion models generate samples by learning to reverse
a process that gradually corrupts data with Gaussian noise.
We consider variance-preserving diffusion,
where a datapoint $\vx_0\in\R^d$ is corrupted at time
$t\in[0,1)$ according to 
$\vx_t\mid\vx_0
\sim\Normal(\sqrt{\alpha_t}\vx_0,(1-\alpha_t)\Id_d),
$
 with noise schedule
$\alpha_t\defeq\exp(-\int_0^t\beta_u\,du)$
for a noise rate $\beta_t\geq0$.
We have $\alpha_0=1$ and $\dot\alpha_t=-\beta_t\alpha_t$,
and assume $\alpha_t\to0$ as $t\to1$, so that the
terminal distribution is standard Gaussian. 

Let $\varphi_t$ denote the marginal density of $\vx_t$
and let $\vs(\vx,t)\defeq\nabla_{\vx}\log\varphi_t(\vx)$
be its \emph{score function}. Diffusion models learn an
approximation $\scoreestimate(\vx,t)$ to this score,
which allows us to generate samples deterministically
using the probability-flow ODE~\cite{probabilityflow,ddim}
\begin{equation}\label{eq:diffusionode}
    \frac{d\vx_t}{dt}
    =\vv_\theta(\vx_t,t)
    =-\frac{\beta_t}{2}
    \bigl(\vx_t+\scoreestimate(\vx_t,t)\bigr),
    \qquad t\in[0,1).
\end{equation}
Generation integrates this ODE from $t=1$ to $t=0$, mapping
a Gaussian latent $\vz=\vx_1\sim\Normal(\zeros,\Id_d)$ to
a data point $\vx_0$. \emph{Diffusion inversion} integrates
the same ODE from $t=0$ to $t=1$ to recover the latent.

Latent diffusion models such as Stable Diffusion operate
in the latent space of a variational autoencoder
(VAE)~\cite{ldm}. In our Stable Diffusion~2.1 configuration,
a $512\times512$ image has a data latent $\vx_0$ with four
$64\times64$ channels, so $d=16{,}384$.
For a fixed sampler and prompt $p$,
let $\Gen$ denote the generation map, consisting of
diffusion sampling followed by VAE decoding, and let
$\Rec$ denote the recovery map, consisting of VAE
encoding followed by diffusion inversion.

Given an image generated from $\vz$ and subsequently
subjected to a transformation $T$, we define the
recovered latent and recovery error as
\begin{equation}\label{eq:recoverychannel}
    \widehat\vz(T)\defeq\Rec(T(\Gen(\vz))),
    \qquad
    \vxi(T)\defeq\widehat\vz(T)-\vz.
\end{equation}
We omit the argument $T$ when the transformation is
clear from context. Note that even for the identity
transformation, $\Rec(\Gen(\vz))$ need not equal $\vz$
due to imperfect VAE reconstruction and errors arising from discretization of the probability-flow ODE.

\subsection{Subspaces and Fourier bases}\label{sec:bases}

Let $\muu\in\R^{d\times s}$ be an orthonormal basis
for an $s$-dimensional subspace of $\R^d$, and let
$\mp\defeq\muu\muu^\top$ be the corresponding
orthogonal projector. We can decompose any latent
$\vz\in\R^d$ as
\[
    \vz=\muu(\muu^\top\vz)+(\Id_d-\mp)\vz,
\]
where $\muu^\top\vz$ gives its coordinates in the
subspace. When $\vz\sim\Normal(\zeros,\Id_d)$,
these coordinates are distributed as
$\Normal(\zeros,\Id_s)$ independently of the
orthogonal component $(\Id_d-\mp)\vz$.

For image latents, we consider subspaces
constructed from Fourier directions. Let
$\mq\in\R^{d\times d}$ denote the real
discrete Fourier transform applied separately to each latent
channel (Appendix~\ref{app:fourier}).
We refer to subspaces spanned by subsets of the columns
of $\mq^\top$ as \emph{Fourier subspaces}.
In Section~\ref{sec:learn-subspace}, we learn more general
subspaces by allowing linear combinations of Fourier
basis vectors.

\subsection{Watermarking schemes and their properties}
\label{sec:properties}

A watermarking scheme consists of three algorithms:
a key-generation algorithm $\WMKeyGen(1^\lambda)$,
which samples a secret key $\wmkey$ at security parameter
$\lambda$; for a realized key $\wmkeyval$, a watermarked generator
$\WMSample_{\wmkeyval}(p)$, which generates an image
given a prompt $p$; and a
detector $\WMDetect_{\wmkeyval}(I)\in\{0,1\}$, which
tests whether an image $I$ contains the watermark.
We consider \emph{zero-bit watermarks}, which encode
no additional message. We remark that, as is standard~\cite{undetectablelm},
the same secret key is used across generations, with fresh sampling randomness for each generation.

Let $P_p\defeq\mathcal L(\Gen(\vz))$, where
$\vz\sim\Normal(\zeros,\Id_d)$, denote the distribution
of un-watermarked images generated from prompt $p$.
We seek the following three properties.

\textbf{Robustness. }
For a fixed prompt $p$, secret key $\wmkeyval$, and
image transformation $T$, we define the detection power
\[
    \pi_{p,\wmkeyval}(T)\defeq
    \Pr\bigl(
    \WMDetect_{\wmkeyval}(T(\WMSample_{\wmkeyval}(p)))=1
    \bigr),
\]
where the probability is over generation, transformation,
and detector randomness. Let $P_0$ denote a specified null distribution of
un-watermarked images, for example, the distribution
obtained by sampling a prompt $p$, drawing an image
from $P_p$, and applying an image transformation
(possibly the identity). We seek high detection power across transformations
of interest while controlling the false-positive rate under $P_0$:
\begin{equation}\label{eq:false-positive-def}
    \Pr_{I\sim P_0}
    \bigl(\WMDetect_{\wmkeyval}(I)=1\bigr)
    \leq \alpha.
\end{equation}
We note that cryptographic PRC constructions~\cite{prc,prccodes} also satisfy the stronger per-image soundness guarantee $\Pr_{\wmkey}(\WMDetect_{\wmkey}(I)=1)\le\alpha$ for any fixed image~$I$ (over the randomness of $\wmkey$) when using the theoretical threshold $\tau=\sqrt{\log(1/\alpha)}$; \algoname{} inherits this guarantee directly because the learned subspace $\muu$ is fixed independently of $\wmkey$. In our experiments, we instead calibrate $\tau$ empirically under~$P_0$ as in~\eqref{eq:false-positive-def} (Algorithm~\ref{alg:subspace-watermark} and Appendix~\ref{app:rank-calibration}) to compare all methods at a matched false-positive rate.

\textbf{Distortion-freeness. }A watermark is distortion-free if embedding the
watermark does not change the distribution of
generated images. That is, for every prompt $p$,
$
\WMSample_\wmkey(p)\eqdist P_p,
$ 
where the distribution is taken over key generation
and sampling randomness.

\textbf{Computational undetectability. }
A watermark is computationally undetectable if no
probabilistic polynomial-time adversary without access
to the secret key can distinguish watermarked from
un-watermarked generations with non-negligible
advantage, even when allowed polynomially many
adaptively chosen prompts under the same key.
Appendix~\ref{app:watermark-properties} gives the
formal definition.

\subsection{PRC-based watermarking}\label{sec:prc-prelim}

A key ingredient in obtaining watermarking schemes with robustness and computational undetectability is \emph{pseudorandom error-correcting codes (PRCs)}. A PRC~\cite{prccodes} is a keyed coding scheme whose codewords in $\{-1,+1\}^d$ are computationally indistinguishable from uniformly random sign vectors without the secret key, yet can still be reliably detected by the key holder after substantial coordinatewise corruption. We build on the zero-bit low-density parity-check (LDPC) PRC construction of Christ and Gunn~\cite{prccodes} and Gunn et~al.~\cite{prc}, to which we refer for full details.

\paragraph{Watermark embedding.}

Gunn et~al.~\cite{prc} embed a PRC codeword in the signs
of all $d$ coordinates of the initial Gaussian latent, replacing the signs of $\vz\sim\Normal(\zeros,\Id_d)$ with a codeword $\vc\in\{-1,+1\}^d$ while retaining the magnitudes $|\vz|$.   Here $|\vz|$ denotes a vector where every element has the magnitude of the corresponding element of $\vz$.
 At a high level, the LDPC PRC uses secret sparse parity checks to create a statistical signal that only the key holder can verify, a secret one-time pad to randomize these checks so that each individual codeword is uniformly distributed (yielding distortion-freeness), and random encoding noise so that observing many codewords under the same key does not reveal the parity structure (yielding computational undetectability).
Concretely, the secret key $\wmkeyval$ specifies
parity-check supports $H_\ell\subseteq[d], \ell\in [r]$, and one-time
pad bits $\prcotp_i\in\{0,1\}$ for $i\in[d]$.
To generate a codeword, the encoder first draws a random noiseless vector $\vu\in\{-1,+1\}^d$ satisfying the parity constraint $\prod_{i\in H_\ell}\vu_i=1$ for every $H_\ell$. It then introduces independent encoding flips of rate $\eta\in(0,1/2)$---independently negating each entry $\vu_i$ with probability $\eta$---and applies the one-time pad by multiplying each entry $i$ by $(1-2\prcotp_i)\in\{-1,+1\}$ to form $\vc\in\{-1,+1\}^d$. Under this model,  removing the one-time pad leaves $\prod_{i\in H_\ell}\vu_i=1$ times the product of the independent sign flips on $H_\ell$, giving
\[
    \E\!\left[
    \prod_{i\in H_\ell}(1-2\prcotp_i)\vc_i
    \,\middle|\,\wmkeyval
    \right]
    =(1-2\eta)^{|H_\ell|}>0,
\]
whereas uniform signs give expectation zero.
The fact that zero-centered Gaussians are symmetric when their sign is flipped ensures that embedding uniformly random signs yields distortion-free watermarks.

\paragraph{Watermark detection.}
Given an image $I$, we first recover its latent $\vy\defeq\Rec(I)\in\R^d$. (In our subspace construction in Section~\ref{sec:main-results}, we instead apply the same detector to the projected coordinates $\vy\defeq\muu^\top\Rec(I)$.) The PRC detector of Gunn et~al.~\cite{prc} assigns each coordinate the \emph{soft decision}
\begin{equation}\label{eq:working-confidence}
    h_{\sigmadetect}(y)
    \defeq \erf\!\left(
        \frac{y}{\sqrt{2\sigmadetect^2(1+\sigmadetect^2)}}
    \right),
\end{equation}
where $\sigmadetect>0$ is the assumed recovery error standard deviation. Under the scalar Gaussian model $Y=X+\epsilon$, with independent $X\sim\Normal(0,1)$ and $\epsilon\sim\Normal(0,\sigma^2)$, the soft decision (when $\sigmadetect=\sigma$) is simply the posterior expected sign $h_\sigma(y)=\E[\sgn(X)\mid Y=y]$.

To aggregate evidence across the family $\calH\defeq \{H_\ell\}$ of parity-check supports, the detector computes
\begin{equation}\label{eq:prelim-stat}
    q_H\defeq \prod_{i\in H}
    (1-2\eta)(1-2\prcotp_i)
    h_{\sigmadetect}(\vy_i),
    \qquad
    S\defeq \frac{\sum_{H\in\calH}\atanh(q_H)}
    {\sqrt{2\sum_{H\in\calH}\atanh(q_H)^2}}.
\end{equation}
Here $\atanh(q)\defeq\frac12\log\frac{1+q}{1-q}$ converts each check's parity estimate $q_H\in(-1,1)$ into a log-odds score that emphasizes higher-confidence checks before normalizing their sum; thresholding the resulting statistic $S$ provably controls the false-positive rate while detecting watermarked inputs with probability tending to~$1$ under Gaussian recovery error (Theorem~\ref{type2:thm:iso} and Appendix~\ref{app:gaussian-prc}; see also~\cite{prc}).
The detector declares the image watermarked when $S>\tau$, where $\tau$ is a  detection threshold (summarized in Algorithm~\ref{alg:gzs-detector}). In our experiments, we calibrate $\tau$ using separate un-watermarked images (Algorithm~\ref{alg:subspace-watermark}; see also Appendix~\ref{app:rank-calibration}).

\begin{algorithm}[htbp]
\DontPrintSemicolon
\caption{Original PRC detector of Gunn et~al.~\cite{prc}, $\PRCDetect_{\wmkeyval}(\vy;\sigmadetect,\tau)$}\label{alg:gzs-detector}
\KwInput{Secret key $\wmkeyval=(\calH,\prcotp,\eta)$ specifying parity-check supports $\calH=\{H_\ell\}$ on $[n]$, one-time pad $\prcotp\in\{0,1\}^n$, and encoding flip rate $\eta\in(0,1/2)$; recovered latent coordinates $\vy\in\R^n$ (e.g., $\vy=\Rec(I)\in\R^d$ for an image $I$); assumed recovery error standard deviation $\sigmadetect>0$; detection threshold $\tau>0$.}
\KwOutput{Detection decision $\in\{0,1\}$ ($1$ if watermarked, $0$ otherwise).}
\For{$i\in[n]$}{
    $h_i \leftarrow \erf\!\left(\dfrac{\vy_i}{\sqrt{2\sigmadetect^2(1+\sigmadetect^2)}}\right)$\tcp*[r]{Soft decision \eqref{eq:working-confidence}}
}
\For{$H\in\calH$}{
    $q_H \leftarrow \prod_{i\in H}(1-2\eta)(1-2\prcotp_i)h_i$\tcp*[r]{Parity estimate \eqref{eq:prelim-stat}}
}
$S \leftarrow \dfrac{\sum_{H\in\calH}\atanh(q_H)}{\sqrt{2\sum_{H\in\calH}\atanh(q_H)^2}}$\tcp*[r]{Standardized test statistic \eqref{eq:prelim-stat}}
\KwRet{$\ones\{S>\tau\}$}\;
\end{algorithm}

Because recovery error varies substantially across coordinates in practice, our implementation generalizes \eqref{eq:working-confidence}-\eqref{eq:prelim-stat} by using a separate assumed error variance $\sigmadetectcoord{i}^2$ for each coordinate~$i$ rather than a single global value $\sigmadetect^2$. Specifically, we set $\sigmadetectcoord{i}^2$ to the empirical mean squared recovery error in coordinate~$i$ (averaging squared coordinate errors without subtracting the sample mean, so that any systematic recovery bias is accounted for alongside variance), computed over edited un-watermarked images. To prevent data leakage, these variances are estimated on a dedicated set of un-watermarked images that is disjoint from the datasets used to learn the subspace and select its dimension (Sections~\ref{sec:learn-subspace}--\ref{sec:dimension}), to calibrate the detection threshold $\tau$ (Algorithm~\ref{alg:subspace-watermark}), and to evaluate test performance. We write $\WMScore_{\wmkeyval}(\vy)$ for the resulting statistic $S$ in \eqref{eq:prelim-stat} when coordinate~$i$ uses the soft decision $h_{\sigmadetectcoord{i}}(\vy_i)$:
\begin{equation}\label{eq:wmscore}
    \WMScore_{\wmkeyval}(\vy)
    \defeq \frac{\sum_{H\in\calH}\atanh(q_H)}{\sqrt{2\sum_{H\in\calH}\atanh(q_H)^2}},
    \qquad
    q_H \defeq \prod_{i\in H}(1-2\eta)(1-2\prcotp_i)h_{\sigmadetectcoord{i}}(\vy_i).
\end{equation}%

%% file: paper_sections/main_results.tex
\section{Main results}\label{sec:main-results}
This section develops our watermarking scheme in three parts.
First, given a subspace, we describe how to embed a PRC
codeword in its coordinates while preserving the distributional
and computational undetectability guarantees of PRC
watermarking (Section~\ref{sec:embed}).

Second, we provide a theoretical motivation for subspace
embedding. We analyze how diffusion inversion propagates
editing perturbations and identify conditions under which
certain directions are more reliably recovered
(Section~\ref{sec:frequency}). Under an anisotropic Gaussian recovery-error model,
we establish a regime in which embedding a PRC only
in coordinates with low recovery-error variance yields
detection power tending to one, whereas the
full-dimensional PRC detector of Gunn et~al.~\cite{prc}
asymptotically has no power beyond its false-positive
rate (Section~\ref{sec:prc-theory}).

Finally, motivated by these results, we develop a method inspired by high-dimensional covariance estimation 
for learning stable watermark directions from recovery
errors (Section~\ref{sec:learn-subspace}) and selecting
the subspace dimension by balancing code length against
parity-check survival (Section~\ref{sec:dimension}).
Algorithm~\ref{alg:subspace-watermark} summarizes
the resulting construction.

\subsection{Embedding PRCs in subspaces}\label{sec:embed}

We use the zero-bit LDPC PRC of Christ and Gunn~\cite{prccodes}
and Gunn et~al.~\cite{prc} discussed in Section~\ref{sec:prc-prelim}.  We generalize their construction by embedding a
length-$s$ PRC codeword in the coordinates of an
$s$-dimensional subspace of the latent space.
Specifically, given an orthonormal basis
$\muu\in\R^{d\times s}$, and a PRC codeword $\vc\in\{-1,+1\}^s$, we draw
$\vz\sim\Normal(\zeros,\Id_d)$ and set
\begin{equation}\label{eq:subspace-embed}
    \vz'\defeq \muu\bigl(\vc\odot|\muu^\top\vz|\bigr)
    +(\Id_d-\muu\muu^\top)\vz.
\end{equation}
This replaces the signs of the subspace coordinates
$\muu^\top\vz$ while preserving the orthogonal component
of $\vz$. The watermarked generator
$\WMSample_{\wmkeyval}(p)$ returns $\Gen(\vz')$.
The original embedding of Gunn et~al.\ is recovered
by taking $s=d$ and $\muu=\Id_d$.

A key property of our subspace embedding is that the
watermark directions can be chosen freely without
compromising the distributional guarantees of PRC
watermarking. To establish this, we first consider
the ideal setting in which the embedded signs are
independent and uniformly random.

\begin{proposition}[Preserving the Gaussian distribution]
\label{prop:subspace-law}
Let $\muu\in\R^{d\times s}$,  
$\vz\sim\Normal(\zeros,\Id_d)$, and
$\vc\sim\Unif\{-1,+1\}^s$ be mutually independent,
with $\muu^\top\muu=\Id_s$.
Then the embedding \eqref{eq:subspace-embed} satisfies
$\vz'\mid\muu\sim\Normal(\zeros,\Id_d)$.
\end{proposition}

\noindent The proof follows from the independence of the
orthogonal Gaussian components and is given in
Appendix~\ref{app:computational-guarantee}.
Since a single PRC codeword averaged over its independent
uniform pad is uniformly distributed,
Proposition~\ref{prop:subspace-law} establishes
distortion-freeness, provided that
the basis and dimension are selected before key generation.
Furthermore,
computational undetectability follows from the
pseudorandomness of the underlying PRC
(Appendix~\ref{app:prc-undetectability}).

\subsection{Edit structure and stable subspaces}\label{sec:frequency}
Geometric edits such as crop-resize and translation can
substantially perturb the recovered latent even when the image itself looks very similar to the original. Since several image transformations
disproportionately corrupt high-frequency
information~\cite{cox1997,vine}, low-frequency Fourier
directions are natural candidates for robust watermarking.
For watermarks embedded in the initial latent, however,
these directions must also remain reliable through diffusion
inversion. Moreover, it is unclear whether low-frequency
Fourier directions remain reliably recoverable across a
broader class of image transformations. We therefore seek
more \textit{general subspaces} with small recovery error after
both editing and inversion.

Fix a prompt $p$ and a class $\calT$ of image transformations. For an orthonormal basis $\muu\in\R^{d\times s}$ and an image transformation $T \in \calT$, the detector observes $\muu^\top\widehat\vz(T)$, whose deviation from the embedded coordinates is $\muu^\top\vxi(T)$ (see \eqref{eq:recoverychannel}). Thus, for a fixed dimension $s\in[d]$, we seek a basis for which the quantity in Eq.~\eqref{eq:subspaceobjective} is small:
\begin{equation}\label{eq:subspaceobjective}
\sum_{T\in \mathcal T}\E\normtwo{\muu^\top\vxi(T)}^2.
\end{equation}
Here, the expectation is over generation and edit randomness. We call the span of such a basis a \emph{stable subspace}.

To understand stability, we separate the perturbation induced by editing from the error in recovering an unedited image. Writing $\widehat\vz_{\mathrm{clean}}\defeq\Rec(\Gen(\vz))$,
we can decompose the recovery error as
\[
\vxi(T)=
\underbrace{(\widehat\vz(T)-\widehat\vz_{\mathrm{clean}})}
_{\text{perturbation due to editing}}
+
\underbrace{(\widehat\vz_{\mathrm{clean}}-\vz)}
_{\text{clean-image recovery error}}.
\]
The second term is incurred even without editing and,
for a fixed generation and recovery procedure, does
not depend on $T$. We therefore focus on understanding
the first term. Let $(\vx_t)_{t\in[0,1]}$ and
$(\widetilde\vx_t)_{t\in[0,1]}$ 
denote the inversion trajectories of the clean and
edited data latents, respectively, so that $\widehat\vz(T)-\widehat\vz_{\mathrm{clean}}
    =\widetilde\vx_1-\vx_1.$
To understand which directions are reliably recovered,
we study how the edit-induced deviation
$\widetilde\vx_0-\vx_0$  propagates
through diffusion inversion. We first consider a
Gaussian data model (Assumption~\ref{ass:gaussian}), for which the perturbation
dynamics admit a closed-form characterization, formally stated in Lemma~\ref{lem:flow}.

\begin{assumption}[Gaussian data model]\label{ass:gaussian}
For the diffusion model in Section~\ref{sec:diffusion}, assume that the data latent satisfies $\vx_0\sim\Normal(\zeros,\msig_{\vx})$ with $\msig_{\vx}\succ0$ and that the learned score approximation matches the true score function exactly, i.e., $\scoreestimate=\vs$.
\end{assumption}

Under Assumption~\ref{ass:gaussian}, the latent density is Gaussian with covariance $\mc_t=\alpha_t\msig_{\vx}+(1-\alpha_t)\Id_d$ and score $\vs(\vx,t)=-\mc_t^{-1}\vx$. Because $\vx_t$ is centered Gaussian, its score is linear in $\vx$: substituting $\scoreestimate(\vx_t,t)=\vs(\vx_t,t)=-\mc_t^{-1}\vx_t$ into~\eqref{eq:diffusionode} therefore yields the linear probability-flow ODE $\frac{d\vx_t}{dt}=-\frac{\beta_t}{2}(\Id_d-\mc_t^{-1})\vx_t$. This allows us to explicitly compute $\vdelta_t$, as in the below lemma:

\begin{lemma}[Gaussian perturbation dynamics]\label{lem:flow}
Under Assumption~\ref{ass:gaussian}, let $\vx_t$ and $\widetilde\vx_t$ be two solutions of the probability-flow ODE~\eqref{eq:diffusionode} with initial conditions $\vx_0$ and $\widetilde\vx_0$, respectively. Then, their difference $\vdelta_t\defeq \widetilde\vx_t-\vx_t$ satisfies
\begin{equation}\label{eq:flow}
\vdelta_t=\mc_t^{1/2}\msig_{\vx}^{-1/2}\vdelta_0,
\qquad 0\le t\le1.
\end{equation}
\end{lemma}
\noindent The proof is given in
Appendix~\ref{app:gaussian-inversion}.
Lemma~\ref{lem:flow} shows that diffusion inversion
acts by rescaling the perturbation along the eigenvectors
of the data covariance $\msig_{\vx}$.
Indeed, writing $\msig_{\vx}=\mb\diag(\lambda_1,\ldots,\lambda_d)\mb^\top$,
we can express \eqref{eq:flow} in the eigenbasis of $\msig_{\vx}$ as
\begin{equation}\label{eq:flow-coordinates}
    (\mb^\top\vdelta_t)_j
    =\sqrt{\alpha_t+\frac{1-\alpha_t}{\lambda_j}}\,
    (\mb^\top\vdelta_0)_j.
\end{equation}
In particular, at the end of inversion,
$(\mb^\top\vdelta_1)_j=(\mb^\top\vdelta_0)_j/\sqrt{\lambda_j}$.
Thus, inversion attenuates editing perturbations along
directions with $\lambda_j>1$ and amplifies those with
$\lambda_j<1$. Moreover, since inversion acts separately
along each eigendirection, perturbations orthogonal to
a subspace spanned by covariance eigenvectors cannot
propagate into that subspace during inversion
(Proposition~\ref{prop:subspace}).

This provides a further motivation for considering
low-frequency Fourier subspaces. Natural-image variance
tends to concentrate at low frequencies~\cite{field1987},
a phenomenon we also observe in the data latents of
Stable Diffusion on both datasets
(Appendix~\ref{app:subspace-diagnostics}).
When the data covariance is diagonal in Fourier coordinates,
low-frequency directions may therefore benefit from both
smaller editing perturbations and greater attenuation
during inversion. More generally, even when the latent covariance $\msig_{\vx}=\Cov(\vx_0)$ is not diagonal in Fourier coordinates (or when the data distribution is non-Gaussian), the stability of a direction after diffusion inversion is governed jointly by two factors: how strongly the image edits perturb the data latent $\vdelta_0=\widetilde\vx_0-\vx_0$ along different directions (e.g., as captured by the second moment matrix $\E[\vdelta_0\vdelta_0^\top]$), and how the covariance structure of the data latent $\vx_0$ causes diffusion inversion to amplify or attenuate those perturbations. For example, in the Gaussian model of Lemma~\ref{lem:flow}, $\vdelta_1=\msig_{\vx}^{-1/2}\vdelta_0$, so the perturbation second moment (after diffusion inversion) is $\E[\vdelta_1\vdelta_1^\top]=\msig_{\vx}^{-1/2}\E[\vdelta_0\vdelta_0^\top]\msig_{\vx}^{-1/2}$.
 
\paragraph{Empirical investigation.} To investigate this phenomenon in a learned diffusion
model, we track the perturbation induced by editing
throughout the inversion process. For a subspace of
dimension $s$ with orthogonal projector $\mp$, define
\begin{equation}\label{eq:projected-edit-error}
    e_{\mp}(t,T)\defeq
    \frac1s\E\normtwo{\mp\vdelta_t}^2,
    \qquad
    \vdelta_t=\widetilde\vx_t-\vx_t.
\end{equation}
Thus, $e_{\mp}(0,T)$ and $e_{\mp}(1,T)$ measure the
mean squared perturbation per selected coordinate
before and after inversion, respectively.

\begin{figure}
\centering
\includegraphics[width=.74\textwidth]
{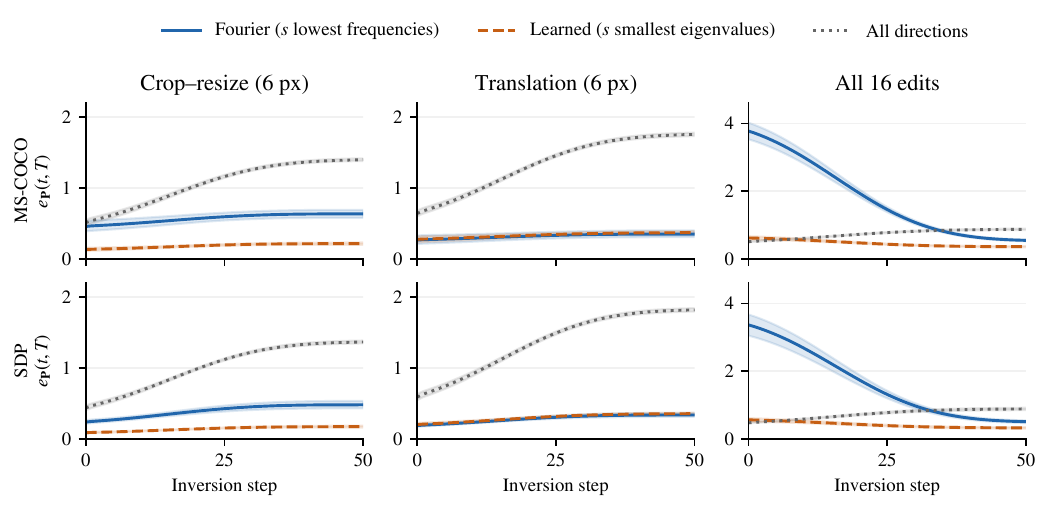}
\caption{Evolution of the mean squared edit perturbation
per coordinate, $e_{\mp}(t,T)$ in
\eqref{eq:projected-edit-error}, during diffusion inversion.
We compare the Fourier and learned subspaces with the
full space on MS-COCO~\cite{coco} (top) and
Stable Diffusion Prompts~\cite{sdp} (bottom).
The columns correspond to 6-pixel crop--resize,
6-pixel translation, and an average over all 16 edits.
Shaded regions denote pointwise $95\%$ bootstrap confidence
intervals over 24 un-watermarked development images
per dataset.}
\label{fig:inversion-error}
\end{figure}

Figure~\ref{fig:inversion-error} compares the evolution
of the mean squared perturbation per coordinate during
inversion for the Fourier and learned subspaces
constructed in Sections~\ref{sec:learn-subspace}
and~\ref{sec:dimension}, as well as the full latent space.
Here the Fourier subspace is spanned by the $s$ lowest-frequency
Fourier directions, and the learned subspace is obtained from the
eigenvectors with the $s$ smallest eigenvalues of the estimated
recovery-error second moment matrix, i.e., a regularized empirical estimate of $\E[\vxi(T)\vxi(T)^\top]\in\R^{d\times d}$ averaged over source images and edits $T\in\calT$. Because $\vu^\top\E[\vxi(T)\vxi(T)^\top]\vu=\E[(\vu^\top\vxi(T))^2]$ equals the mean squared final recovery error along a unit direction $\vu$, its bottom $s$ eigenvectors directly aim to minimize the objective~\eqref{eq:subspaceobjective} (Section~\ref{sec:learn-subspace}).
For crop-resize and translation, both selected subspaces
experience smaller initial editing perturbations and
less error amplification during inversion.

More interestingly, when averaged over all 16 edits
(rightmost panels), the Fourier subspace initially
exhibits substantially larger perturbations than the
full space. During inversion, however, these perturbations
are attenuated, and the Fourier curve crosses below the
full-space curve. The learned subspace also achieves
smaller perturbations than the full space at the end
of inversion. This illustrates that directions most
affected by editing need not be those most affected
after inversion. We are thus motivated to learn
watermark directions directly from \textit{final recovery
errors} (Section~\ref{sec:learn-subspace}).
See Appendix~\ref{app:subspace-diagnostics} for
further details.

\input{paper_sections/prc_gaussian_results}

\input{paper_sections/learning_subspace}
\input{paper_sections/selecting_dimension}

%% file: paper_sections/prc_gaussian_results.tex
\subsection{PRC detection under Gaussian recovery error}
\label{sec:prc-theory}

The preceding discussion suggests that restricting watermark
embedding to a stable subspace can reduce recovery errors.
However, doing so also reduces the length of the embedded PRC,
and hence the number of parity checks available for detection.
We investigate when the improvement in coordinate reliability
outweighs the reduction in code length.

Consider a PRC of length $n$, and suppose that the
detector observes $\vy=\vz+\vxi$, where the recovery error
$\vxi$ is independent of the initial latent $\vz$ and the
watermarking key $\wmkeyval$. For un-watermarked samples,
$\vz\sim\Normal(\zeros,\Id_n)$ independently of $\wmkeyval$.
For watermarked samples, the signs of $\vz$ form a PRC
codeword, and its magnitudes are independent standard
half-normal random variables, independent of the codeword
and key. We consider two models for the recovery error.

\begin{model}[Isotropic recovery error]
\label{model:isotropic-main}
For a fixed $\sigma>0$,
$\vxi\sim\Normal(\zeros,\sigma^2\Id_n)$.
\end{model}

\begin{model}[Heterogeneous recovery error]
\label{model:heterogeneous-main}
Let $\vxi\sim\Normal(\zeros,\md_n)$, where $\md_n$
is a positive diagonal matrix fixed before key generation.
Of particular interest is the two-level model
\begin{equation}\label{eq:twolevel-model}
    \md_n=\begin{pmatrix}
        \sigmalow^2\Id_{m_n} & \zeros\\
        \zeros & \sigmahigh^2\Id_{n-m_n}
    \end{pmatrix},
\end{equation}
where $0<\sigmalow^2<\sigmahigh^2$ and $1\leq m_n<n$.
\end{model}

Model~\ref{model:isotropic-main} allows us to study how
detection power depends on recovery error variance and
code length, while Model~\ref{model:heterogeneous-main}
allows us to compare PRCs restricted to low-variance
coordinates with those embedded across all coordinates.

Throughout this section, we fix a detection threshold $\tau>0$ and use the original detector of
Gunn et~al.~\cite{prc} (Algorithm~\ref{alg:gzs-detector}), which declares a watermark as detected when
$S>\tau$, where $S$ is defined in \eqref{eq:prelim-stat}.
Let $P_0$ and $P_1$ denote the laws under the
un-watermarked and watermarked models, respectively,
and let $\psi_{\wmkeyval}(\vy)\in\{0,1\}$ denote the
detector. We recall that the power of this detector (averaged over key generation and sampling) is $\pi_n\defeq\Prob_1\{\psi_{\wmkeyval}(\vy)=1\}$.

\paragraph{Detection under isotropic recovery error.}
Recall from Section~\ref{sec:prc-prelim} that under the
scalar Gaussian recovery model $Y=X+\epsilon$, with
independent $X\sim\Normal(0,1)$ and
$\epsilon\sim\Normal(0,\sigma^2)$, we denote the expected value of the sign of $X$ conditioned on $Y$  by 
$h_\sigma(Y)=\E[\sgn(X)\mid Y]$.
We measure the reliability of this ``soft decision'' by
\[
    J(\sigma)\defeq\E[\sgn(X)h_\sigma(Y)]
    =\E[h_\sigma(Y)^2]
    =\frac{2}{\pi}
    \arcsin\!\left(\frac{1}{1+\sigma^2}\right).
\]
Note that $J(\sigma)$ decreases from one to zero as
$\sigma$ increases, reflecting the loss of information
about the embedded sign. Since the evidence from each
parity check involves a product of soft decisions, we
expect detection to depend on both $J(\sigma)$ and the
number of coordinates participating in each check.
The below theorem captures this intuition. 

\begin{theorem}[Detection under isotropic recovery error]
\label{type2:thm:iso}
Under Model~\ref{model:isotropic-main}, fix $\tau>0$, set
$\sigmadetect=\sigma$, and let $t_n$ denote the number
of coordinates in each parity check.
If $2\le t_n=O(\log n)$ and
$nJ(\sigma)^{t_n}\to\infty$, then the detector of
Gunn et~al.~\cite{prc} (Algorithm~\ref{alg:gzs-detector}) with threshold $\tau$ has false-positive
probability at most $e^{-\tau^2}$ for every key and
satisfies $\pi_n\to1$ as $n\to\infty$.
\end{theorem}
For fixed $\sigma$ and $t_n=t\geq2$,
Theorem~\ref{type2:thm:iso} establishes consistency
as the code length grows. More generally, the quantity
$nJ(\sigma)^{t_n}$ depends linearly on the code length
but exponentially on the parity-check sparsity.
This suggests that when recovery error variances differ
across coordinates, the benefit of using more reliable
coordinates can outweigh that of using a longer code.

\paragraph{Detection under heterogeneous recovery error.}
To investigate this phenomenon, we compare two watermark
constructions under the two-level model
\eqref{eq:twolevel-model}: a PRC of length $n$ embedded
in all coordinates, and a PRC of length $m_n$ embedded
only in the low-variance coordinates, with the remaining
coordinates drawn independently from $\Normal(0,1)$.
Both detectors use the same parity-check sparsity $t_n$, assumed recovery error standard deviation $\sigmadetect$, and detection threshold $\tau$. We denote their respective powers by
$\pi_n^{\mathrm{full}}$ and $\pi_n^{\mathrm{sel}}$.
The following theorem establishes a regime in which
restricting the code to the low-variance coordinates
yields consistent detection, whereas the full-dimensional
detector has asymptotically no power beyond its
false-positive rate.
To state the limiting probabilities, define $\alpha_{\mathrm G}\defeq 1-\Phi(\sqrt{2}\,\tau)$ in terms of the threshold $\tau$. Whereas Theorem~\ref{type2:thm:iso} uses a non-asymptotic Hoeffding bound to upper-bound the false-positive probability by $e^{-\tau^2}$ for every finite dimension and every key, in the asymptotic regime of Theorem~\ref{type2:thm:separation} the rescaled score $\sqrt{2}\,S$ converges in distribution under the null hypothesis to a standard normal $\Normal(0,1)$ (Appendix~\ref{app:gaussian-prc}), so the actual false-positive probability of the rule $S>\tau$ converges to the value $\alpha_{\mathrm G}$.

\begin{theorem}[Separation under heterogeneous recovery error]
\label{type2:thm:separation}
Fix $\tau>0$, $p\in(0,1)$, and
$0<\sigmalow^2<\sigmahigh^2$.
Under Model~\ref{model:heterogeneous-main} with
$m_n=\lfloor pn\rfloor$, set
$\sigmadetect=\sigmalow$ and use Gunn et~al.'s
original detector (Algorithm~\ref{alg:gzs-detector}) with threshold $\tau$ for both codes.
There exists a nonempty open interval of constants
$\kappa>0$ such that, for
$t_n=\lfloor\kappa\log n\rfloor$,
\[
    \pi_n^{\mathrm{sel}}\longrightarrow1,
    \qquad
    \pi_n^{\mathrm{full}}\longrightarrow
    \alpha_{\mathrm G}
    \quad\text{as }n\to\infty.
\]
The full code's false-positive
probability, averaged over key generation, also
converges to $\alpha_{\mathrm G}$.
\end{theorem}

Notably, the separation in
Theorem~\ref{type2:thm:separation} holds for any fixed
positive gap between $\sigmalow^2$ and $\sigmahigh^2$,
and any fixed proportion $p\in(0,1)$ of low-variance
coordinates. Thus, even an arbitrarily small fixed
difference in recovery error variance can lead to
qualitatively different detection behavior.
Together, Theorems~\ref{type2:thm:iso}
and~\ref{type2:thm:separation} motivate a watermarking
scheme that adapts both the directions and the length
of the embedded PRC to the structure of the recovery
errors. We develop such a scheme in the following
sections and defer the proofs of both theorems to
Appendix~\ref{app:gaussian-prc}.

%% file: paper_sections/learning_subspace.tex
\subsection{Learning the subspace with high-dimensional covariance estimation}\label{sec:learn-subspace}
First, we aim to find a stable subspace as described in Section~\ref{sec:frequency}.
To do so, we minimize the average squared recovery error across the edits in $\calT$, which is equivalent to minimizing~\eqref{eq:subspaceobjective}. Define the recovery moment matrix $\mm\defeq\E[\vxi\vxi^\top]\in\R^{d\times d}$, where the expectation is taken over training prompts, un-watermarked image generations, a uniformly sampled edit $T\in\calT$, and any randomness in $T$. Expanding $\E\normtwo{\muu^\top\vxi}^2=\Tr(\muu^\top\mm\muu)$, the minimum over all orthonormal bases $\muu\in\R^{d\times s}$ satisfies
\begin{equation}\label{eq:minimum-average-error}
\min_{\muu^\top\muu=\Id_s}\E\normtwo{\muu^\top\vxi}^2
=\min_{\muu^\top\muu=\Id_s}\Tr(\muu^\top\mm\muu)
=\sum_{j=1}^s\gamma_j,
\end{equation}
where $\gamma_1\le\cdots\le\gamma_d$ are the eigenvalues of $\mm$, and the minimum is attained by taking the columns of $\muu$ to be the eigenvectors of $\mm$ corresponding to its $s$ smallest eigenvalues.

Estimating these bottom eigenvectors accurately is challenging in high
dimensions when the number of independent training images is much smaller than the latent dimension $d=16{,}384$.
In our experiments, applying 16 edits to each of
2,500 training images yields 40,000 recovery-error
vectors, but recovery
errors arising from different edits of the same
image are dependent, so the effective number of independent samples is far smaller than $d$ and an unregularized sample second-moment matrix severely overfits. To improve estimation, we exploit structure
in the recovery-error covariance.

\begin{figure}[htbp]
\centering
\includegraphics[width=.94\textwidth]{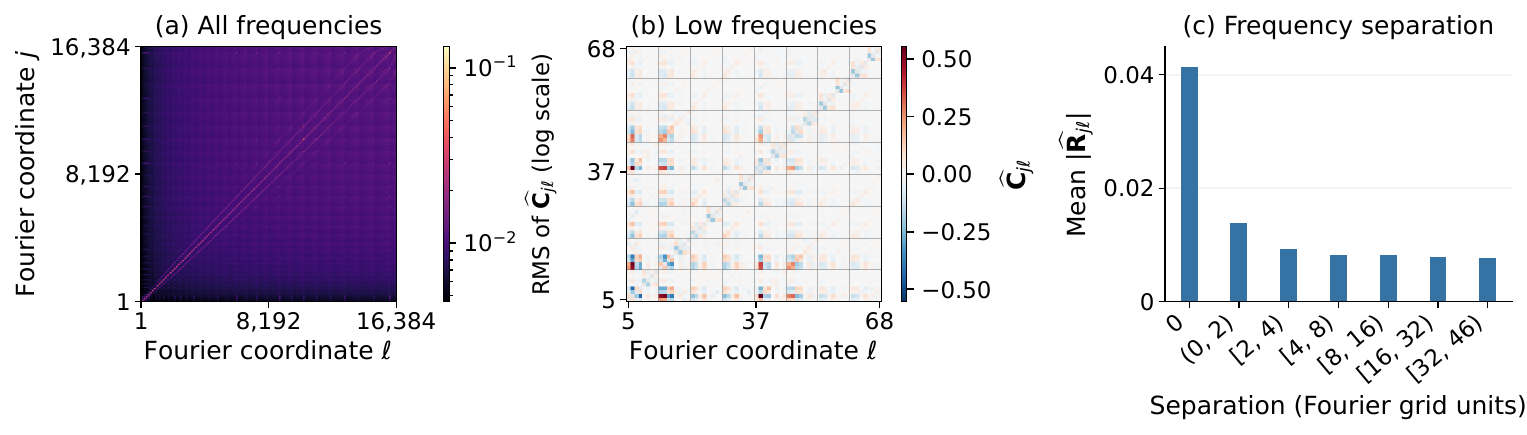}
\caption{Empirical Fourier-error covariance $\widehat\mc$ and correlation $\widehat\mr$ from 2,500 training images generated from SDP prompts, with 16 edits each. Because each non-zero 2D spatial frequency has up to eight distinct coordinates (real and imaginary components across the four latent channels), distinct coordinates ($j\neq\ell$) can share the same frequency. (a) Root-mean-square (RMS) of off-diagonal entries $\widehat\mc_{j\ell}$ in $64\times64$ tiles, excluding $j=\ell$ (diagonal tiles remain bright due to strong covariances between distinct coordinates at the same or nearby frequencies). (b) Entries $\widehat\mc_{j\ell}$ for coordinates 5--68, with the diagonal ($j=\ell$) masked in white and eight-coordinate frequency blocks outlined. (c) Mean $|\widehat\mr_{j\ell}|$ for 512 uniformly sampled rows, grouped by frequency separation and excluding $j=\ell$; the bar at separation~$0$ averages over distinct coordinates ($j\neq\ell$) sharing the same frequency (different channels or real/imaginary parts), rather than diagonal self-correlations (note that $\widehat\mr_{jj}=1$). Panels (b,c) omit the four zero-frequency coordinates.}
\label{fig:fourier-error-covariance}
\end{figure}

Specifically, when spatial correlations depend primarily on the relative displacement between two positions, transforming the recovery errors into the Fourier basis concentrates their covariance into a small number of entries, yielding an approximately sparse matrix (Figure~\ref{fig:fourier-error-covariance}). This allows us to apply sparsity-based covariance estimation~\cite{bickel2008,kumar2024oja,kumar2026sparsepca,kumar2026sparsecovariance}: whereas estimating an arbitrary $d\times d$ covariance matrix to fixed operator-norm accuracy requires $O(d)$ independent samples, a sparse covariance matrix with at most $k_0$ nonzero entries per row can be estimated by thresholding using only $O(k_0^2\log d)$ independent samples (under standard sub-Gaussian tail assumptions~\cite{bickel2008,wainwright2019}).

For training image $i\in[N]$ and edit $T_a$ ($a\in[A]$), let
$\vxi_i(T_a)\defeq\widehat\vz_i(T_a)-\vz_i$ denote the recovery error
and $\ve_{i,a}\defeq\mq\vxi_i(T_a)$ its Fourier coordinates.
We write $\widehat\vmu$ and $\widehat\mc$ for their empirical mean
and covariance across all $NA$ image--edit pairs (Appendix~\ref{app:basis-estimation}), and define the empirical correlation matrix $\widehat\mr\in\R^{d\times d}$ by $\widehat\mr_{j\ell}\defeq\widehat\mc_{j\ell}/\sqrt{\widehat\mc_{jj}\widehat\mc_{\ell\ell}}$.
Figure~\ref{fig:fourier-error-covariance} illustrates the resulting sparsity and frequency structure of $\widehat\mc$ and $\widehat\mr$. Across all $d=16{,}384$ Fourier coordinates (Panel~(a)), most off-diagonal entries of $\widehat\mc$ are small, with the largest entries concentrated near the diagonal. Panel~(b) zooms into the low-frequency coordinates $5$--$68$ and reveals that, in addition to correlations among coordinates at the same frequency, there are noticeable off-diagonal entries linking distinct frequencies. 

Because $\widehat\mc$ is sparse overall yet retains noticeable correlations across distinct frequencies, we regularize it by keeping only the strongest empirical correlations. Concretely, we introduce a sparsity parameter $k\in[0,d-1]$ and construct a binary symmetric mask $\ma_k\in\{0,1\}^{d\times d}$ following the principle of covariance thresholding~\cite{bickel2008}: $\ma_k$ keeps all diagonal entries and keeps an off-diagonal entry $(j,\ell)$ if and only if $\ell$ is among the $k$ coordinates with largest $|\widehat\mr_{j\ell}|$ for coordinate $j$ and vice versa, so each row of $\ma_k\odot\widehat\mc$ has at most $k$ off-diagonal entries. Since the population second-moment matrix in Fourier coordinates decomposes as $\mq\mm\mq^\top=\Cov(\mq\vxi)+\E[\mq\vxi]\E[\mq\vxi]^\top$, we apply the mask only to the high-dimensional covariance $\widehat\mc$ while keeping the rank-one mean outer product $\widehat\vmu\widehat\vmu^\top$ unmasked to capture systematic recovery bias:
\begin{equation}\label{eq:regularized-moment}
\widehat\mm_k\defeq
\ma_k\odot\widehat\mc
+\widehat\vmu\widehat\vmu^\top
+\delta_k\Id_d,
\qquad
\muu_{k,d}\defeq
\mq^\top\operatorname{Eig}(\widehat\mm_k).
\end{equation}
Here $\operatorname{Eig}(\widehat\mm_k)$ returns an orthonormal matrix of eigenvectors of $\widehat\mm_k$ ordered from smallest to largest eigenvalue, and multiplying by $\mq^\top$ rotates these directions back from Fourier coordinates to the original latent space. Because masking off-diagonal entries can create negative eigenvalues, we introduce the shift $\delta_k\Id_d$ (with $\delta_k\ge0$) above, which restores positive definiteness while leaving all eigenvectors and their ordering unchanged. We compute and store the full ordered basis $\muu_{k,d}\in\R^{d\times d}$ once for each candidate $k$, and form an $s$-dimensional candidate basis $\muu_{k,s}\defeq(\muu_{k,d})_{:,[s]}$ by taking its first $s$ columns. Appendix~\ref{app:basis-estimation} gives the full
details of the estimator.

Table~\ref{tab:covariance-validation} compares the mean squared
recovery error per coordinate, $s^{-1}\normtwo{\muu_{k,s}^\top\vxi}^2$,
on held-out validation data at fixed subspace dimensions across values of $k$, ranging from $k=0$ (diagonal covariance only) to $k=d-1$ (the unregularized full covariance). Both extremes incur substantially larger recovery error: $k=d-1$ overfits due to high-dimensional estimation noise, whereas $k=0$ discards informative correlations across Fourier coordinates---while moderate sparsity ($k=8$ or $16$) performs best.
We select $k$ by validation detection AUC, as described in Section~\ref{sec:dimension}.

\input{paper_sections/experiment_tables/covariance_validation}

It remains to select the covariance sparsity parameter $k$
and the subspace dimension $s$, which together determine
the directions and length of the embedded PRC.

%% file: paper_sections/experiment_tables/covariance_validation.tex
\begin{table}[htbp]\centering\small
\begin{tabular}{lrrrrrr}\toprule
& \multicolumn{3}{c}{MS-COCO} & \multicolumn{3}{c}{SDP}\\
\cmidrule(lr){2-4}\cmidrule(lr){5-7}
$k$ & $s=1024$ & $s=1351$ & $s=2048$ & $s=1024$ & $s=1301$ & $s=2048$\\\midrule
0 & 0.6190 & 0.6451 & 0.6885 & 0.5516 & 0.5810 & 0.6409\\
4 & 0.4505 & 0.4812 & 0.5356 & 0.4058 & 0.4360 & 0.5019\\
\textbf{8} & \textbf{0.4208} & \textbf{0.4517} & \textbf{0.5095} & \textbf{0.3766} & \textbf{0.4062} & \textbf{0.4746}\\
16 & 0.4187 & 0.4507 & 0.5103 & 0.3757 & 0.4057 & 0.4756\\
20 & 0.4206 & 0.4533 & 0.5138 & 0.3784 & 0.4086 & 0.4797\\
32 & 0.4283 & 0.4628 & 0.5273 & 0.3879 & 0.4196 & 0.4941\\
$d-1$ (full) & 0.7455 & 0.7649 & 0.7933 & 0.7269 & 0.7438 & 0.7768\\
\bottomrule\end{tabular}
\caption{Validation recovery error on 256 images per dataset and 16 edits, using the same 2,500 SDP training images for every basis. The middle columns use our deployed dimensions; $k=d-1$ retains the full covariance. Bold indicates the selected $k$.}\label{tab:covariance-validation}
\end{table}

%% file: paper_sections/selecting_dimension.tex
\subsection{Selecting the subspace size}\label{sec:dimension}
Having constructed an ordered orthonormal basis $\muu_{k,d}$ for each candidate covariance sparsity parameter $k$ in Section~\ref{sec:learn-subspace}, we next select the subspace dimension $s$ and the parameter $k$ using held-out validation data. As highlighted by Theorem~\ref{type2:thm:separation}, choosing $s$ involves a fundamental tradeoff: increasing $s$ yields a longer PRC with more parity checks, but forces the code to include eigenvector directions that incur larger recovery error. Directly selecting $s$ by evaluating watermark detection across many candidate dimensions would be computationally prohibitive, since each candidate $s$ would require generating watermarked validation images, applying all edits, and running expensive diffusion inversion. We therefore adopt a two-stage procedure: for each candidate $k$, we first choose $s$ using a fast validation criterion computed from a single set of un-watermarked validation images whose edits and diffusion inversions are performed only once (and reused across all candidate $s$ and $k$), balancing code length against how reliably parity checks survive editing and inversion,
and then compare the resulting watermarks on validation data only across some candidate values of $k$ to select $k$.

To measure how reliably parity checks are preserved after editing and inversion on $N_{\mathrm{val}}$ un-watermarked validation images, for each image $i\in[N_{\mathrm{val}}]$ (with initial latent $\vz_i$) and each edit $T_a\in\calT$, let $\signagree_{k,i,a,j}\in\{-1,+1\}$ indicate whether the $j$th projected coordinates of $\muu_{k,d}^\top\vz_i$ and the recovered latent $\muu_{k,d}^\top\widehat\vz_i(T_a)$ have the same sign ($+1$ if they agree, $-1$ if the sign flipped). Since the PRCs used in our experiments
use parity checks of sparsity $t=3$, a check on coordinates $\{j,\ell,r\}$ preserves its parity after editing and inversion precisely when an even number of those three signs flip; equivalently, when the product $\signagree_{k,i,a,j}\signagree_{k,i,a,\ell}\signagree_{k,i,a,r}$ equals $+1$. Averaging this signed parity agreement over all validation images and all $\binom{s}{3}$ coordinate triples among the first $s$ basis directions gives
\[
\widehat b_{k,a}(s)\defeq
\frac{1}{N_{\mathrm{val}}\binom{s}{3}}
\sum_{i\in[N_{\mathrm{val}}]}\sum_{1\le j<\ell<r\le s}
\signagree_{k,i,a,j}
\signagree_{k,i,a,\ell}
\signagree_{k,i,a,r}.
\]

To motivate how we combine code length and parity survival into a selection score, consider an idealized detector that sums $r_s$ independent binary parity-check outcomes in $\{-1,+1\}$ for a length-$s$ PRC with encoding flip rate $\eta_s$. Under the null hypothesis (an un-watermarked image), each check outcome is an independent symmetric random sign with mean $0$ and variance $1$, so their sum has mean $0$ and standard deviation $\sqrt{r_s}$.

Under the alternative hypothesis (a watermarked image subjected to edit $T_a$), assuming encoding flips and recovery errors are independent, encoding flips scale each coordinate's sign agreement by $(1-2\eta_s)$. This contributes a factor $(1-2\eta_s)^3$ across a check's three coordinates, while editing and inversion contribute the recovery agreement $\widehat b_{k,a}(s)$. Each check therefore has expected sign $m\defeq(1-2\eta_s)^3\widehat b_{k,a}(s)$ and variance $1-m^2\le1$, so the sum has mean $r_s m$ and standard deviation at most $\sqrt{r_s}$---no larger than the null fluctuation scale. Dividing the mean separation $r_s m$ by this common $\sqrt{r_s}$ scale yields the signal-to-noise ratio $\sqrt{r_s}\,(1-2\eta_s)^3\widehat b_{k,a}(s)$, which governs how cleanly the null and watermarked score distributions separate. Taking the minimum over edits $T_a\in\calT$ for worst-case robustness gives our selection criterion:
\begin{equation}\label{eq:dimension-score}
    \widehat J(k,s)\defeq
    \sqrt{r_s}(1-2\eta_s)^3
    \min_{a\in[A]}\widehat b_{k,a}(s).
\end{equation}
Here $\lambda_{s,3}\defeq\lfloor\log_2\binom{s}{3}\rfloor$, $r_s\defeq s-2\lambda_{s,3}-17$, and $\eta_s\defeq 1-2^{-1/\lambda_{s,3}}$ are Gunn et~al.'s PRC parameters~\cite[Algorithm~1]{prc} for parity-check sparsity $t=3$ and fixed internal key-generation parameter $F=10^{-5}$ (Appendix~\ref{app:dimension-selection}), so $s=44$ is the smallest dimension yielding at least one parity check ($r_s\ge 1$). For each candidate covariance sparsity parameter $k$, we select the subspace dimension by maximizing~\eqref{eq:dimension-score} over all feasible dimensions:
\begin{equation}\label{eq:dimension-choice}
    s_k \defeq \arg\max_{s\in[44,d]} \widehat J(k,s),
\end{equation}
breaking ties in favor of smaller $s$. (For the Fourier-subspace baseline, we apply the same rule~\eqref{eq:dimension-choice} with the fixed frequency-ordered basis $\mq^\top$ in place of $\muu_{k,d}$.) In Appendix~\ref{app:dimension-selection}, we show that this $\sqrt{r_s}\,m$ scaling continues to control the missed-detection probability even when parity checks share overlapping coordinates in Gunn et~al.'s LDPC construction, and we show via a simple prefix-sum identity that $\widehat J(k,s)$ can be evaluated for all candidate dimensions $s\in[44,d]$ in a single $O(d)$ pass without any additional diffusion generation or inversion.

\begin{figure}[htbp]
\centering
\includegraphics[width=.94\textwidth]{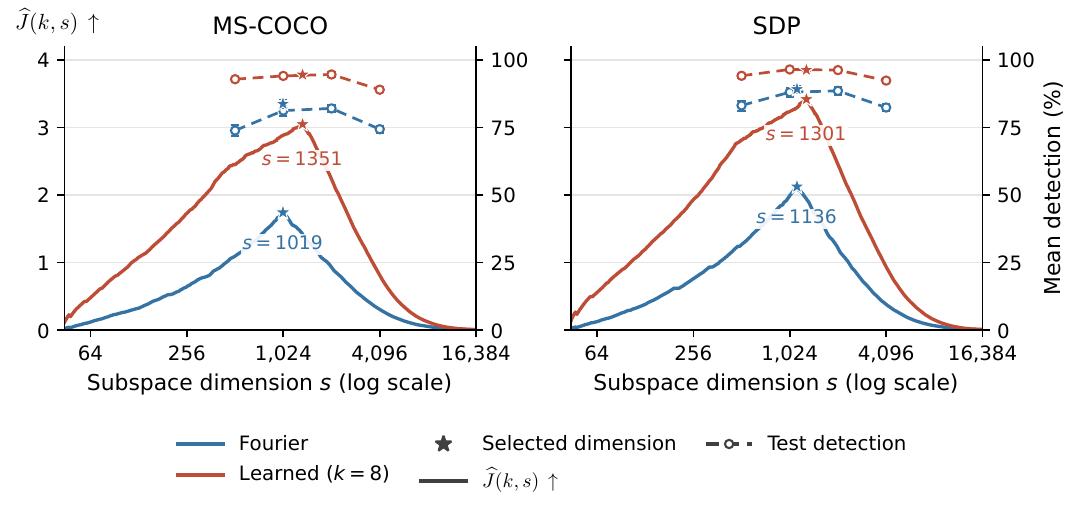}
\caption{Validation criterion $\widehat J(k,s)$ from \eqref{eq:dimension-score} (solid curves, left axes) and mean detection rate across 16 edits (dashed curves, right axes) on MS-COCO (left) and SDP (right). Each dataset uses 256 validation and 256 separate test images. Bars give $95\%$ source-bootstrap intervals; stars mark the validation-selected dimensions. Thresholds target $1\%$ FPR. The arrow $\uparrow$ indicates that larger values are better. Appendix~\ref{app:subspace-controls} gives the protocol.}
\label{fig:dimension-criterion}
\end{figure}

Figure~\ref{fig:dimension-criterion} illustrates this tradeoff on MS-COCO and SDP, plotting the validation criterion $\widehat J(k,s)$ (solid curves) alongside held-out test detection rates averaged across the 16 edits (dashed curves). For both the learned and Fourier bases, $\widehat J(k,s)$ increases initially as additional parity checks accumulate, peaks below $9\%$ of the ambient dimension $d=16{,}384$, and then falls off as noisier directions are included. On both datasets, the learned basis reaches a substantially higher peak than the Fourier basis, and the test detection curves mirror this behavior---staying highest near the validation-selected dimensions and declining at larger dimensions (such as $s=4096$), confirming that this inexpensive surrogate reliably predicts a near-optimal codeword dimension without running per-dimension diffusion sweeps.

Once $s_k$ has been selected for each candidate sparsity parameter $k$ via~\eqref{eq:dimension-choice}, we choose $k$ itself by evaluating the resulting watermarks (with basis $\muu_{k,s_k}$ and dimension $s_k$) on validation images and maximizing mean detection AUC across the 16 edits (breaking ties in favor of smaller $k$). Crucially, we freeze the selected basis $\muu$ and dimension $s$ before drawing fresh watermarking keys,
calibrating the detector, and evaluating on held-out test images; fixing $(\muu,s)$ independently of the watermarking key preserves distortion-freeness and computational undetectability (Section~\ref{sec:embed}) while avoiding data leakage.

Algorithm~\ref{alg:subspace-watermark} summarizes the complete \algoname{} procedure for fixed hyperparameters $(\muu_{k,d},s,t)$ (with remaining PRC key-generation parameters and numerical conventions detailed in Appendices~\ref{app:gaussian-prc}, \ref{app:dimension-selection}, and~\ref{app:implementations}), where $\alpha$ denotes the target false-positive rate for empirical null calibration. Our Fourier-subspace baseline follows the exact same procedure, simply replacing the learned basis with the first $s$ columns of the real Fourier basis $\mq^\top$ ordered by increasing frequency.

\input{paper_sections/subspace_algorithm}

%% file: paper_sections/subspace_algorithm.tex
\begin{algorithm}[htbp]
\DontPrintSemicolon
\SetKwProg{WmFn}{Function}{:}{}
\caption{$\algoname(\muu_{k,d},s,t,\{\vxi_i\}_{i\in[N_{\mathrm{var}}]},(I_i)_{i\in[N_{\mathrm{cal}}]},\alpha)$}\label{alg:subspace-watermark}
\KwInput{Stored basis $\muu_{k,d}$ from \eqref{eq:regularized-moment} used in validation; dimension $s$ and PRC parity-check sparsity $t$; receiver error vectors $\{\vxi_i\}_{i\in[N_{\mathrm{var}}]}$, one per image--edit pair, and calibration images $(I_i)_{i\in[N_{\mathrm{cal}}]}$ from separate sources; false-positive target $\alpha$ with $N_{\mathrm{cal}}+1\ge1/\alpha$.}
\KwOutput{$\muu$, $\{\sigmadetectcoord{j}^2\}_{j\in[s]}$, $\wmkeyval$, $\tau$, $\WMSample_{\wmkeyval}$, $\WMDetect_{\wmkeyval}$.}
$\muu\leftarrow(\muu_{k,d})_{:,[s]}$\tcp*[r]{First $s$ columns}
$\sigmadetectcoord{j}^2\leftarrow\frac1{N_{\mathrm{var}}}\sum_{i\in[N_{\mathrm{var}}]}(\muu^\top\vxi_i)_j^2$, $j\in[s]$\tcp*[r]{Fit effective error variances}
$\wmkeyval\leftarrow\PRCKeyGen(s,t,10^{-5})$\tcp*[r]{See Appendix~\ref{app:dimension-selection}}
$S_i\leftarrow\WMScore_{\wmkeyval}(\muu^\top\Rec(I_i))$, $i\in[N_{\mathrm{cal}}]$\tcp*[r]{Score via \eqref{eq:wmscore}}
$\ell\leftarrow\lceil(1-\alpha)(N_{\mathrm{cal}}+1)\rceil$; $\tau\leftarrow S_{(\ell)}$\tcp*[r]{Null calibration}
\WmFn{$\WMSample_{\wmkeyval}(p)$}{
    $\vc\leftarrow\PRCEncode_{\wmkeyval}()$; $\vz\sim\Normal(\zeros,\Id_d)$\;
    $\vz'\leftarrow\muu(\vc\odot|\muu^\top\vz|)+(\Id_d-\muu\muu^\top)\vz$\tcp*[r]{Replace signs}
    \KwRet{$\Gen(\vz')$}\;
}
\WmFn{$\WMDetect_{\wmkeyval}(I)$}{
    $\vy\leftarrow\muu^\top\Rec(I)$; $S\leftarrow\WMScore_{\wmkeyval}(\vy)$\tcp*[r]{Invert and score via \eqref{eq:wmscore}}
    \KwRet{$\ones\{S>\tau\}$}\;
}
\end{algorithm}

%% file: paper_sections/experiments.tex
\section{Experiments}\label{sec:experiments}
We evaluate how restricting watermark embedding to stable subspaces improves robustness, the additional gains from learning the subspace over our Fourier-based construction, and the effect of estimating coordinate-specific recovery error variances in the detector. We then empirically assess image quality and distinguishability using a simple classifier without access to the watermark key.

\input{paper_sections/current_experiment_tables}

%% file: paper_sections/current_experiment_tables.tex
\subsection{Experimental setup}\label{sec:current-comparison}
We evaluate two variants of \algoname{}, Fourier-subspace PRC and
learned-subspace PRC, against the full-dimensional PRC
watermark of Gunn, Zhao, and Song (\GZSPRC{})~\cite{prc}, TreeRing~\cite{tree}, RingID~\cite{ring},
HSTR~\cite{sfw}, and Gaussian Shading++ (GS++)~\cite{shade,shadepp}.
We generate $512\times512$ images with Stable Diffusion
2.1-base from MS-COCO~\cite{coco} and Stable Diffusion Prompts
(SDP)~\cite{sdp}. Each method uses 50 generation steps, one VAE
encoding, and 50 inversion steps. 
We reimplement GS++ from its paper using the released
Gaussian Shading code, with adaptations to this shared inversion setup
detailed in Appendix~\ref{app:implementations}. 
For \GZSPRC{}, we use zero-bit PRCs with parity-check sparsity $t=3$.
Appendix~\ref{app:implementations} gives the
implementation details and adaptations. 

We use the eleven edits from HSTR's released evaluation, namely
brightness and contrast changes, JPEG compression, Gaussian blur,
Gaussian noise, BM3D denoising, VAE-B and VAE-C compression,
diffusion regeneration, center crop, and random crop. We add
crop--resize with 6- and 15-pixel borders, central zoom, smooth warp,
and translation to test robustness to \textit{spatial transformations}. (See Table \ref{tab:edit-parameters} and Appendix~\ref{app:image-examples} for illustrations.) 
 For each method and dataset, we evaluate all 16 edits
on each of 1,024 watermarked images to estimate
per-edit detection power. To estimate the false-positive
rate under the edit mixture, we evaluate 1,024
un-watermarked images, each subjected to a single edit.

We calibrate thresholds on 2,000 separate un-watermarked images,
targeting false-positive rate (FPR) $\alpha=0.01$ under the uniform
edit mixture. We report the true-positive rate (TPR) and area under the ROC (receiver
operating characteristic) curve (AUC), averaged across edits, and
realized test FPR. We obtain $95\%$ confidence intervals for mean TPR
by resampling source images together with all their edits.

We learn candidate bases from 2,500 SDP images with 16 edits each
and reuse them for both datasets. We estimate coordinatewise recovery
error variances and select $k,s$ separately for each dataset, following
Sections~\ref{sec:learn-subspace}--\ref{sec:dimension}.
Both select $k=8$, with subspace dimensions $s=1351/1301$ (learned) and $s=1019/1136$ (Fourier) on MS-COCO/SDP.
We then draw fresh 
keys for the learned method. Basis learning, variance estimation, validation, calibration, and testing use disjoint prompt/image splits, all under the same 16 edit types.
Appendix~\ref{app:experimental-details} gives the complete protocol.

To measure distinguishability without the key, we train ResNet-18
classifiers~\cite{resnet} on Fourier power spectra of recovered latents $\Rec(I)$ of unedited images: given only generated images, public inversion maps back to the initial latent space where all evaluated watermarks are embedded, yielding a stronger attack than classifying directly on denoised RGB images or raw recovered latents (Appendix~\ref{app:classifier-results}). Each classifier uses 2,000 training, 256 validation, and 512
test images per class, with disjoint prompts across splits. We report
mean AUC over three training seeds. The learned method uses validation
keys for classifier and image-quality studies, and fresh deployment
keys for robustness.

\subsection{Robustness and empirical distinguishability}\label{sec:robustness-results}\label{sec:classification-results}
\input{paper_sections/experiment_tables/robustness_summary}
\textbf{Overall robustness.}
Restricting \GZSPRC{} to Fourier directions improves mean TPR across the 16 edits 
from $66.6\%$ to $84.0\%$ on MS-COCO and from $67.3\%$ to $89.3\%$
on SDP (Table~\ref{tab:robustness-distinguishability}). Learning the subspace
further improves mean TPR to $95.0\%$ and $96.3\%$, approaching
RingID and outperforming TreeRing and HSTR in mean TPR.
GS++ achieves $62.1\%$ and $60.3\%$.
Every method detects every unedited test image.

\textbf{Distinguishability without the key. }
Table~\ref{tab:robustness-distinguishability} shows that no existing baseline simultaneously achieves high robustness and key-free indistinguishability. The most robust baselines are readily detected without the key by our recovered-latent Fourier classifiers (Appendix~\ref{app:classifier-advantage}), with classifier AUC $0.772/0.790$ for TreeRing and above $0.95$ for RingID and HSTR (MS-COCO/SDP). Conversely, \GZSPRC{} and GS++ keep classifier AUC near chance ($0.5$) but have much lower mean TPR ($60.3$--$67.3\%$). Both variants of \algoname{} likewise keep classifier AUC near $0.5$, with the learned variant matching the robustness of the strongest baselines ($95.0\%/96.3\%$ mean TPR). Appendix~\ref{app:classifier-results} gives
results for RGB images and other representations.
These results measure empirical distinguishability rather than
cryptographic security: as in Gunn et al.~\cite{prc}, we use
$t=3$ for robustness, with the associated security tradeoffs
discussed in their Appendix~C.3.

\begin{figure}[!htbp]\centering
\includegraphics[width=.74\textwidth]{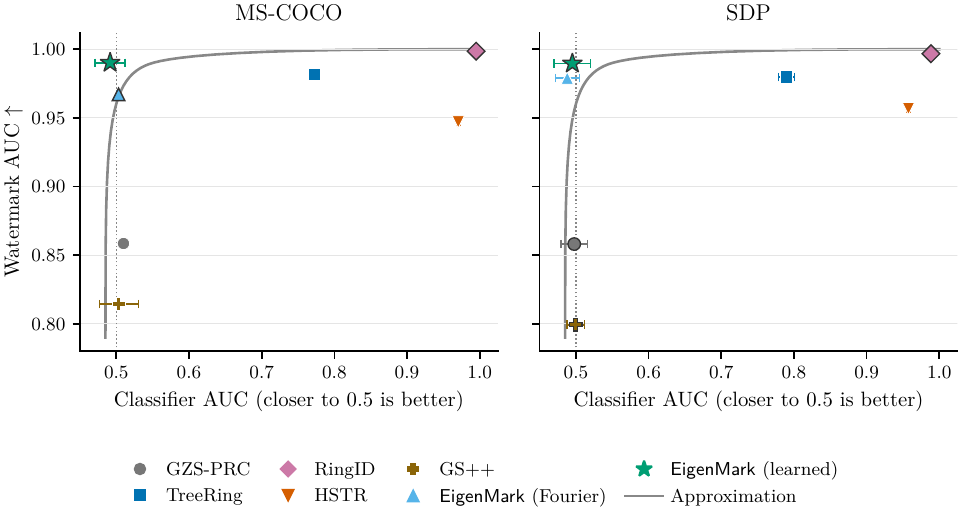}
\caption{Watermark AUC under edits versus classifier AUC on clean images.
Black outlines mark the empirical Pareto-optimal means from
Table~\ref{tab:robustness-distinguishability}. Gray curves are schematic approximations.
The dotted vertical line marks chance classification. Horizontal bars
show one sample standard deviation across three classifier training
seeds on a fixed test set.}
\label{fig:robustness-distinguishability}
\end{figure}

Figure~\ref{fig:robustness-distinguishability} compares the two AUCs.
We seek high watermark AUC and classifier AUC close to $0.5$.
The learned variant lies on the empirical Pareto frontier on both
datasets, with watermark AUC $0.990$ and classifier AUC $0.491/0.495$
(MS-COCO/SDP). Only RingID has higher watermark AUC, but its classifier
AUC is $0.995/0.988$. 

\begin{figure}[!htbp]\centering
\includegraphics[width=.74\textwidth]{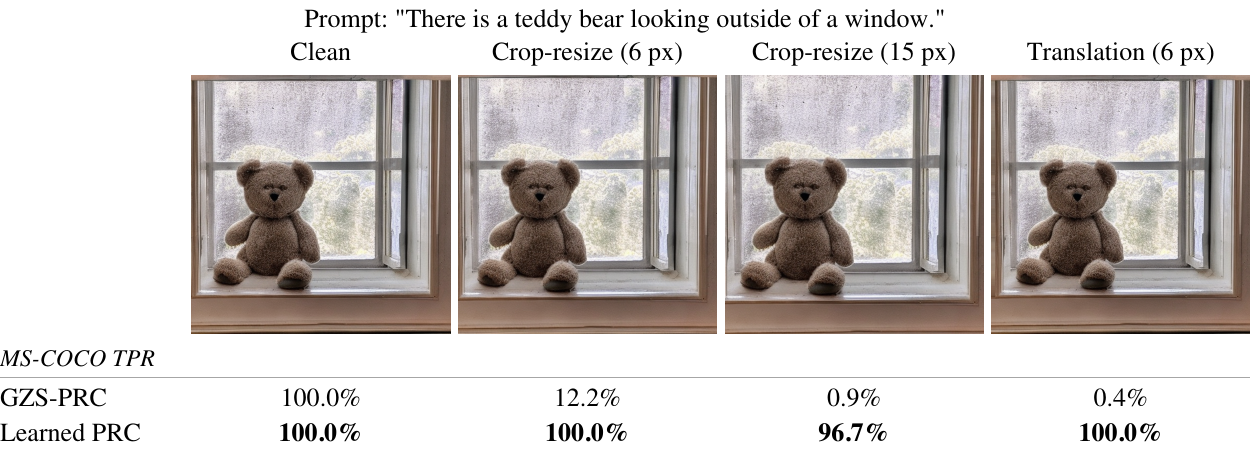}
\caption{Spatial edits of an un-watermarked MS-COCO image, with detection rates measured on 1,024 test images per method. Crop sizes give the border removed on each side.}\label{fig:edit-examples}
\end{figure}

\textbf{Spatial transformations.}
The learned subspace achieves near-perfect detection across the five
spatial transformations added to the HSTR edit suite (Section~\ref{sec:current-comparison}, Table~\ref{tab:edit-parameters}), with mean TPRs
of $99.0\%$
on MS-COCO and $99.7\%$ on SDP, surpassing Fourier ($85.6\%$ and
$92.4\%$, respectively). In contrast, both \GZSPRC{} ($3.2\%$ and
$5.3\%$) and GS++ ($0.8\%$ and $1.0\%$) largely fail under these
transformations (Figure~\ref{fig:edit-examples}).
The benefits of learning the subspace extend beyond spatial transformations:
on the remaining eleven edits, the learned subspace improves over
Fourier from $83.3\%$ to $93.1\%$ on MS-COCO and from $87.9\%$ to
$94.7\%$ on SDP, outperforming GS++ ($90.0\%$ and $87.2\%$) and
approaching the performance of \GZSPRC{} ($95.4\%$ and $95.5\%$).
These results demonstrate that the learned subspace substantially
broadens robustness to spatial transformations while maintaining
competitive detection performance on the remaining edits.
Appendix~\ref{app:per-edit-results} provides a per-edit breakdown.

\textbf{Subspace choice and dimension.}
Learning also improves mean TPR across edits over Fourier and random
subspaces at the same code length (Appendix~\ref{app:subspace-controls}).
Figure~\ref{fig:dimension-criterion} shows detection
remaining high near the validation-selected dimensions and declining
at $s=4096$, consistent with the tradeoff in
Section~\ref{sec:prc-theory}.

\textbf{Coordinatewise variance fitting. }
Replacing \GZSPRC{}'s single shared detector variance with our fitted coordinatewise variances $\sigmadetectcoord{j}^2$ (Section~\ref{sec:prc-prelim}), while keeping its full-dimensional embedding, raises mean TPR across edits by under one percentage point on each dataset (Appendix~\ref{app:receiver-control}). Thus, restricting watermark embedding to a stable subspace, not coordinatewise variance fitting, drives \algoname{}'s gains.

\subsection{Image quality}\label{sec:image-quality-results}
\begin{figure}[!htbp]\centering
\includegraphics[width=.92\textwidth]{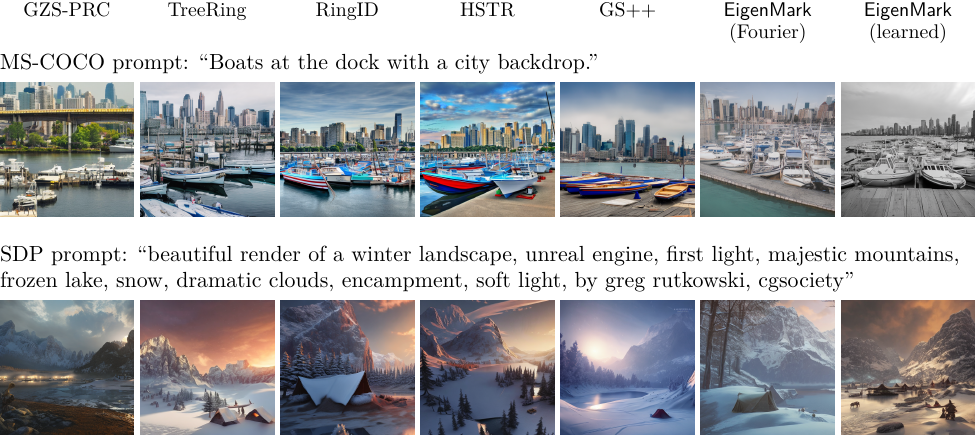}
\caption{Watermarked images generated by each method using the displayed prompts.}\label{fig:watermarked-examples-main}\label{fig:watermarked-examples}
\end{figure}

\input{paper_sections/experiment_tables/fid_summary}
We next ask whether the robustness gains affect image quality.
On 1,000 matched MS-COCO prompts, the Fourier and learned variants
achieve Fr\'echet Inception Distance (FID)~\cite{fid} $49.83$ and
$49.85$, respectively, compared with $50.52$ for \GZSPRC{}
(Table~\ref{tab:fid}). All methods use the same 5,000 real MS-COCO
photographs as the reference. These measurements indicate comparable
image quality for the three PRC constructions.
Figure~\ref{fig:watermarked-examples-main} shows images generated by all seven
methods for two neutral prompts.

\FloatBarrier

%% file: paper_sections/experiment_tables/robustness_summary.tex
\begin{table}[!htbp]\centering\small
\setlength{\tabcolsep}{5pt}
\begin{tabular}{lrrrrrr}\toprule
& \multicolumn{3}{c}{MS-COCO} & \multicolumn{3}{c}{SDP}\\
\cmidrule(lr){2-4}\cmidrule(lr){5-7}
Method & TPR ($\%$) $\uparrow$ & WM AUC $\uparrow$ & Clf. AUC & TPR ($\%$) $\uparrow$ & WM AUC $\uparrow$ & Clf. AUC\\\midrule
\GZSPRC{} & 66.6 & 0.859 & 0.510 & 67.3 & \textbf{0.858} & \textbf{0.498}\\
TreeRing & 92.4 & 0.982 & 0.772 & 93.4 & 0.980 & 0.790\\
RingID & 98.9 & \textbf{0.999} & \textbf{0.995} & 98.3 & \textbf{0.997} & \textbf{0.988}\\
HSTR & 68.5 & 0.947 & 0.970 & 72.3 & 0.957 & 0.958\\
GS++ & 62.1 & 0.814 & 0.503 & 60.3 & \textbf{0.799} & \textbf{0.500}\\
\midrule
\algoname{} (Fourier) & 84.0 & \textbf{0.967} & \textbf{0.503} & 89.3 & 0.979 & 0.488\\
\algoname{} (learned) & 95.0 & \textbf{0.990} & \textbf{0.491} & 96.3 & \textbf{0.990} & \textbf{0.495}\\
\bottomrule\end{tabular}
\caption{Robustness and empirical distinguishability. Watermark (WM) TPR and AUC average all 16 edits, with thresholds calibrated at nominal $1\%$ FPR. Classifier (Clf.) AUC uses recovered-latent Fourier features, averaged over three training seeds; $0.5$ is chance. Bold AUC pairs are Pareto-optimal among the unrounded means, maximizing watermark AUC and minimizing $|\mathrm{Clf.\ AUC}-0.5|$. Table~\ref{tab:current-detection} gives confidence intervals and realized FPRs; Tables~\ref{tab:classifier-summary}, \ref{tab:classification}, and~\ref{tab:image-classification} give the full classifier results.}\label{tab:robustness-distinguishability}
\end{table}

%% file: paper_sections/experiment_tables/fid_summary.tex
\begin{table}[!htbp]\centering\small
\setlength{\tabcolsep}{5pt}
\begin{tabular}{lrrrrrrr}\toprule
& \GZSPRC{} & TreeRing & RingID & HSTR & GS++ & \multicolumn{2}{c}{\algoname{}}\\
\cmidrule(lr){7-8}
& & & & & & Fourier & Learned\\\midrule
FID $\downarrow$ & 50.52 & 49.98 & 58.40 & 56.41 & 56.65 & \textbf{49.83} & 49.85\\
\bottomrule\end{tabular}
\caption{Image quality on 1,000 matched MS-COCO prompts, using 5,000 real MS-COCO photographs as the FID reference. Bold denotes the smallest FID.}\label{tab:fid}
\end{table}

%% file: paper_sections/conclusion.tex
\begin{samepage}
\section{Conclusion}\label{sec:conclusion}
\algoname{} demonstrates that the choice of watermark
embedding directions can be as important as the choice
of the underlying code. By bringing together ideas from
cryptography, signal processing, diffusion theory, and
high-dimensional statistics, we develop a watermark that
adapts to the structure of recovery errors induced jointly
by image editing and diffusion inversion.
Our theoretical analysis establishes that, under anisotropic
Gaussian recovery error, the benefit of embedding in
reliable coordinates can outweigh that of using a longer
code. Our experiments corroborate this insight: learning
the watermark subspace substantially improves robustness
over both full-dimensional and Fourier-subspace PRC
watermarking, with particularly pronounced gains under
geometric transformations.

Our construction achieves these improvements while
preserving the marginal generation distribution and
inheriting computational undetectability under the
pseudorandomness assumption on the underlying code.
 An important direction for future work is to
jointly design the watermark subspace and the pseudorandom
code to better balance robustness and computational
security. Exploiting information in latent magnitudes,
in addition to signs, offers another promising avenue
for improving detection.
\end{samepage}

%% file: paper_sections/additional_preliminaries.tex
\section{Additional preliminaries}\label{app:preliminaries}
This appendix gives the real Fourier construction and formal watermarking properties used throughout the paper.

\subsection{Real Fourier coordinates}\label{app:fourier}
We next describe the Fourier basis for spatially structured
latents. For a vector $\vx\in\R^L$, the normalized
discrete Fourier transform (DFT) is given by
\[
    \widehat{\vx}_k
    \defeq \frac{1}{\sqrt{L}}\sum_{a=0}^{L-1}
    \vx_a e^{-2\pi\imagunit ka/L},
    \qquad k\in[0,L-1].
\]
Equivalently, we can write $\widehat{\vx}=\mf\vx$,
where $\mf\in\C^{L\times L}$ is the unitary Fourier
matrix with entries
$\mf_{k,a}\defeq L^{-1/2}e^{-2\pi\imagunit ka/L}$.
For a matrix $\mx\in\R^{L\times L}$, the two-dimensional DFT
is obtained by applying the DFT along both spatial dimensions,
giving $\widehat{\mx}\defeq \mf\mx\mf^\top$
\cite[Section~4.11.1]{gonzalez2008digital}.

To obtain real-valued Fourier coordinates, we use the standard
construction of the real Fourier basis
\cite[Section~3.8]{taylor2020linear}.
Since $\mx$ is real, its Fourier coefficients satisfy
$\widehat{\mx}_{-k,-\ell}
=\overline{\widehat{\mx}_{k,\ell}}$,
where indices are taken modulo $L$. Thus, whenever
$(k,\ell)\neq(-k,-\ell)$, it suffices to retain one of the
two coefficients. We represent each such pair by the two real
coordinates $\sqrt{2}\,\mathsf{Real}(\widehat{\mx}_{k,\ell})$
and $\sqrt{2}\,\mathsf{Imag}(\widehat{\mx}_{k,\ell})$.
When $(k,\ell)=(-k,-\ell)$, the coefficient is real and is
retained without rescaling. The scaling ensures that this
representation preserves the squared norm of the Fourier
coefficients.

Applying this transformation to each latent channel and
collecting the resulting real coordinates in a fixed order
defines an orthogonal matrix $\mq\in\R^{d\times d}$, with
$\mq^\top\mq=\Id_d$. Consequently, if
$\vz\sim\Normal(\zeros,\Id_d)$, then
$\mq\vz\sim\Normal(\zeros,\Id_d)$.
We obtain Fourier subspaces by selecting columns of
$\mq^\top$ and learn more general subspaces by taking
orthonormal linear combinations of these columns
(Section~\ref{sec:learn-subspace}).

\subsection{Formal watermarking properties}\label{app:watermark-properties}
\begin{definition}[Image watermarking~\cite{undetectablelm,prc}]\label{def:watermark}
A watermarking scheme has three polynomial-time algorithms. $\WMKeyGen(1^\lambda)$ samples a secret key $\wmkey$ at security parameter $\lambda$. For a realized key $\wmkeyval$, $\WMSample_{\wmkeyval}(p)$ generates a watermarked image from prompt $p$, and $\WMDetect_{\wmkeyval}(I)\in\{0,1\}$ tests for the watermark. The key is reused across images, with fresh generation randomness. A zero-bit scheme encodes no message.
\end{definition}
Let $P_p$ denote the distribution of un-watermarked images generated
from prompt $p$, i.e., $P_p\defeq \Law(\Gen(\vz))$ for
$\vz\sim\Normal(\zeros,\Id_d)$.
We consider the following four properties~\cite{watermarksok}:

\paragraph{Undetectability.}
A watermark is computationally undetectable if no efficient
algorithm without access to the secret key can distinguish
watermarked outputs from ordinary model outputs, even when
allowed to make multiple adaptively chosen queries.

Let $\calO_0(p)$ return an independent sample from $P_p$,
and let $\calO_{1,\wmkey}(p)$ return $\WMSample_{\wmkey}(p)$,
where $\wmkey$ is sampled once and held fixed across all queries.
For every probabilistic polynomial-time distinguisher
$\calD$, we require
\[
\left|
    \Prob\left[\calD^{\calO_0}(1^\lambda)=1\right]
    -
    \Prob\left[\calD^{\calO_{1,\wmkey}}(1^\lambda)=1\right]
\right|
\leq \operatorname{negl}(\lambda),
\]
where $\lambda$ is the security parameter, the probabilities
are taken over key generation and all algorithmic randomness, and $\operatorname{negl}(\lambda) = o(\lambda^{-c})$ for all $c > 0$. We note that simulating $\calO_0(p)$ with a pseudorandom oracle is both necessary and sufficient for determining computational undetectability.

\paragraph{Distortion-free watermarks.}
A watermarking scheme is distortion-free if, for every prompt $p$,
$\Law(\WMSample_{\wmkey}(p))\eqdist P_p$, where the distribution is taken over key generation and the randomness of watermarked generation.

\paragraph{Robustness.}
We quantify robustness by the power of the watermark detector
under image transformations, subject to false-positive control.
For a fixed prompt $p$, key $\wmkeyval$, and transformation $T$,
define the power function
\[
    \pi_{p,\wmkeyval}(T)
    \defeq
    \Prob\left\{
        \WMDetect_{\wmkeyval}
        \left(T(\WMSample_{\wmkeyval}(p))\right)
        = 1
    \right\}.
\]
For diffusion-based watermarks that rely on latent recovery,
image transformations induce perturbations in the recovered
latent $\widehat\vz$ in \eqref{eq:recoverychannel}.
Our theoretical analysis characterizes detection power,
averaged over key generation, under probabilistic models
of these perturbations.

\paragraph{Calibration.}
Let $P_0$ denote a specified null distribution of un-watermarked
images. For a fixed key $\wmkeyval$, define the false-positive rate
\[
    f_{\wmkeyval}(P_0)
    \defeq
    \Prob_{I\sim P_0}\left\{
        \WMDetect_{\wmkeyval}(I)=1
    \right\},
\]
where the probability also includes any internal detector
randomness. The detector is calibrated at level
$\alpha\in(0,1)$ with respect to $P_0$ and key $\wmkeyval$ if
\[
    f_{\wmkeyval}(P_0)\leq\alpha.
\]
A weaker, key-averaged guarantee requires
\begin{equation} \label{eq:keyavgsound}
    \E_{\wmkey}[f_{\wmkey}(P_0)]\leq\alpha.
\end{equation}
 Cryptographic PRC constructions \cite{prc, prccodes} provide an additional per-image soundness guarantee by taking the probability over the randomness of $\wmkey$: with the threshold $\tau := \sqrt{\log (1/\alpha)}$, for every fixed image $I$, \begin{equation} \label{eq:perimsound}
    \Prob_{\wmkey \sim \WMKeyGen}\{\WMDetect_{\wmkey}(I) = 1\} \leq \alpha.
\end{equation} \algoname{} inherits~\eqref{eq:perimsound} under the same threshold because, for a fixed image, the learned basis and fitted effective error parameters produce a soft-sign vector independent of the deployment key.

The per-image soundness guarantee~\eqref{eq:perimsound} implies the key-averaged guarantee~\eqref{eq:keyavgsound}: fix $P_0$, draw $I \sim P_0$ independently of $\wmkey$, and let $D_{\wmkey}(I) := \ones\{\WMDetect_\wmkey (I) = 1\}$. Then, 
\[
        \E_{\wmkey}[f_{\wmkey}(P_0)] = \E_{\wmkey}[\Prob_{I \sim P_0}\{\WMDetect_{\wmkey}(I) = 1\}] = \E_{\wmkey}[\E_{I \sim P_0}[D_{\wmkey}(I)]] = \E_{I \sim P_0} [\E_{\wmkey}[D_{\wmkey}(I)]] \leq \alpha,
\] where swapping the order of expectations follows from Fubini's Theorem, and the last inequality uses~\eqref{eq:perimsound}. As an approximation of~\eqref{eq:keyavgsound}, our experiments target the average false-positive rate across four fixed secret keys.
We calibrate the threshold empirically on unwatermarked images balanced across four fixed key settings and the prescribed edits, targeting a 1\% false-positive rate for this mixture. We report the realized false-positive rate on held-out images (Appendix~\ref{app:experimental-details}).

The null distribution $P_0$ includes any edits applied to un-watermarked images before detection.

%% file: paper_sections/gaussian_inversion_appendix.tex
\section{Gaussian inversion and subspace preservation}\label{app:gaussian-inversion}
We prove the perturbation formula from Section~\ref{sec:frequency}, then derive the projected-error bound and its Fourier specialization.
\subsection{Proof of Lemma~\ref{lem:flow}}
\begin{proof}
Under Assumption~\ref{ass:gaussian}, the score is
$\vs(\vx,t)=-\mc_t^{-1}\vx$.
Subtracting the probability-flow ODEs
\eqref{eq:diffusionode} for the two trajectories gives
\[
\dot\vdelta_t
=-\tfrac12\beta_t(\Id_d-\mc_t^{-1})\vdelta_t.
\] 
It has the same eigenvectors as $\msig_{\vx}$, with corresponding
eigenvalues
\[
c_j(t)=\alpha_t\lambda_j+(1-\alpha_t).
\]
Using $\dot\alpha_t=-\beta_t\alpha_t$, we have
$\dot c_j(t)=\dot\alpha_t(\lambda_j-1)=-\beta_t\alpha_t(\lambda_j-1)=-\beta_t(c_j(t)-1)$.
Thus, projecting the ODE onto the $j$th eigenvector and writing $y_j(t)=(\mb^\top\vdelta_t)_j$, we obtain
\[
\begin{aligned}
&\dot y_j(t)
=-\frac{\beta_t}{2}\left(1-\frac{1}{c_j(t)}\right)y_j(t)
=\frac{\dot c_j(t)}{2c_j(t)}y_j(t) 
 \end{aligned}
\]
Equivalently, $\frac{d}{dt}\bigl(c_j(t)^{-1/2}y_j(t)\bigr)=0$, so $c_j(t)^{-1/2}y_j(t)=c_j(0)^{-1/2}y_j(0)$. Using $c_j(0)=\lambda_j$ yields
\[
y_j(t)=\sqrt{\frac{c_j(t)}{\lambda_j}}\,y_j(0).
\]
Combining the coordinates gives
$\vdelta_t=\mc_t^{1/2}\msig_{\vx}^{-1/2}\vdelta_0$.
The result at $t=1$ follows by taking
$t\to 1$, where $\alpha_t\to 0$ and hence $\mc_t\to\Id_d$.
\end{proof}
\subsection{Preservation of covariance eigenspaces}
Because Lemma~\ref{lem:flow} rescales the perturbation independently along each eigenvector of $\msig_{\vx}$, any subspace spanned by a subset of these eigenvectors is preserved during inversion (in particular, perturbations orthogonal to the subspace remain orthogonal), and the smallest selected eigenvalue bounds the amplification of the projected perturbation.

\begin{proposition}[Subspace preservation during inversion]\label{prop:subspace}
In the setting of Lemma~\ref{lem:flow}, write $\msig_{\vx}=\mb\diag(\lambda_1,\ldots,\lambda_d)\mb^\top$ with $\mb$ orthonormal. Let $\varnothing\ne J\subseteq[d]$,
$\mp\defeq \mb\diag(\ones_J)\mb^\top$, and $\lambda_* \defeq  \min_{j\in J}\lambda_j$.
Then
\begin{equation}\label{eq:subspacebound}
\normtwo{\mp\vdelta_t}^2
\le \left(\alpha_t+\frac{1-\alpha_t}{\lambda_*}\right)\normtwo{\mp\vdelta_0}^2,
\qquad 0\le t\le1.
\end{equation}
\end{proposition}
\begin{proof}
Equation~\eqref{eq:flow-coordinates} and orthonormality of $\mb$ (together with $\lambda_j\ge\lambda_*$ for all $j\in J$ and $1-\alpha_t\ge 0$) give
\[
\normtwo{\mp\vdelta_t}^2
=\sum_{j\in J}\left(\alpha_t+\frac{1-\alpha_t}{\lambda_j}\right)(\mb^\top\vdelta_0)_j^2
\le\left(\alpha_t+\frac{1-\alpha_t}{\lambda_*}\right)\normtwo{\mp\vdelta_0}^2.
\]
\end{proof}

As an immediate consequence, for any transformation $T_{\mathrm{lat}}:\R^d\to\R^d$ of the data latent with $\vdelta_0=T_{\mathrm{lat}}(\vx_0)-\vx_0$, evaluating~\eqref{eq:subspacebound} at $t=1$ and taking expectations gives $\sup_{T_{\mathrm{lat}}}\E\normtwo{\mp\vdelta_1}^2\le\varepsilon^2/\lambda_*$ whenever $\sup_{T_{\mathrm{lat}}}\E\normtwo{\mp(T_{\mathrm{lat}}(\vx_0)-\vx_0)}^2\le\varepsilon^2$; because~\eqref{eq:subspacebound} holds pointwise, this extends to data-dependent or randomized edits. As a further consequence, edits that leave the selected coordinates of the data latent unchanged have the form $T_{\mathrm{lat}}(\vx)=\vx+\vh(\vx)$ with $\mp\vh(\vx)=0$ for every $\vx$. The function $\vh$ can be nonlinear and arbitrarily large in the complementary subspace. Proposition~\ref{prop:subspace} gives $\mp\vdelta_t=0$ throughout inversion for every such map.

We now return to the real orthonormal Fourier transform $\mq$ defined in Section~\ref{sec:bases}. For a single latent channel on a periodic grid, a covariance that depends only on spatial displacement is diagonal in the Fourier basis. When the Gaussian data covariance is $\msig_{\vx}=\mq^\top\diag(\lambda_1,\ldots,\lambda_d)\mq$, we may take $\mb=\mq^\top$ in Proposition~\ref{prop:subspace}. The eigenvalues are the variances of the Fourier coordinates. In particular, if a perturbation of the data latent is orthogonal to the low-frequency subspace, its low-frequency projection remains zero throughout inversion.

Natural-image measurements show that variance is often concentrated at low frequencies~\cite{field1987}. Equation~\eqref{eq:flow-coordinates} shows that, in the Gaussian model, larger data variance means a smaller perturbation after inversion for the same perturbation of the data latent. This gives a second reason to examine low-frequency directions in addition to their behavior under editing. With multiple channels, correlations between channels at the same frequency can remain. Appendix~\ref{app:subspace-diagnostics} evaluates Fourier bands as candidate subspaces.

%% file: paper_sections/gaussian_prc_appendix.tex
\section{PRC detection under Gaussian recovery error}\label{app:gaussian-prc}
We prove Theorems~\ref{type2:thm:iso} and~\ref{type2:thm:separation} from Section~\ref{sec:prc-theory}. The main obstacle is that parity checks sharing coordinates are dependent under the watermarked law, even though coordinate recovery errors are independent. Section~\ref{app:prc-null} sets up the PRC score and its conditional null law, Section~\ref{app:prc-moments} establishes scalar channel moments, overlap bounds, and score-moment asymptotics, Section~\ref{app:iso-proof} proves isotropic consistency (Theorem~\ref{type2:thm:iso}), and Sections~\ref{app:prc-comparison}--\ref{app:sep-proof} prove the two-level separation (Theorem~\ref{type2:thm:separation} and Corollary~\ref{type2:cor:13}).

Throughout this appendix, subscripts $0$ and $1$ on $\Prob$, $\E$, $\Var$, $\Cov$, and $\Law$ denote the un-watermarked and watermarked laws, respectively. Conditioning on $\wmkey$ averages over sampling and recovery error with the key fixed, whereas $\Prob_{\wmkey}$ and $\E_{\wmkey}$ average over $\wmkey\sim\PRCKeyGen$.

\subsection{The score and its conditional null law}\label{app:prc-null}
We write $N$ for a generic PRC block length, since Sections~\ref{app:prc-null}--\ref{app:prc-moments} apply to both length-$n$ and length-$m_n$ codes. For block length $N$ and parity-check sparsity $t\in[2,N-1]$, the zero-bit PRC construction~\cite[Algorithm~1]{prc} uses
\[
\lambda_{N,t}\defeq \left\lfloor\log_2\binom Nt\right\rfloor,
\qquad \eta_{N,t}\defeq 1-2^{-1/\lambda_{N,t}},
\qquad \rho\defeq 1-2\eta_{N,t},
\]
so $\lambda_{N,t}\ge 1$ gives $\eta_{N,t}\in(0,1/2]$ and $\rho\in[0,1)$, with $\rho>0$ for $N\ge 4$.

In addition to $N$ and $t$, $\PRCKeyGen$ takes a target
false-positive rate $F\in(0,1)$~\cite[Algorithm~1]{prc}.
In Gunn et~al.'s construction, $F$ determines both the number
of test bits, $\lceil\log_2(1/F)\rceil$, and the detection
threshold, $\tau=\sqrt{\log(1/F)}$. Since we allow a general
detection threshold $\tau$ and do not use the message decoder,
$F$ enters our analysis only through the number of parity checks.
We fix their default $F=10^{-5}$, so that
$b\defeq 2\lambda_{N,t}+\lceil\log_2(1/F)\rceil=2\lambda_{N,t}+17$
coordinates are unconstrained and $r\defeq N-b$ parity checks remain.

Before the final uniform coordinate permutation in $\PRCKeyGen$, the $r$ parity checks are indexed by $j\in\{b+1,\ldots,N\}$, and row $j$ contains coordinate $j$ together with $t-1$ coordinates chosen uniformly without replacement from $[j-1]$,
so the submatrix formed by the last $r$ columns of the binary
parity-check matrix is lower-triangular with ones on the diagonal.
The parity-check matrix therefore has full row rank over
$\mathbb{F}_2$, a property preserved by permuting the coordinates.
Let $\wmkey$ denote the random key and let $\calH=\calH(\wmkey)$ be its family of parity-check supports.

Under the watermarked law, recall $\vy=\vz+\vxi$ from Section~\ref{sec:prc-theory} and write $\vz_i=o_i\vu_i e_i|G_i|$, where $o_i\defeq 1-2\prcotp_i=(-1)^{\prcotp_i}$ are the pad signs, $\vu=(\vu_1,\ldots,\vu_N)\in\{-1,+1\}^N$ satisfies $\prod_{i\in H}\vu_i=1$ for every $H\in\calH$, and $e_i\in\{-1,+1\}$ are independent encoding flips with $\Prob(e_i=-1)=\eta_{N,t}$ and $\E[e_i]=\rho$. Here $G_1,\ldots,G_N\overset{\mathrm{iid}}{\sim}\Normal(0,1)$, and $(|G_i|)_{i=1}^N$, $(e_i)_{i=1}^N$, and $\vxi$ are mutually independent and independent of $(\wmkey,\vu)$. Recalling $h_{\sigmadetect}$ in~\eqref{eq:working-confidence} and $q_H$ in~\eqref{eq:prelim-stat}, set
\begin{equation}\label{eq:prc-score-components}
q_H\defeq \prod_{i\in H}\rho o_i h_{\sigmadetect}(\vy_i),
\qquad X_H\defeq \atanh(q_H),
\qquad T_N\defeq \sum_{H\in\calH}X_H,
\qquad Q_N^2\defeq \sum_{H\in\calH}X_H^2.
\end{equation}
The statistic in~\eqref{eq:prelim-stat} is $S=T_N/(\sqrt2\,Q_N)$. Under Models~\ref{model:isotropic-main} and~\ref{model:heterogeneous-main}, each $\vy_i$ is continuous Gaussian, so $Q_N>0$ almost surely (for $\rho>0$), and Algorithm~\ref{alg:gzs-detector} accepts when $T_N>\sqrt2\,\tau\,Q_N$.

Under the null law, conditional on $|\vy|$ and $\wmkey$, Gaussian symmetry makes the signs $\sgn(\vy_i)$ independent and uniform on $\{-1,+1\}$. Since the parity-check matrix has full row rank over $\mathbb{F}_2$, the map $\sgn(\vy)\mapsto (\epsilon_H)_{H\in\calH}$ with $\epsilon_H\defeq\prod_{i\in H}o_i\sgn(\vy_i)$ is an affine surjection from $\{-1,+1\}^N$ onto $\{-1,+1\}^r$, so $(\epsilon_H)_{H\in\calH}$ are independent and uniform on $\{-1,+1\}$. By oddness of $h_{\sigmadetect}$ and $\atanh$, we have $X_H=|X_H|\epsilon_H$ with $|X_H|$ determined by $(|\vy|,\wmkey)$, giving
\begin{equation}\label{eq:null-conditional-law}
T_N\mid |\vy|,\wmkey\ \eqdist
\sum_{H\in\calH}|X_H|\epsilon_H,
\qquad \epsilon_H\overset{\mathrm{iid}}\sim\Unif\{-1,+1\}.
\end{equation}
Since the squared weights sum to $Q_N^2$, Hoeffding's inequality conditional on $(|\vy|,\wmkey)$ gives $\Prob_0\{T_N>\sqrt2\,\tau\,Q_N\mid |\vy|,\wmkey\}\le e^{-\tau^2}$. Averaging over $|\vy|$ yields the per-key false-positive bound
\begin{equation}\label{eq:null-fpr-bound}
\Prob_0\{T_N>\sqrt2\,\tau\,Q_N\mid\wmkey\}\le e^{-\tau^2}
\end{equation}
for every key $\wmkey$, under both Models~\ref{model:isotropic-main} and~\ref{model:heterogeneous-main}. Moreover, under either hypothesis, coordinatewise symmetry of the Gaussian error $\vxi_i$ gives $|\vy_i|=\bigl|\,|\vz_i|+\sgn(\vz_i)\vxi_i\,\bigr|\eqdist \bigl|\,|G_i|+\vxi_i\,\bigr|$ independently across $i$, so $|\vy|$ has the same conditional law given $\wmkey$ under $\Prob_0$ and $\Prob_1$. Recall $\alpha_{\mathrm G}\defeq 1-\Phi(\sqrt2\,\tau)$ from Section~\ref{sec:prc-theory}, which will emerge as the limiting false-positive probability in the separation regime.

\subsection{Dependence and channel moments}\label{app:prc-moments}
To analyze the score under the watermarked law, we first compute the coordinatewise moments of the soft decision $h_{\sigmadetect}$ and bound how many parity checks can overlap under $\PRCKeyGen$. We then combine these ingredients to obtain asymptotic moments for $T_N$ and $Q_N^2$.

\begin{lemma}[Scalar channel moments]\label{lemma:scalar_channel}
For independent $X\sim\Normal(0,1)$ and $\epsilon\sim\Normal(0,\sigma^2)$, let $Y\defeq X+\epsilon$. For any $\sigmadetect>0$, the sign-aligned first moment and second moment of $h_{\sigmadetect}(Y)$ satisfy
\begin{equation}\label{eq:channel-moments-main}
\begin{aligned}
\mu_{\sigmadetect}(\sigma)&\defeq \E[\sgn(X)h_{\sigmadetect}(Y)]
 =\frac2\pi\arcsin\!\left(\frac1{\sqrt{1+\sigma^2+\sigmadetect^2(1+\sigmadetect^2)}}\right),\\
\nu_{\sigmadetect}(\sigma)&\defeq \E[h_{\sigmadetect}(Y)^2]
 =\frac2\pi\arcsin\!\left(\frac{1+\sigma^2}{1+\sigma^2+\sigmadetect^2(1+\sigmadetect^2)}\right).
\end{aligned}
\end{equation}
\end{lemma}
\begin{proof}
Set $s_0\defeq\sqrt{\sigmadetect^2(1+\sigmadetect^2)}$ and let $G,G'\overset{\mathrm{iid}}\sim\Normal(0,1)$ be independent of $(X,\epsilon)$. Since $h_{\sigmadetect}(y)=\erf(y/(\sqrt2\,s_0))=\E[\sgn(y+s_0 G)]$, we have $\mu_{\sigmadetect}(\sigma)=\E[\sgn(X)\sgn(Y+s_0 G)]$ and $\nu_{\sigmadetect}(\sigma)=\E[\sgn(Y+s_0 G)\sgn(Y+s_0 G')]$. Because $(X,Y+s_0 G)$ and $(Y+s_0 G,Y+s_0 G')$ are centered bivariate normal with correlations $(1+\sigma^2+s_0^2)^{-1/2}$ and $(1+\sigma^2)/(1+\sigma^2+s_0^2)$, respectively, Sheppard's identity~\cite{sheppard1899application}, $\E[\sgn(U)\sgn(V)]=\frac2\pi\arcsin(\operatorname{Corr}(U,V))$, yields~\eqref{eq:channel-moments-main}.
\end{proof}

The first moment $\mu_{\sigmadetect}(\sigma)$ measures alignment with the embedded sign, while the second moment $\nu_{\sigmadetect}(\sigma)$ governs the fluctuation scale of each soft decision. We combine them into the coordinatewise signal-to-noise ratio
\begin{equation}\label{eq:rdetect}
    R_{\sigmadetect}(\sigma)\defeq \frac{\mu_{\sigmadetect}(\sigma)^2}{\nu_{\sigmadetect}(\sigma)}.
\end{equation}
To aggregate evidence across parity checks, we must control their overlap structure. For each check $H\in\calH$, let $\calH_\cap(H)\defeq\{H'\in\calH:H\cap H'\ne\varnothing\}$ denote the checks intersecting $H$, including $H$ itself. Because checks with disjoint supports are conditionally independent given $\wmkey$, bounding $|\calH_\cap(H)|$ and $|H\cap H'|$ limits the covariance terms in $\Var_1(T_N\mid\wmkey)$.

\begin{lemma}[Parity-check overlaps]\label{lem:prc-graph}
For any sequence $2\le t=O(\log N)$, there exists $\Delta=O(\log^3 N)$ such that the following hold for $\wmkey\sim\PRCKeyGen$.
\begin{enumerate}
\item The degree event $\mathcal{E}_{N,t}^{\mathrm{deg}}\defeq\{\max_{H\in\calH}|\calH_\cap(H)|\le\Delta\}$ holds with probability $1-o(1)$.
\item If moreover $t\asymp\log N$, the overlap event
\[
\mathcal{E}_{N,t}\defeq\mathcal{E}_{N,t}^{\mathrm{deg}}\cap\Bigl\{\max_{H,H'\in\calH:\,H\ne H'}|H\cap H'|\le \frac{t}{2}\Bigr\}
\]
holds with probability $1-o(1)$.
\end{enumerate}
Both events depend only on the parity-check supports before the final coordinate permutation. In addition, $r\sim N$, $\rho^t\to 1$, and $B\defeq\atanh(\rho^t)=O(\log\log N)$.
\end{lemma}
\begin{proof}
We analyze the parity-check supports before the final coordinate permutation, which preserves all set sizes and intersections. For each coordinate $i\in[N]$, let $D_i$ be the number of rows containing $i$. Row $i$ contains $i$ deterministically when $i>b$, and each subsequent row $j>\max\{b,i\}$ includes $i$ independently with probability $(t-1)/(j-1)$. Hence $D_i-\ones\{i>b\}$ is a sum of independent Bernoulli variables with mean
\[
\E\bigl[D_i-\ones\{i>b\}\bigr]
=\sum_{j>\max\{b,i\}}^N\frac{t-1}{j-1}
\le (t-1)(1+\log N).
\]
For a sufficiently large constant $C$, the multiplicative Chernoff bound, using the uniform mean upper bound $(t-1)(1+\log N)$ and $t\ge 2$, yields $\Prob\{D_i>Ct\log N\}\le N^{-3}$. A union bound over $i\in[N]$ shows that $\max_{i\in[N]}D_i\le Ct\log N$ with probability $1-o(1)$. Since each check has $t$ coordinates, it intersects at most $t\max_i D_i\le Ct^2\log N=O(\log^3 N)$ checks, establishing Item~1.

For Item~2, fix rows $b<i<j\le N$ and condition on row $i$, denoted $H_i$. Because $i<j$, all $t$ coordinates of $H_i$ lie in $[j-1]$ while $j\notin H_i$, so $H_i\cap H_j$ consists of the coordinates of $H_i$ chosen among the $t-1$ uniform draws of row $j$ without replacement from $[j-1]$. Setting $\ell\defeq\lfloor t/2\rfloor+1$, any fixed $\ell$-subset of $H_i$ is contained in $H_j$ with probability $\prod_{m=0}^{\ell-1}\frac{t-1-m}{j-1-m}\le\bigl(\frac{t-1}{j-1}\bigr)^\ell$. A union bound over the $\binom t\ell\le 2^t$ $\ell$-subsets of $H_i$ gives
\[
\Prob\{|H_i\cap H_j|>t/2\mid H_i\}
\le \binom t\ell\left(\frac{t-1}{j-1}\right)^\ell
\le \left(\frac{C'}{\log N}\right)^{t/2}
\]
for a universal constant $C'>0$, using $j-1\ge b\asymp t\log N$ and $\ell>t/2$. When $t\asymp\log N$, summing this bound over all $\binom r2<N^2$ row pairs gives $o(1)$, proving Item~2.

Finally, since $2\le t=O(\log N)$, the standard binomial bounds $(N/t)^t\le\binom Nt\le(eN/t)^t$ give $\lambda_{N,t}=\lfloor\log_2\binom Nt\rfloor\asymp t\log N$, so $b=O(t\log N)=o(N)$ and $r=N-b\sim N$. It follows that $\eta_{N,t}\asymp 1/\lambda_{N,t}$ and $t\eta_{N,t}\asymp 1/\log N\to 0$, whence $1-\rho^t\asymp t\eta_{N,t}\asymp 1/\log N$. Thus $\rho^t\to 1$ and $B=\frac12\log\bigl((1+\rho^t)/(1-\rho^t)\bigr)=O(\log\log N)$.
\end{proof}

We next compute the coordinate and check moments under the watermarked law. Condition on $(\wmkey,\vu)$ and set $W_i\defeq \rho\vu_i o_i h_{\sigmadetect}(\vy_i)$; because $\prod_{i\in H}\vu_i=1$, we have $q_H=\prod_{i\in H}W_i$. With $\vy_i=o_i\vu_i e_i|G_i|+\vxi_i$ and error variances $\sigma_1^2,\ldots,\sigma_N^2$, oddness of $h_{\sigmadetect}$ and symmetry of $\vxi_i\sim\Normal(0,\sigma_i^2)$ give $|\vy_i|=\bigl|\,|G_i|+e_i\vu_i o_i\vxi_i\,\bigr|$ and $W_i=\rho e_i h_{\sigmadetect}(|G_i|+e_i\vu_i o_i\vxi_i)$. Comparing with the scalar channel $Y_i\defeq X_i+\vxi_i$ of Lemma~\ref{lemma:scalar_channel}, where $X_i\sim\Normal(0,1)$ is independent of $(e_i,\vxi_i)$, yields
\begin{equation}\label{eq:wi-rep}
(|\vy_i|,W_i) \eqdist \bigl(|Y_i|,\;\rho e_i\sgn(X_i)h_{\sigmadetect}(Y_i)\bigr)
\qquad\text{independently across }i\in[N].
\end{equation}
Because~\eqref{eq:wi-rep} does not depend on $(\vu,\prcotp)$, the same independent product law holds conditional on $\wmkey$ alone; in particular, checks with disjoint supports are conditionally independent given $\wmkey$. Taking expectations via~\eqref{eq:channel-moments-main} and $\E[e_i]=\rho$ gives
\begin{equation}\label{eq:prc-coordinate-moments}
\begin{aligned}
\E_1[W_i\mid\wmkey]&=\rho^2\mu_{\sigmadetect}(\sigma_i),
&\quad \E_1[W_i^2\mid\wmkey]&=\rho^2\nu_{\sigmadetect}(\sigma_i),\\
M_H\defeq \E_1[q_H\mid\wmkey]&=\rho^{2t}\prod_{i\in H}\mu_{\sigmadetect}(\sigma_i),
&\quad V_H\defeq \E_1[q_H^2\mid\wmkey]&=\rho^{2t}\prod_{i\in H}\nu_{\sigmadetect}(\sigma_i),\\
M_{\wmkey}&\defeq \sum_{H\in\calH(\wmkey)}M_H,
&\quad V_{\wmkey}&\defeq \sum_{H\in\calH(\wmkey)}V_H.
\end{aligned}
\end{equation}

While~\eqref{eq:prc-coordinate-moments} describes $\sum_{H\in\calH}q_H$, the detector aggregates $X_H=\atanh(q_H)$ in~\eqref{eq:prc-score-components}. The next lemma shows that for $t\asymp\log N$, applying $\atanh$ and accounting for check overlaps leave the leading mean and variance unchanged, and also controls higher moments of $X_H$.

\begin{lemma}[Moments of the PRC statistic]\label{lem:prc-moments}
Fix $\sigmadetect>0$ and a finite set of positive error variances. Recall the score components $X_H,T_N,Q_N$ in~\eqref{eq:prc-score-components}, the check sums $M_{\wmkey},V_{\wmkey}$ in~\eqref{eq:prc-coordinate-moments}, and the event $\mathcal{E}_{N,t}$ and bound $B=\atanh(\rho^t)$ from Lemma~\ref{lem:prc-graph}. Then the following hold.
\begin{enumerate}
\item For $t\asymp\log N$, uniformly over variance assignments from the fixed finite set and keys $\wmkey\in\mathcal{E}_{N,t}$ from Lemma~\ref{lem:prc-graph},
\[
\E_1[T_N\mid\wmkey]\sim M_{\wmkey},
\qquad
\Var_1(T_N\mid\wmkey)\sim\E_1[Q_N^2\mid\wmkey]\sim V_{\wmkey}.
\]
\item Under the same conditions, for every fixed integer $j>2$, there exist constants $C_j<\infty$ and $\gamma_j\in(0,1)$ depending only on $j$, $\sigmadetect$, and the fixed variance set such that
\begin{equation}\label{eq:prc-higher-moments}
\sum_{H\in\calH}\E_1\bigl[|X_H|^j\mid\wmkey\bigr] \le C_j B^j \gamma_j^t V_{\wmkey},
\qquad
\sum_{H\in\calH}\E_1\bigl[|X_H-\E_1[X_H\mid\wmkey]|^j\mid\wmkey\bigr] \le C_j B^j \gamma_j^t V_{\wmkey}.
\end{equation}
\item For every $t\in[1,N-1]$ and every key $\wmkey$, $\E_1[T_N\mid\wmkey]\ge M_{\wmkey}$.
\end{enumerate}
\end{lemma}
\begin{proof}
We condition on a fixed key $\wmkey$ throughout and suppress $\cdot\mid\wmkey$ from expectations, variances, and covariances. We prove Item~2 first, then expand $\atanh(q_H)$ for the first two moments of $X_H$ (giving Item~3 and the diagonal terms of Item~1), and finally bound off-diagonal covariances to complete Item~1.

For Item~2, since $|h_{\sigmadetect}(Y_i)|<1$ almost surely, the ratio $\gamma_j\defeq\max_{\sigma}\E[|h_{\sigmadetect}(Y)|^j]/\nu_{\sigmadetect}(\sigma)$ over the fixed variance set lies in $(0,1)$ for each $j>2$. Independence in~\eqref{eq:wi-rep} and $\rho\in(0,1)$ yield
\[
\E_1\bigl[|q_H|^j\bigr]
= \rho^{jt}\prod_{i\in H}\E\bigl[|h_{\sigmadetect}(Y_i)|^j\bigr]
\le \gamma_j^t V_H.
\]
Because $|q_H|\le\rho^t$, $\atanh(x)/x$ increases on $(0,1)$, and $\rho^t\to 1$ (Lemma~\ref{lem:prc-graph}), we have $|X_H|\le (B/\rho^t)|q_H|$. Taking $j$th moments and summing over $H\in\calH$ gives the uncentered bound in~\eqref{eq:prc-higher-moments}, and $\E_1[|X_H-\E_1[X_H]|^j]\le 2^j\E_1[|X_H|^j]$ gives the centered bound.

We next compare the first two moments of $X_H=\atanh(q_H)$ with $M_H$ and $V_H$. In the scalar channel of Lemma~\ref{lemma:scalar_channel}, conditioning on $Y$ with $\E[\sgn(X)\mid Y]=h_\sigma(Y)$ and oddness of $h_\sigma,h_{\sigmadetect}$ gives, for every integer $m\ge 0$,
\[
\mu_{\sigmadetect}^{(2m+1)}(\sigma)
\defeq \E\bigl[\sgn(X)h_{\sigmadetect}(Y)^{2m+1}\bigr]
= \E\bigl[h_\sigma(|Y|)h_{\sigmadetect}(|Y|)^{2m+1}\bigr].
\]
Since $h_\sigma(|Y|),h_{\sigmadetect}(|Y|)\in(0,1)$ almost surely, we have $0<\mu_{\sigmadetect}^{(2m+1)}(\sigma)\le\mu_{\sigmadetect}^{(3)}(\sigma)<\mu_{\sigmadetect}(\sigma)$ for all $m\ge 1$, so $\theta\defeq\max_{\sigma}\mu_{\sigmadetect}^{(3)}(\sigma)/\mu_{\sigmadetect}(\sigma)\in(0,1)$. By~\eqref{eq:wi-rep}, $e_i^{2m+1}=e_i$, and~\eqref{eq:prc-coordinate-moments}, every $m\ge 1$ satisfies $0\le\E_1[q_H^{2m+1}]=\rho^{(2m+2)t}\prod_{i\in H}\mu_{\sigmadetect}^{(2m+1)}(\sigma_i)\le\rho^{2mt}\theta^t M_H$.

For the second moment, the power series of $\atanh(x)$ shows that $(\atanh(x)^2-x^2)/x^4=\frac{\atanh(x)-x}{x^3}\frac{\atanh(x)+x}{x}$ is positive and increasing on $(0,1)$. Taking expectations termwise in $X_H=\sum_{m=0}^\infty q_H^{2m+1}/(2m+1)$ (uniformly convergent since $|q_H|\le\rho^t<1$) and bounding $(X_H^2-q_H^2)/q_H^4$ at $\rho^t$ using $\E_1[q_H^4]\le\gamma_4^t V_H$ therefore give
\[
\begin{aligned}
0 \le \E_1[X_H] - M_H
&= \sum_{m=1}^\infty \frac{\E_1[q_H^{2m+1}]}{2m+1}
\le \theta^t M_H\sum_{m=1}^\infty \frac{\rho^{2mt}}{2m+1}
\le \frac{B}{\rho^t}\,\theta^t M_H
= O(B\theta^t)\,M_H,\\
0 \le \E_1[X_H^2] - V_H
&\le \frac{\atanh(\rho^t)^2-\rho^{2t}}{\rho^{4t}}\,\E_1[q_H^4]
\le \frac{B^2}{\rho^{4t}}\,\gamma_4^t V_H
= O(B^2\gamma_4^t)\,V_H.
\end{aligned}
\]
In particular, $\E_1[X_H]\ge M_H$ uses only $\E_1[q_H^{2m+1}]\ge 0$ and holds for all $t\in[1,N-1]$ and all $\wmkey$, proving Item~3. When $t\asymp\log N$, the polynomial decays $\theta^t,\gamma_4^t$ dominate $B=O(\log\log N)$, yielding $\E_1[X_H]=(1+o(1))M_H$ and $\E_1[X_H^2]=(1+o(1))V_H$.

It remains to bound $\Cov_1(X_H,X_{H'})$ for distinct checks $H,H'\in\calH$ intersecting in $s\defeq |H\cap H'|$ coordinates. Strict Cauchy--Schwarz gives $R_*\defeq \max_{\sigma}R_{\sigmadetect}(\sigma)<1$ (as $h_{\sigmadetect}(Y)$ is continuous while $\sgn(X)$ is discrete), so $M_H^2\le R_*^t V_H$ by~\eqref{eq:prc-coordinate-moments}. Each shared coordinate contributes a second moment to $\E_1[q_Hq_{H'}]$ and each of the $2(t-s)$ coordinates in $H\mathbin{\triangle}H'$ contributes a first moment, giving
\[
\frac{\E_1[q_Hq_{H'}]}{\sqrt{V_HV_{H'}}}
= \prod_{i\in H\mathbin{\triangle}H'}\rho\sqrt{R_{\sigmadetect}(\sigma_i)}
\le R_*^{t-s}.
\]

To transfer this estimate to $X_H=\atanh(q_H)$, condition on $|\vy|$. By~\eqref{eq:wi-rep}, $|W_i|=\rho h_{\sigmadetect}(|\vy_i|)$ is determined by $|\vy_i|$, while conditioning on $|Y_i|=a>0$ yields $\E_1[\sgn(W_i)\mid|\vy_i|=a]=\E[e_i]\,\E[\sgn(Y_i)h_{\sigma_i}(Y_i)\mid|Y_i|=a]=\rho h_{\sigma_i}(a)>0$. Hence conditional independence across coordinates and $\sgn(W_i)^2=1$ on $H\cap H'$ give
\[
\E_1[q_Hq_{H'}\mid|\vy|]
= |q_H||q_{H'}|\prod_{i\in H\mathbin{\triangle}H'}\rho h_{\sigma_i}(|\vy_i|)
> 0 \qquad\text{almost surely.}
\]
Because $|q_H|\le\rho^t$ is $|\vy|$-measurable and $\atanh(x)/x\le B/\rho^t$ on $(0,\rho^t]$, writing $X_H=(\atanh(|q_H|)/|q_H|)\,q_H$ yields $0\le\E_1[X_HX_{H'}\mid|\vy|]\le (B^2/\rho^{2t})\E_1[q_Hq_{H'}\mid|\vy|]$. Taking expectations gives $0\le\E_1[X_HX_{H'}]=O(B^2\sqrt{V_HV_{H'}}\,R_*^{t-s})$, while $0\le\E_1[X_H]\E_1[X_{H'}]=O(M_HM_{H'})=O(\sqrt{V_HV_{H'}}\,R_*^t)$. Since both terms are nonnegative and $R_*^t\le R_*^{t-s}$, there exists a constant $C<\infty$ (depending only on $\sigmadetect$ and the fixed variance set) such that $|\Cov_1(X_H,X_{H'})|\le CB^2\sqrt{V_HV_{H'}}\,R_*^{t-s}$.

Finally, let $\wmkey\in\mathcal{E}_{N,t}$ with $t\asymp\log N$. Disjoint checks are conditionally independent, while overlapping pairs $H'\in\calH_\cap(H)\setminus\{H\}$ (recall $\calH_\cap(H)=\{H'\in\calH:H\cap H'\ne\varnothing\}$ has $|\calH_\cap(H)|\le\Delta$ on $\mathcal{E}_{N,t}$) satisfy $s\le t/2$ and hence $R_*^{t-s}\le R_*^{t/2}$. Using $2\sqrt{V_HV_{H'}}\le V_H+V_{H'}$ yields
\[
\begin{aligned}
\sum_{H\in\calH}\sum_{H'\in\calH_\cap(H)\setminus\{H\}}|\Cov_1(X_H,X_{H'})|
&\le \frac{CB^2R_*^{t/2}}{2}\sum_{H\in\calH}\sum_{H'\in\calH_\cap(H)\setminus\{H\}}(V_H+V_{H'}) \\
&\le CB^2\Delta R_*^{t/2}V_{\wmkey}
= o(V_{\wmkey}),
\end{aligned}
\]
since $B,\Delta$ are polylogarithmic while $R_*^{t/2}$ decays polynomially in $N$. On the diagonal, $\Var_1(X_H)=\E_1[X_H^2]-(\E_1[X_H])^2=(1+o(1))V_H$ because $M_H^2\le R_*^tV_H=o(V_H)$. Summing gives $\E_1[T_N]\sim M_{\wmkey}$ and $\Var_1(T_N)\sim\E_1[Q_N^2]\sim V_{\wmkey}$, uniformly over variance assignments and keys $\wmkey\in\mathcal{E}_{N,t}$ since all constants depend only on $\sigmadetect$ and the fixed variance set.
\end{proof}

Lemma~\ref{lem:prc-moments} reduces comparing the score's mean and variance to the ratio $M_{\wmkey}^2/V_{\wmkey}$. When this ratio diverges, Chebyshev's inequality yields consistent detection (Section~\ref{app:iso-proof}). When it vanishes, the separation analysis in Section~\ref{app:prc-comparison} combines Lemma~\ref{lem:prc-moments}(1)--(2) with Stein's method to establish normal approximations under both hypotheses.

\subsection{Proof of Theorem~\ref{type2:thm:iso}}\label{app:iso-proof}

We first establish consistency for an arbitrary assumed standard deviation $\sigmadetect>0$ (Lemma~\ref{lem:iso-general}), which we also invoke for the selected code under two-level noise in Section~\ref{app:prc-comparison}. Setting $\sigmadetect=\sigma$ then yields Theorem~\ref{type2:thm:iso}.

\begin{lemma}[Isotropic consistency for general assumed variance]\label{lem:iso-general}
Under Model~\ref{model:isotropic-main}, fix $\sigma,\sigmadetect,\tau>0$, and suppose that $2\le t_n=O(\log n)$ satisfies
\begin{equation}\label{eq:isotropic-main}
nR_{\sigmadetect}(\sigma)^{t_n}\longrightarrow\infty,
\end{equation}
where $R_{\sigmadetect}(\sigma)$ is defined in~\eqref{eq:rdetect}. Then Gunn et~al.'s detector (Algorithm~\ref{alg:gzs-detector}) with parameters $(\sigmadetect,\tau)$ has false-positive probability at most $e^{-\tau^2}$ for every key and power $\pi_n\to 1$ as $n\to\infty$.
\end{lemma}
\begin{proof}
Recall the score components $X_H,T_n,Q_n$ in~\eqref{eq:prc-score-components}, where Algorithm~\ref{alg:gzs-detector} accepts when $T_n>\sqrt2\,\tau\,Q_n$. The per-key false-positive bound holds directly by~\eqref{eq:null-fpr-bound}. To prove $\pi_n\to 1$, set $\mu\defeq\mu_{\sigmadetect}(\sigma)\in(0,1)$ and $\nu\defeq\nu_{\sigmadetect}(\sigma)\in(0,1)$ from~\eqref{eq:channel-moments-main}, and write $r=|\calH(\wmkey)|$ for the number of checks and $\rho=1-2\eta_{n,t_n}$ (Section~\ref{app:prc-null}). Under Model~\ref{model:isotropic-main},~\eqref{eq:prc-coordinate-moments} reduces to $M_{\wmkey}=r\rho^{2t_n}\mu^{t_n}$ and $V_{\wmkey}=r\rho^{2t_n}\nu^{t_n}$, independent of $\wmkey$. Fix $\epsilon>0$ with $\epsilon\log(1/\mu)<1/4$ and define
\[
\mathcal{G}_n \defeq
\begin{cases}
\mathcal{E}_{n,t_n}^{\mathrm{deg}}, & \text{if } t_n\le\epsilon\log n,\\
\mathcal{E}_{n,t_n}, & \text{if } t_n>\epsilon\log n,
\end{cases}
\]
using the degree and overlap events from Lemma~\ref{lem:prc-graph} (with overlap bound $\Delta=O(\log^3 n)$ and $B=\atanh(\rho^{t_n})=O(\log\log n)$). Then $\Prob_{\wmkey}(\wmkey\in\mathcal{G}_n)=1-o(1)$ by Lemma~\ref{lem:prc-graph}(1)--(2), since $t_n\asymp\log n$ whenever $t_n>\epsilon\log n$. We bound $\Prob_1\{T_n\le\sqrt2\,\tau\,Q_n\mid\wmkey\}$ uniformly on $\mathcal{G}_n$ in the two sparsity regimes separately.

If $2\le t_n\le\epsilon\log n$ and $\wmkey\in\mathcal{E}_{n,t_n}^{\mathrm{deg}}$, Lemma~\ref{lem:prc-moments}(3) gives $\E_1[T_n\mid\wmkey]\ge M_{\wmkey}$. Since $r\sim n$, $\rho^{2t_n}\to 1$, and $\mu^{t_n}\ge n^{-\epsilon\log(1/\mu)}>n^{-1/4}$, we have $M_{\wmkey}\ge cn^{3/4}$ for a constant $c>0$ and large $n$. Meanwhile, $|X_H|\le B$ gives $Q_n\le B\sqrt n$ and $|\Cov_1(X_H,X_{H'}\mid\wmkey)|\le B^2$ (by Cauchy--Schwarz), so $\Var_1(T_n\mid\wmkey)\le r\Delta B^2\le n\Delta B^2$ on $\mathcal{E}_{n,t_n}^{\mathrm{deg}}$. As $\Delta,B$ are polylogarithmic, $\sqrt2\,\tau\,Q_n\le\frac12\E_1[T_n\mid\wmkey]$ eventually, and Chebyshev's inequality gives
\[
\Prob_1\{T_n\le\sqrt2\,\tau\,Q_n\mid\wmkey\}
\le \Prob_1\bigl\{|T_n-\E_1[T_n\mid\wmkey]|\ge \tfrac12\E_1[T_n\mid\wmkey]\;\big|\;\wmkey\bigr\}
\le \frac{4\Var_1(T_n\mid\wmkey)}{M_{\wmkey}^2}
\le \frac{4\Delta B^2}{c^2\sqrt n}
= o(1).
\]

If $\epsilon\log n<t_n=O(\log n)$ and $\wmkey\in\mathcal{E}_{n,t_n}$, then $t_n\asymp\log n$, so Lemma~\ref{lem:prc-moments}(1) gives $\E_1[T_n\mid\wmkey]\sim M_{\wmkey}$ and $\Var_1(T_n\mid\wmkey)\sim\E_1[Q_n^2\mid\wmkey]\sim V_{\wmkey}$ uniformly on $\mathcal{E}_{n,t_n}$. Hence $\E_1[T_n\mid\wmkey]\ge 3M_{\wmkey}/4$ for large $n$, and splitting at $M_{\wmkey}/2$ via Chebyshev's inequality on $T_n$ and Markov's inequality on $Q_n^2$ yields
\[
\begin{aligned}
\Prob_1\{T_n\le\sqrt2\,\tau\,Q_n\mid\wmkey\}
&\le \Prob_1\{T_n\le M_{\wmkey}/2\mid\wmkey\} + \Prob_1\{\sqrt2\,\tau\,Q_n\ge M_{\wmkey}/2\mid\wmkey\} \\
&\le \frac{16\Var_1(T_n\mid\wmkey)}{M_{\wmkey}^2} + \frac{8\tau^2\E_1[Q_n^2\mid\wmkey]}{M_{\wmkey}^2} \\
&= O\!\left(\frac{V_{\wmkey}}{M_{\wmkey}^2}\right)
= O\!\left(\frac{1}{nR_{\sigmadetect}(\sigma)^{t_n}}\right)
= o(1),
\end{aligned}
\]
by $V_{\wmkey}/M_{\wmkey}^2=(r\rho^{2t_n}R_{\sigmadetect}(\sigma)^{t_n})^{-1}$ and~\eqref{eq:isotropic-main}. Averaging over $\wmkey\sim\PRCKeyGen$ and using $\Prob_{\wmkey}(\wmkey\notin\mathcal{G}_n)=o(1)$ yields $1-\pi_n\le\Prob_{\wmkey}(\wmkey\notin\mathcal{G}_n)+\sup_{\wmkey\in\mathcal{G}_n}\Prob_1\{T_n\le\sqrt2\,\tau\,Q_n\mid\wmkey\}\to 0$.
\end{proof}

\begin{proof}[Proof of Theorem~\ref{type2:thm:iso}]
Setting $\sigmadetect=\sigma$ in the channel moment formulas~\eqref{eq:channel-moments-main} simplifies the denominator to $(1+\sigma^2)^2$, giving $\mu_\sigma(\sigma)=\nu_\sigma(\sigma)=\frac2\pi\arcsin(1/(1+\sigma^2))=J(\sigma)$ and hence $R_\sigma(\sigma)=J(\sigma)$. Thus $nJ(\sigma)^{t_n}\to\infty$ coincides with~\eqref{eq:isotropic-main}, and applying Lemma~\ref{lem:iso-general} with $\sigmadetect\leftarrow\sigma$ completes the proof.
\end{proof}

\subsection{A general comparison under two-level noise}\label{app:prc-comparison}

We now compare the full and selected PRCs under Model~\ref{model:heterogeneous-main} with the two-level covariance~\eqref{eq:twolevel-model} for fixed $\sigmadetect>0$ and $0<\sigmalow^2<\sigmahigh^2$. For $1\le m_n<n$, compare a length-$n$ PRC on all coordinates (the full code) against a length-$m_n$ PRC on the first $m_n$ coordinates with the remaining $n-m_n$ coordinates drawn independently from $\Normal(0,1)$ (the selected code); both use sparsity $t_n\ge 2$ and Algorithm~\ref{alg:gzs-detector} with parameters $(\sigmadetect,\tau)$. Using~\eqref{eq:channel-moments-main}--\eqref{eq:rdetect}, define
\begin{equation}\label{eq:mixture-reliability}
\begin{aligned}
p_n&\defeq \frac{m_n}{n},
&\quad \bar\mu_n&\defeq p_n\mu_{\sigmadetect}(\sigmalow)+(1-p_n)\mu_{\sigmadetect}(\sigmahigh),\\
R_{\mathrm{low}}&\defeq R_{\sigmadetect}(\sigmalow),
&\quad \bar\nu_n&\defeq p_n\nu_{\sigmadetect}(\sigmalow)+(1-p_n)\nu_{\sigmadetect}(\sigmahigh),
\qquad R_n\defeq \frac{\bar\mu_n^2}{\bar\nu_n}.
\end{aligned}
\end{equation}

We organize the full-code analysis into three short helper lemmas before Proposition~\ref{prop:two-level-comparison}, establishing a without-replacement product-moment estimate (Lemma~\ref{lem:without-replacement}), key concentration for $M_{\wmkey}$ and $V_{\wmkey}$ (Lemma~\ref{lem:prc-key-conc}), and concentration of the normalizing sum $Q_n^2$ around $V_{\wmkey}$ (Lemma~\ref{lem:qn-conc}).

\begin{lemma}[Product moments without replacement]\label{lem:without-replacement}
Let $(w_1,\ldots,w_n)$ take values in a fixed finite set of positive reals with average $\bar w\defeq\frac1n\sum_{i=1}^n w_i$, and let $\psi$ be a uniformly random permutation of $[n]$. For any $1\le k=O(\log n)$ and any $k$-subset $S\subseteq[n]$,
\[
\E_\psi\!\left[\prod_{i\in\psi(S)}w_i\right] = \left(1+O\!\left(\frac{k^2}{n}\right)\right)\bar w^k,
\]
where the implicit constant depends only on the fixed value set.
\end{lemma}
\begin{proof}
Let $J_1,\ldots,J_k\overset{\mathrm{iid}}{\sim}\Unif([n])$, let $E_{\mathrm{dist}}$ be the event that $J_1,\ldots,J_k$ are pairwise distinct, and let $\Prob_{\tilde w}$ draw $J_1,\ldots,J_k$ independently with tilted probabilities $\tilde p_i\defeq w_i/(n\bar w)$. Because $n^{-k}\prod_{a=1}^k w_{j_a}=\bar w^k\prod_{a=1}^k\tilde p_{j_a}$,
\[
\E_\psi\!\left[\prod_{i\in\psi(S)}w_i\right]
= \E\!\left[\prod_{a=1}^k w_{J_a}\,\middle|\,E_{\mathrm{dist}}\right]
= \frac{\sum_{(j_1,\ldots,j_k)\text{ distinct}}n^{-k}\prod_{a=1}^k w_{j_a}}{\Prob(E_{\mathrm{dist}})}
= \bar w^k\,\frac{\Prob_{\tilde w}(E_{\mathrm{dist}})}{\Prob(E_{\mathrm{dist}})}.
\]
Since $(w_i)$ lies in a fixed positive set, $\max_i\tilde p_i=(\max_i w_i)/(n\bar w)=O(1/n)$, so for any $a\ne b$ we have $\Prob_{\tilde w}(J_a=J_b)=\sum_{i=1}^n\tilde p_i^2\le\max_i\tilde p_i=O(1/n)$ and $\Prob(J_a=J_b)=1/n$. A union bound over the $\binom k2$ pairs gives $1-\Prob(E_{\mathrm{dist}})=O(k^2/n)$ and $1-\Prob_{\tilde w}(E_{\mathrm{dist}})=O(k^2/n)$. As $k^2/n=o(1)$, their ratio is $1+O(k^2/n)$.
\end{proof}

\begin{lemma}[Key concentration under two-level noise]\label{lem:prc-key-conc}
Under Model~\ref{model:heterogeneous-main} with the two-level covariance~\eqref{eq:twolevel-model}, fix $\sigmadetect>0$ and $0<\sigmalow^2<\sigmahigh^2$. Suppose that $t_n\asymp\log n$, $nR_n^{t_n}\to 0$, and $n\bar\nu_n^{t_n}\to\infty$, with $\bar\nu_n,R_n$ in~\eqref{eq:mixture-reliability}. Then $M_{\wmkey}$ and $V_{\wmkey}$ in~\eqref{eq:prc-coordinate-moments} satisfy
\[
V_{\wmkey}\longrightarrow\infty,
\qquad
\frac{M_{\wmkey}}{\sqrt{V_{\wmkey}}}\longrightarrow 0
\qquad\text{in probability over $\wmkey\sim\PRCKeyGen$}.
\]
\end{lemma}
\begin{proof}
Write $r=|\calH(\wmkey)|$ for the number of checks and $\rho=1-2\eta_{n,t_n}$ (Section~\ref{app:prc-null}), and set $a_n\defeq r\rho^{2t_n}\bar\mu_n^{t_n}$ and $b_n\defeq r\rho^{2t_n}\bar\nu_n^{t_n}$. Let $\widetilde{\calH}$ denote the parity-check supports before the final uniform coordinate permutation $\psi$ in $\PRCKeyGen$, so $\calH(\wmkey)=\{\psi(\widetilde H):\widetilde H\in\widetilde{\calH}\}$. By Lemma~\ref{lem:prc-graph}(1), the degree event $\mathcal{E}_{n,t_n}^{\mathrm{deg}}=\{\max_{H\in\calH}|\calH_\cap(H)|\le\Delta\}$ depends only on $\widetilde{\calH}$, is independent of $\psi$, and has probability $1-o(1)$. Fix $\widetilde{\calH}\in\mathcal{E}_{n,t_n}^{\mathrm{deg}}$ and write $H\defeq\psi(\widetilde H)$.

Applying Lemma~\ref{lem:without-replacement} with $k=t_n$ to $w_i=\mu_{\sigmadetect}(\sigma_i)$ and $w_i=\nu_{\sigmadetect}(\sigma_i)$ (where $\sigma_i^2\in\{\sigmalow^2,\sigmahigh^2\}$ is the variance of coordinate $i$) and summing over all $r=|\widetilde{\calH}|$ checks gives
\[
\E_\psi[M_{\wmkey}] = \left(1+O\!\left(\frac{t_n^2}{n}\right)\right)a_n,
\qquad
\E_\psi[V_{\wmkey}] = \left(1+O\!\left(\frac{t_n^2}{n}\right)\right)b_n.
\]
To bound $\Var_\psi(M_{\wmkey})=\sum_{\widetilde H,\widetilde H'}\Cov_\psi(M_H,M_{H'})$, let $C>0$ denote a constant depending only on $\sigmadetect,\sigmalow,\sigmahigh$ (whose value may change from line to line), and treat disjoint and intersecting pairs separately. When $\widetilde H\cap\widetilde H'=\varnothing$, Lemma~\ref{lem:without-replacement} gives $\E_\psi[M_HM_{H'}]=(1+O(t_n^2/n))\rho^{4t_n}\bar\mu_n^{2t_n}$ (with $k=2t_n$) and $\E_\psi[M_H]\E_\psi[M_{H'}]=(1+O(t_n^2/n))^2\rho^{4t_n}\bar\mu_n^{2t_n}$, so the leading terms cancel and $|\Cov_\psi(M_H,M_{H'})|\le C(t_n^2/n)\rho^{4t_n}\bar\mu_n^{2t_n}$. Summing over at most $r^2$ disjoint pairs contributes at most $C(t_n^2/n)a_n^2$.

For intersecting pairs $\widetilde H\cap\widetilde H'\ne\varnothing$ (including $\widetilde H=\widetilde H'$), let $R_*\defeq\max_{\sigma\in\{\sigmalow,\sigmahigh\}}R_{\sigmadetect}(\sigma)<1$ (strict Cauchy--Schwarz) and $\nu_*\defeq\max_{\sigma\in\{\sigmalow,\sigmahigh\}}\nu_{\sigmadetect}(\sigma)<1$ ($|h_{\sigmadetect}|<1$ almost surely). By~\eqref{eq:rdetect} and~\eqref{eq:prc-coordinate-moments}, each check satisfies $M_H^2\le R_*^{t_n}V_H$, so AM--GM gives $\Cov_\psi(M_H,M_{H'})\le\E_\psi[M_HM_{H'}]\le\frac12 R_*^{t_n}(\E_\psi[V_H]+\E_\psi[V_{H'}])$. Since each $\widetilde H$ intersects at most $\Delta$ checks on $\mathcal{E}_{n,t_n}^{\mathrm{deg}}$,
\[
\sum_{\widetilde H\cap\widetilde H'\ne\varnothing}\Cov_\psi(M_H,M_{H'})
\le \Delta R_*^{t_n}\E_\psi[V_{\wmkey}]
\le C\Delta R_*^{t_n}b_n.
\]
For $V_{\wmkey}$, replacing $(\bar\mu_n,a_n)$ by $(\bar\nu_n,b_n)$ for disjoint pairs and using $V_H^2\le\nu_*^{t_n}V_H$ for intersecting pairs gives the analogous bound, so
\[
\Var_\psi(M_{\wmkey})
\le C\!\left(\frac{t_n^2}{n}a_n^2+\Delta R_*^{t_n}b_n\right),
\qquad
\Var_\psi(V_{\wmkey})
\le C\!\left(\frac{t_n^2}{n}b_n^2+\Delta\nu_*^{t_n}b_n\right).
\]

By Lemma~\ref{lem:prc-graph} and our hypotheses, $b_n\sim n\bar\nu_n^{t_n}\to\infty$, $a_n^2/b_n=r\rho^{2t_n}R_n^{t_n}\sim nR_n^{t_n}\to 0$, $t_n^2/n=o(1)$, and $\Delta R_*^{t_n},\Delta\nu_*^{t_n}=o(1)$ (as $t_n\asymp\log n$). Expanding mean-squared errors via $\E_\psi[(X-c)^2]=\Var_\psi(X)+(\E_\psi[X]-c)^2$ therefore gives
\[
\begin{aligned}
\E_\psi\!\left[\left(\frac{V_{\wmkey}}{b_n}-1\right)^2\right]
&\le C\!\left(\frac{t_n^2}{n}+\frac{\Delta\nu_*^{t_n}}{b_n}\right)+O\!\left(\frac{t_n^4}{n^2}\right) = o(1),\\
\E_\psi\!\left[\frac{M_{\wmkey}^2}{b_n}\right]
&\le C\!\left(\frac{t_n^2}{n}\frac{a_n^2}{b_n}+\Delta R_*^{t_n}\right)+\left(1+O\!\left(\frac{t_n^2}{n}\right)\right)\frac{a_n^2}{b_n} = o(1),
\end{aligned}
\]
uniformly on $\mathcal{E}_{n,t_n}^{\mathrm{deg}}$. Markov's inequality together with $\Prob_{\wmkey}(\widetilde{\calH}\notin\mathcal{E}_{n,t_n}^{\mathrm{deg}})=o(1)$ yields $V_{\wmkey}/b_n\to 1$ and $M_{\wmkey}/\sqrt{b_n}\to 0$ in probability over $\wmkey$. Since $b_n\to\infty$, it follows that $V_{\wmkey}\to\infty$ and $M_{\wmkey}/\sqrt{V_{\wmkey}}\to 0$ in probability over $\wmkey$.
\end{proof}

\begin{lemma}[Concentration of the normalizing sum $Q_n^2$]\label{lem:qn-conc}
In the setting of Lemma~\ref{lem:prc-moments} with block length $n$ and $t_n\asymp\log n$, recall $Q_n^2=\sum_{H\in\calH}X_H^2$ in~\eqref{eq:prc-score-components}, $V_{\wmkey}$ in~\eqref{eq:prc-coordinate-moments}, and $\mathcal{E}_{n,t_n}$, $\Delta=O(\log^3 n)$, and $B=\atanh(\rho^{t_n})$ from Lemma~\ref{lem:prc-graph}. Fix $\varepsilon\in(0,1/2]$ and define $A_\varepsilon\defeq\{|Q_n^2/V_{\wmkey}-1|\le\varepsilon\}$. For all sufficiently large $n$ and every key $\wmkey\in\mathcal{E}_{n,t_n}$,
\begin{equation}\label{eq:qn-conc}
\Prob_1(A_\varepsilon^c\mid\wmkey)
\le \frac{4C_4\Delta B^4\gamma_4^{t_n}}{\varepsilon^2 V_{\wmkey}},
\end{equation}
where $C_4$ and $\gamma_4\in(0,1)$ are the constants from Lemma~\ref{lem:prc-moments}(2).
\end{lemma}
\begin{proof}
Fix $\wmkey\in\mathcal{E}_{n,t_n}$ and recall the overlap neighborhood $\calH_\cap(H)=\{H'\in\calH:H\cap H'\ne\varnothing\}$ from Section~\ref{app:prc-moments}. Disjoint checks are conditionally independent given $\wmkey$, while for any pair $H'\in\calH_\cap(H)$, $X_H^2\ge 0$ and AM--GM give $\Cov_1(X_H^2,X_{H'}^2\mid\wmkey)\le\frac12(\E_1[X_H^4\mid\wmkey]+\E_1[X_{H'}^4\mid\wmkey])$. Since $|\calH_\cap(H)|\le\Delta$, summing over intersecting pairs and applying Lemma~\ref{lem:prc-moments}(2) ($j=4$) yields
\[
\Var_1(Q_n^2\mid\wmkey)
= \sum_{H\in\calH}\sum_{H'\in\calH_\cap(H)}\Cov_1(X_H^2,X_{H'}^2\mid\wmkey)
\le \Delta\sum_{H\in\calH}\E_1[X_H^4\mid\wmkey]
\le C_4\Delta B^4\gamma_4^{t_n}V_{\wmkey}.
\]
By Lemma~\ref{lem:prc-moments}(1), $|\E_1[Q_n^2\mid\wmkey]-V_{\wmkey}|\le(\varepsilon/2)V_{\wmkey}$ uniformly on $\mathcal{E}_{n,t_n}$ for large $n$. Thus $|Q_n^2-\E_1[Q_n^2\mid\wmkey]|>(\varepsilon/2)V_{\wmkey}$ on $A_\varepsilon^c$, and Chebyshev's inequality gives~\eqref{eq:qn-conc}.
\end{proof}

We now combine Lemmas~\ref{lem:iso-general}, \ref{lem:prc-key-conc}, and~\ref{lem:qn-conc} with Stein's method to compare both codes.

\begin{proposition}[Comparison under two-level recovery error]\label{prop:two-level-comparison}
Under Model~\ref{model:heterogeneous-main} with the two-level covariance~\eqref{eq:twolevel-model} and mixture moments~\eqref{eq:mixture-reliability}, fix $0<\sigmalow^2<\sigmahigh^2$ and $\sigmadetect,\tau>0$, and suppose that
\begin{equation}\label{eq:separation-conditions}
m_nR_{\mathrm{low}}^{t_n}\to\infty,
\qquad nR_n^{t_n}\to 0,
\qquad n\bar\nu_n^{t_n}\to\infty.
\end{equation}
Then, for Gunn et~al.'s detector (Algorithm~\ref{alg:gzs-detector}) with parameters $(\sigmadetect,\tau)$, the following hold as $n\to\infty$.
\begin{enumerate}
\item The selected code achieves $\pi_n^{\mathrm{sel}}\to 1$.
\item The full code's key-averaged false-positive probability converges to $\alpha_{\mathrm G}=1-\Phi(\sqrt2\,\tau)$.
\item The full code's power satisfies $\pi_n^{\mathrm{full}}\to\alpha_{\mathrm G}$.
\end{enumerate}
\end{proposition}
\begin{proof}
We first verify $t_n\asymp\log n\asymp\log m_n$ to prove Item~1 and enable our lemmas for the full code, then apply Stein's method under the null and watermarked laws for Items~2 and~3.

Since $\sigmalow,\sigmahigh,\sigmadetect>0$ are fixed, $\bar\mu_n$ is bounded below by a positive constant and $\bar\nu_n\le 1$, so $R_n=\bar\mu_n^2/\bar\nu_n\ge R_{\min}$ for a constant $R_{\min}\in(0,1)$, while $R_{\mathrm{low}}\in(0,1)$ by strict Cauchy--Schwarz. In~\eqref{eq:separation-conditions}, $nR_{\min}^{t_n}\le nR_n^{t_n}\to 0$ forces $t_n=\Omega(\log n)$, whereas $m_nR_{\mathrm{low}}^{t_n}\to\infty$ forces $m_n\to\infty$ and $t_n=O(\log m_n)$. Since $m_n<n$, we have $t_n\asymp\log n\asymp\log m_n$. Applying Lemma~\ref{lem:iso-general} with $(n,\sigma,t_n)\leftarrow(m_n,\sigmalow,t_n)$ proves Item~1, and Lemmas~\ref{lem:prc-graph}, \ref{lem:prc-moments}, \ref{lem:prc-key-conc}, and~\ref{lem:qn-conc} apply to the full code.

For Items~2 and~3, we measure normal approximation via the Wasserstein-1 and Kolmogorov distances
\[
d_{\mathrm{W}}(P,Q)\defeq\sup_{\|f\|_{\mathrm{Lip}}\le 1}\bigl|\E_P[f]-\E_Q[f]\bigr|,
\qquad
d_{\mathrm{K}}(P,Q)\defeq\sup_{x\in\R}\bigl|P((-\infty,x])-Q((-\infty,x])\bigr|,
\]
which satisfy $d_{\mathrm{K}}(P,\Normal(0,1))\le(2/\pi)^{1/4}\sqrt{d_{\mathrm{W}}(P,\Normal(0,1))}\le\sqrt{d_{\mathrm{W}}(P,\Normal(0,1))}$ by~\cite[Proposition~1.2]{ross2011}.

To prove Item~2, recall the score components $X_H,T_n,Q_n$ in~\eqref{eq:prc-score-components} (where Algorithm~\ref{alg:gzs-detector} accepts when $T_n>\sqrt2\,\tau\,Q_n$). By the conditional null law~\eqref{eq:null-conditional-law}, conditional on $(|\vy|,\wmkey)$ under $\Prob_0$ we have $T_n/Q_n\eqdist\sum_{H\in\calH}c_H\epsilon_H$, where $\epsilon_H\overset{\mathrm{iid}}{\sim}\Unif\{-1,+1\}$ and the $(|\vy|,\wmkey)$-measurable coefficients $c_H\defeq|X_H|/Q_n$ satisfy $\sum_{H\in\calH}c_H^2=1$. Applying Stein's method~\cite[Theorem~3.6; Theorem~3.5 in the arXiv version]{ross2011} with neighborhood size $1$ (as $\epsilon_H$ are independent) gives a universal constant $C>0$ such that
\[
d_{\mathrm{W}}\!\left(\Law_0\!\left(\frac{T_n}{Q_n}\,\middle|\,|\vy|,\wmkey\right),\,\Normal(0,1)\right)
\le C\!\left(\sum_{H\in\calH}c_H^3+\sqrt{\sum_{H\in\calH}c_H^4}\right)
\le 2C\max_{H\in\calH}c_H,
\]
using $\sum_H c_H^3\le\max_H c_H$ and $\sum_H c_H^4\le(\max_H c_H)^2$. Converting to $d_{\mathrm{K}}$ via Proposition~1.2 of~\cite{ross2011}, recalling $\alpha_{\mathrm G}=1-\Phi(\sqrt2\,\tau)$, and capping the probability difference at $1$ yields $|\Prob_0\{T_n>\sqrt2\,\tau\,Q_n\mid |\vy|,\wmkey\}-\alpha_{\mathrm G}|\le\min\bigl\{1,\,C'\sqrt{\max_H|X_H|/Q_n}\bigr\}$ for a universal constant $C'>0$.

Fix $\varepsilon\in(0,1/2)$, take $n$ large enough for Lemma~\ref{lem:qn-conc} at $\varepsilon\leftarrow 1/2$, and fix $\wmkey\in\mathcal{E}_{n,t_n}$. Averaging over $|\vy|$ by the tower property and Jensen's inequality lets us switch to $\Prob_1(\cdot\mid\wmkey)$, since $|\vy|$ has the same conditional law under both hypotheses (Section~\ref{app:prc-null}). With $A_{1/2}=\{|Q_n^2/V_{\wmkey}-1|\le 1/2\}$ from Lemma~\ref{lem:qn-conc}, splitting on $G_\varepsilon\defeq\{\max_H|X_H|\le\varepsilon\sqrt{V_{\wmkey}}\}\cap A_{1/2}$ (where $\max_H|X_H|/Q_n\le\sqrt2\,\varepsilon$), and then applying a union bound with Markov's inequality on $X_H^4$, Lemma~\ref{lem:prc-moments}(2), and Lemma~\ref{lem:qn-conc}, gives
\[
\begin{aligned}
\left|\Prob_0\{T_n>\sqrt2\,\tau\,Q_n\mid\wmkey\}-\alpha_{\mathrm G}\right|
&\le \E_1\!\left[\min\!\left\{1,\; C'\sqrt{\frac{\max_{H\in\calH}|X_H|}{Q_n}}\right\}\,\middle|\,\wmkey\right] \\
&\le 2^{1/4}C'\sqrt\varepsilon + \Prob_1\!\left\{\max_{H\in\calH}|X_H|>\varepsilon\sqrt{V_{\wmkey}}\,\middle|\,\wmkey\right\} + \Prob_1(A_{1/2}^c\mid\wmkey) \\
&\le 2^{1/4}C'\sqrt\varepsilon + \frac{C_4B^4\gamma_4^{t_n}}{\varepsilon^4V_{\wmkey}} + \frac{16C_4\Delta B^4\gamma_4^{t_n}}{V_{\wmkey}}.
\end{aligned}
\]
Because $t_n\asymp\log n$, $\gamma_4\in(0,1)$, and $\Delta,B$ are polylogarithmic (Lemma~\ref{lem:prc-graph}) while $V_{\wmkey}\to\infty$ in probability over $\wmkey$ (Lemma~\ref{lem:prc-key-conc}), the last two terms vanish in probability. As $\varepsilon$ is arbitrary and $\Prob_{\wmkey}(\wmkey\in\mathcal{E}_{n,t_n})\to 1$, we have $\Prob_0\{T_n>\sqrt2\,\tau\,Q_n\mid\wmkey\}\to\alpha_{\mathrm G}$ in probability over $\wmkey$, and bounded convergence proves Item~2.

Finally, for Item~3, fix $\wmkey\in\mathcal{E}_{n,t_n}$, set $\widetilde X_H\defeq X_H-\E_1[X_H\mid\wmkey]$, $s_{\wmkey}^2\defeq\Var_1(T_n\mid\wmkey)$ (positive for large $n$ since $s_{\wmkey}^2\sim V_{\wmkey}>0$), and $Z_n\defeq (T_n-\E_1[T_n\mid\wmkey])/s_{\wmkey}$. Conditional on $\wmkey$, each $\widetilde X_H$ is independent of $\{\widetilde X_{H'}:H'\notin\calH_\cap(H)\}$, where $\calH_\cap(H)=\{H'\in\calH:H\cap H'\ne\varnothing\}$ satisfies $|\calH_\cap(H)|\le\Delta$ on $\mathcal{E}_{n,t_n}$ (Lemma~\ref{lem:prc-graph}). Applying~\cite[Theorem~3.6; Theorem~3.5 in the arXiv version]{ross2011} (with the universal constant $C>0$ above) and substituting Lemma~\ref{lem:prc-moments}(1)--(2) for $j\in\{3,4\}$ yields a constant $C_1>0$ depending only on $\sigmadetect,\sigmalow,\sigmahigh$ such that
\[
\begin{aligned}
d_{\mathrm{W}}\!\left(\Law_1(Z_n\mid\wmkey),\,\Normal(0,1)\right)
&\le C\!\left(\frac{\Delta^2}{s_{\wmkey}^3}\sum_{H\in\calH}\E_1\bigl[|\widetilde X_H|^3\mid\wmkey\bigr]
   + \frac{\Delta^{3/2}}{s_{\wmkey}^2}\sqrt{\sum_{H\in\calH}\E_1\bigl[\widetilde X_H^4\mid\wmkey\bigr]}\right) \\
&\le C_1\!\left(\frac{\Delta^2B^3\gamma_3^{t_n}}{\sqrt{V_{\wmkey}}} + \frac{\Delta^{3/2}B^2\gamma_4^{t_n/2}}{\sqrt{V_{\wmkey}}}\right) \eqqcolon \delta_{n,\wmkey},
\end{aligned}
\]
whence $d_{\mathrm{K}}(\Law_1(Z_n\mid\wmkey),\Normal(0,1))\le\sqrt{\delta_{n,\wmkey}}$ by Proposition~1.2 of~\cite{ross2011}.

To replace $Q_n$ by $\sqrt{V_{\wmkey}}$, put $u_{n,\wmkey}\defeq(\sqrt2\,\tau\sqrt{V_{\wmkey}}-\E_1[T_n\mid\wmkey])/s_{\wmkey}$, so $\{T_n>\sqrt2\,\tau\,Q_n\}=\{Z_n>u_{n,\wmkey}+\sqrt2\,\tau\,(Q_n-\sqrt{V_{\wmkey}})/s_{\wmkey}\}$. Fix $\varepsilon\in(0,1/2)$. On $A_\varepsilon=\{|Q_n^2/V_{\wmkey}-1|\le\varepsilon\}$ from Lemma~\ref{lem:qn-conc}, $|\sqrt x-1|\le|x-1|$ gives $|Q_n-\sqrt{V_{\wmkey}}|\le\varepsilon\sqrt{V_{\wmkey}}$, and $s_{\wmkey}\ge\sqrt{V_{\wmkey}/2}$ for large $n$ (Lemma~\ref{lem:prc-moments}(1)) gives $|\sqrt2\,\tau\,(Q_n-\sqrt{V_{\wmkey}})/s_{\wmkey}|\le 2\tau\varepsilon$. Hence
\[
\begin{aligned}
\Prob_1\{Z_n>u_{n,\wmkey}+2\tau\varepsilon\mid\wmkey\}-\Prob_1(A_\varepsilon^c\mid\wmkey)
&\le \Prob_1\{T_n>\sqrt2\,\tau\,Q_n\mid\wmkey\} \\
&\le \Prob_1\{Z_n>u_{n,\wmkey}-2\tau\varepsilon\mid\wmkey\}+\Prob_1(A_\varepsilon^c\mid\wmkey).
\end{aligned}
\]
Using the Kolmogorov bound $\sqrt{\delta_{n,\wmkey}}$, the density bound $|\Phi(u\pm 2\tau\varepsilon)-\Phi(u)|\le 2\tau\varepsilon/\sqrt{2\pi}\le\tau\varepsilon$ (as $\Phi'\le 1/\sqrt{2\pi}$), and Lemma~\ref{lem:qn-conc} yields
\[
\left|\Prob_1\{T_n>\sqrt2\,\tau\,Q_n\mid\wmkey\}-\bigl(1-\Phi(u_{n,\wmkey})\bigr)\right|
\le \tau\varepsilon + \sqrt{\delta_{n,\wmkey}} + \frac{4C_4\Delta B^4\gamma_4^{t_n}}{\varepsilon^2V_{\wmkey}}.
\]
On $\mathcal{E}_{n,t_n}$, Lemma~\ref{lem:prc-moments}(1) gives $u_{n,\wmkey}=(1+o(1))\sqrt2\,\tau-(1+o(1))M_{\wmkey}/\sqrt{V_{\wmkey}}$. By Lemma~\ref{lem:prc-key-conc} and polynomial decay of $\gamma_3^{t_n},\gamma_4^{t_n/2}$, we have $u_{n,\wmkey}\to\sqrt2\,\tau$, $\delta_{n,\wmkey}\to 0$, and $\Delta B^4\gamma_4^{t_n}/V_{\wmkey}\to 0$ in probability over $\wmkey$. Since $\varepsilon$ is arbitrary, $\Prob_{\wmkey}(\wmkey\in\mathcal{E}_{n,t_n})\to 1$, and $\Phi$ is continuous, $\Prob_1\{T_n>\sqrt2\,\tau\,Q_n\mid\wmkey\}\to\alpha_{\mathrm G}$ in probability over $\wmkey$, and bounded convergence gives $\pi_n^{\mathrm{full}}\to\alpha_{\mathrm G}$.
\end{proof}

\subsection{Proof of Theorem~\ref{type2:thm:separation} and Corollary~\ref{type2:cor:13}}\label{app:sep-proof}

We now specialize Proposition~\ref{prop:two-level-comparison} to prove Theorem~\ref{type2:thm:separation}, and illustrate the separation with variances $1$ and $3$ in Corollary~\ref{type2:cor:13}.

\begin{proof}[Proof of Theorem~\ref{type2:thm:separation}]
Set $\sigmadetect=\sigmalow$, $m_n=\lfloor pn\rfloor$, $J\defeq J(\sigmalow)=\frac2\pi\arcsin(1/(1+\sigmalow^2))$ (Section~\ref{sec:prc-theory}), and $s_0^2\defeq\sigmalow^2(1+\sigmalow^2)$, and recall $p_n,\bar\mu_n,\bar\nu_n,R_n,R_{\mathrm{low}}$ from~\eqref{eq:mixture-reliability}. At $\sigma=\sigmalow$,~\eqref{eq:channel-moments-main} gives $\mu_{\sigmalow}(\sigmalow)=\nu_{\sigmalow}(\sigmalow)=R_{\mathrm{low}}=J$. As $\sigma^2$ increases, the arcsine argument $(1+\sigma^2+s_0^2)^{-1/2}$ in $\mu_{\sigmalow}(\sigma)$ strictly decreases while $1-s_0^2/(1+\sigma^2+s_0^2)<1$ in $\nu_{\sigmalow}(\sigma)$ strictly increases, so $\sigmalow^2<\sigmahigh^2$ yields $\mu_{\sigmalow}(\sigmahigh)<J<\nu_{\sigmalow}(\sigmahigh)<1$.

With $p_n=m_n/n=p+O(1/n)$ and $p\in(0,1)$, the limiting mixture moments $\bar\mu\defeq\lim_{n\to\infty}\bar\mu_n$, $\bar\nu\defeq\lim_{n\to\infty}\bar\nu_n$, and $R\defeq\lim_{n\to\infty}R_n=\bar\mu^2/\bar\nu$ therefore satisfy
\[
\bar\mu < J < \bar\nu < 1,
\qquad
R = \frac{\bar\mu^2}{\bar\nu} < \frac{J^2}{J} = J,
\qquad
0 < R < J < \bar\nu < 1.
\]
Hence $(1/\log(1/R),\,1/\log(1/J))$ is nonempty; fix any $\kappa$ in this interval and set $t_n=\lfloor\kappa\log n\rfloor$.

Since $R_n=R+O(1/n)$ and $t_n=O(\log n)$, we have $(R_n/R)^{t_n}=(1+O(1/n))^{O(\log n)}\to 1$, so $R_n^{t_n}\sim R^{t_n}$. Also, $p_n\le p<1$ implies $\bar\nu_n>J$ for every $n$. From $\kappa\log n-1<t_n\le\kappa\log n$ and $m_n\asymp n$, our choice of $\kappa$ verifies~\eqref{eq:separation-conditions}, since
\[
\begin{aligned}
m_nR_{\mathrm{low}}^{t_n} &= m_nJ^{t_n}\asymp n^{1-\kappa\log(1/J)}\longrightarrow\infty,\\
nR_n^{t_n} &\sim nR^{t_n}\asymp n^{1-\kappa\log(1/R)}\longrightarrow 0,\\
n\bar\nu_n^{t_n} &\ge m_nJ^{t_n}\longrightarrow\infty.
\end{aligned}
\]
Applying Proposition~\ref{prop:two-level-comparison} completes the proof.
\end{proof}

We conclude with an explicit example comparing heterogeneous and isotropic recovery errors with variances $1$ and $3$, indicating the recovery-error covariance in the superscript of the power.

\begin{corollary}[Recovery error variances $1$ and $3$]\label{type2:cor:13}
For Gunn et~al.'s detector (Algorithm~\ref{alg:gzs-detector}) with any fixed threshold $\tau>0$, let $n$ be even, $m=n/2$, $\sigmadetect^2=1$, and
\[
\md_n=\begin{pmatrix}
\Id_m & \zeros\\
\zeros & 3\Id_{n-m}
\end{pmatrix},
\qquad
t_n=\left\lfloor\frac{\log m-\log\log m}{\log 3}\right\rfloor.
\]
Then, with $\alpha_{\mathrm G}=1-\Phi(\sqrt2\,\tau)$,
\[
\pi_n^{\mathrm{full},\Id_n}\longrightarrow 1,
\qquad
\pi_n^{\mathrm{full},\md_n}\longrightarrow\alpha_{\mathrm G},
\qquad
\pi_n^{\mathrm{sel},\md_n}\longrightarrow 1.
\]
\end{corollary}
\begin{proof}
Here $\sigmadetect=\sigmalow=1$, $\sigmahigh=\sqrt 3$, and $p_n=1/2$, so the mixture quantities $\bar\mu_n=\bar\mu$, $\bar\nu_n=\bar\nu$, and $R_n=R$ in~\eqref{eq:mixture-reliability} are constant. Direct substitution into~\eqref{eq:channel-moments-main} yields $J=J(1)=\frac2\pi\arcsin(1/2)=1/3$, $\mu_1(\sqrt 3)=\frac2\pi\arcsin(1/\sqrt 6)$, and $\nu_1(\sqrt 3)=\frac2\pi\arcsin(2/3)>1/3$, so
\[
\bar\mu=\frac12\!\left[\frac13+\frac2\pi\arcsin\!\left(\frac{1}{\sqrt 6}\right)\right],
\qquad
\bar\nu=\frac12\!\left[\frac13+\frac2\pi\arcsin\!\left(\frac23\right)\right] > \frac13.
\]
Hence $R=\bar\mu^2/\bar\nu\approx 0.2263874699<1/3$ and $\beta\defeq\log(1/R)/\log 3\approx 1.3521669968>1$. From the definition of $t_n$, we have $2\le t_n=O(\log n)$ for large $n$ and $\log m\le m3^{-t_n}<3\log m$.

Under isotropic error $\Id_n$, we have $nJ(1)^{t_n}=2m3^{-t_n}\ge 2\log m\to\infty$, so Theorem~\ref{type2:thm:iso} gives $\pi_n^{\mathrm{full},\Id_n}\to 1$. Under $\md_n$, we have $mR_{\mathrm{low}}^{t_n}=m3^{-t_n}\ge\log m\to\infty$ and, because $\bar\nu>1/3$, $n\bar\nu^{t_n}\ge n3^{-t_n}=2m3^{-t_n}\to\infty$. Moreover, $3^{-t_n}\asymp(\log m)/m$ and $R=3^{-\beta}$ with $\beta>1$ yield
\[
nR^{t_n} = 2m\bigl(3^{-t_n}\bigr)^\beta \asymp m\left(\frac{\log m}{m}\right)^\beta \asymp n^{1-\beta}(\log n)^\beta \longrightarrow 0.
\]
The regime conditions~\eqref{eq:separation-conditions} hold, so Proposition~\ref{prop:two-level-comparison} yields $\pi_n^{\mathrm{full},\md_n}\to\alpha_{\mathrm G}$ and $\pi_n^{\mathrm{sel},\md_n}\to 1$.
\end{proof}

Even with this constant variance gap, raising half the coordinate error variances from $1$ to $3$ drives the full-code detection probability down to its limiting false-positive probability $\alpha_{\mathrm G}$, while the selected-code detection probability still tends to $1$. This asymptotic separation operates at logarithmic parity-check sparsity; our image experiments use fixed sparsity $t=3$.

%% file: paper_sections/basis_estimation_appendix.tex
\section{Subspace estimation and dimension selection}\label{app:subspace-estimation}
\subsection{Estimating the error second moment}\label{app:basis-estimation}
For the Fourier recovery errors $\ve_{i,a}$ from Section~\ref{sec:learn-subspace}, with $N$ source images and $A$ edits per source, the empirical moments are
\begin{equation}\label{eq:estimated-moments}
\begin{aligned}
\widehat\vmu&\defeq \frac1{NA}\sum_{i\in[N]}\sum_{a\in[A]}\ve_{i,a},\\
\widehat\mc&\defeq \frac1{NA}\sum_{i\in[N]}\sum_{a\in[A]}
(\ve_{i,a}-\widehat\vmu)(\ve_{i,a}-\widehat\vmu)^\top.
\end{aligned}
\end{equation}
We use $A=16$ in our experiments, with every source--edit pair weighted equally. The 40,000 error vectors come from 2,500 source images; errors from different edits of one image are dependent.
The empirical correlations are
$\widehat\mr_{j\ell}\defeq\widehat\mc_{j\ell}/\sqrt{\widehat\mc_{jj}\widehat\mc_{\ell\ell}}$.
For Figure~\ref{fig:fourier-error-covariance}, frequency separation is the shortest Euclidean distance on the periodic Fourier grid, with conjugate frequencies identified.

Let $N_k(j)$ contain the $k$ other coordinates with largest absolute empirical correlation with coordinate $j$, breaking ties by index. Define the symmetric mask $\ma_k$ by
\[
(\ma_k)_{j\ell}\defeq
\begin{cases}
1,&j=\ell\ \text{or}\ \bigl(\ell\in N_k(j)\ \text{and}\ j\in N_k(\ell)\bigr),\\
0,&\text{otherwise}.
\end{cases}
\]
Substituting this mask into \eqref{eq:regularized-moment} gives the second-moment estimate.

\input{paper_sections/dimension_selection_appendix}

%% file: paper_sections/dimension_selection_appendix.tex
\subsection{The dimension criterion}\label{app:dimension-selection}

\paragraph{Motivation.}

To motivate the heuristic dimension selector~\eqref{eq:dimension-score}, consider an idealized hard-decision detector on an $s$-dimensional subspace. Given a PRC key $\wmkey$ with one-time-pad signs $o_\ell\defeq 1-2\prcotp_\ell\in\{-1,+1\}$ and $r$ parity checks $H_1,\ldots,H_r\subseteq[s]$ of size $t=3$, let $\vz,\vy\in\R^s$ denote the projected initial and recovered latents after editing and diffusion inversion. Define the binary parity-check outcomes $V_j\defeq\prod_{\ell\in H_j}o_\ell\sgn(\vy_\ell)\in\{-1,+1\}$ for $j\in[r]$, and set
\[
    L\defeq\frac{1}{\sqrt r}\sum_{j=1}^r V_j,
    \qquad
    \tau_\alpha\defeq\sqrt{2\log(1/\alpha)}.
\]
Let $\Prob_0$ denote the null law (an un-watermarked image) and $\Prob_1$ the alternative law (a watermarked image subjected to editing and inversion).

By definition of the PRC (Appendix~\ref{app:prc-null}), before editing and inversion the watermarked latent has coordinates $\vz_\ell=o_\ell\vu_\ell e_\ell|G_\ell|$, where $G_1,\ldots,G_s\overset{\mathrm{iid}}{\sim}\Normal(0,1)$, the noiseless codeword $\vu\in\{-1,+1\}^s$ satisfies $\prod_{\ell\in H_j}\vu_\ell=1$ for every $j\in[r]$, and the encoding flips $e_\ell\in\{-1,+1\}$ are independent across $\ell\in[s]$ with $\E[e_\ell]=1-2\eta_s$, independent of $(\wmkey,\vu)$. Likewise, an un-watermarked Gaussian latent $\vz\sim\Normal(\zeros,\Id_s)$ has independent uniform coordinate signs by construction. However, the detector observes the recovered latent $\vy$ rather than $\vz$, so deriving a tractable criterion requires modeling how editing and diffusion inversion perturb the coordinate signs. In practice, real edits and nonlinear inversion can correlate sign flips across subspace coordinates, depend on the generated image (and hence on $\vu$), and corrupt different basis directions at unequal rates (making a check's true mean depend on which coordinates $\wmkey$ selects).

We therefore derive our heuristic dimension selector~\eqref{eq:dimension-score} under a simplified channel assumption for editing and inversion. Write $\signagree_\ell\defeq\sgn(\vz_\ell)\sgn(\vy_\ell)\in\{-1,+1\}$ for the recovery sign agreement on coordinate $\ell\in[s]$ (as in Section~\ref{sec:dimension}). Under $\Prob_0$, we assume that the recovered coordinate signs $\sgn(\vy_\ell)$ remain independent and uniform on $\{-1,+1\}$. Under $\Prob_1$, we assume that the recovery sign agreements $(\signagree_\ell)_{\ell\in[s]}$ are independent across coordinates, independent of $(\wmkey,\vu)$ and the encoding flips $(e_\ell)_{\ell\in[s]}$, and homogeneous across coordinates, so that every triple has the same expected recovery parity agreement $b\defeq\E[\prod_{\ell\in H_j}\signagree_\ell]>0$. All remaining properties below hold by definition of the PRC.

Under the null, independent uniform coordinate signs and the full row rank of the parity-check matrix\footnote{Recall from Section~\ref{sec:prc-prelim} that the PRC key specifies $r$ parity-check supports $H_1,\ldots,H_r\subseteq[s]$; the \emph{parity-check matrix} is the $r\times s$ binary matrix over $\mathbb{F}_2$ whose $\ell$th row is the indicator vector of $H_\ell$. In the triangular construction of Gunn et~al.~\cite[Algorithm~1]{prc} (Appendix~\ref{app:gaussian-prc}), before a final random coordinate permutation, each check introduces one new coordinate together with $t-1$ earlier coordinates, so the matrix is triangular with ones on its pivot diagonal and therefore has full row rank $r$ (which permuting columns preserves).} 
imply that the parity outcomes $V_1,\ldots,V_r$ are independent uniform signs despite overlapping supports.

Under the alternative, since $\prod_{\ell\in H_j}\vu_\ell=1$ by definition of the PRC, we have $V_j=\prod_{\ell\in H_j}e_\ell\signagree_\ell$. Because the encoding flips $e_\ell$ are independent with mean $1-2\eta_s$ and independent of $(\wmkey,\vu)$, our recovery-channel assumption implies that the recovered coordinate signs $\sgn(\vy_\ell)$ are independent conditional on $(\wmkey,\vu)$ and that each parity outcome $V_j$ has constant conditional mean $m\defeq(1-2\eta_s)^3 b>0$, independent of $(\wmkey,\vu)$. Only checks with overlapping supports contribute to the conditional covariance. Let $N_{\cap}(\wmkey)$ denote the number of unordered pairs of overlapping checks. Since $|V_j|=1$, each check has variance at most~$1$, disjoint checks are conditionally independent, and each overlapping pair has covariance at most~$1$, giving
\[
    \operatorname{Var}_1\!\left(
    \sum_{j=1}^r V_j\mid\wmkey,\vu\right)
    \le r+2N_{\cap}(\wmkey).
\]

In Gunn et~al.'s construction, before the final coordinate
permutation, each check $j\in[r]$ contains one new coordinate $s-r+j$ (absent from earlier checks) and
two uniformly sampled earlier coordinates from $[s-r+j-1]$. Thus, for
$i<j$, a union bound over the two sampled coordinates hitting check $i$'s three coordinates shows that the probability that checks $i$ and $j$ overlap
is at most $6/(s-r+j-1)$, giving
\[
    \E_{\wmkey}N_{\cap}(\wmkey)
    \le 6\sum_{j=2}^r\frac{j-1}{s-r+j-1}
    \le 6r.
\]
Since the conditional mean of the sum is $rm$ (independent of $\wmkey$ and $\vu$), the law
of total variance gives $\E_1 L=\sqrt r\,m$ and
$\operatorname{Var}_1(L)=\frac1r\E[\operatorname{Var}_1(\sum_{j=1}^r V_j\mid\wmkey,\vu)]\le\frac1r(r+12r)=13$, averaging over key
generation. Applying Hoeffding's inequality under the
null and Chebyshev's inequality under the alternative,
we obtain
\[
    \Prob_0\{L>\tau_\alpha\}\le\alpha,
    \qquad
    \Prob_1\{L\le\tau_\alpha\}
    \le\frac{13}{(\sqrt r\,m-\tau_\alpha)^2},
\]
where the second inequality holds whenever
$\sqrt r\,m>\tau_\alpha$.
Thus, increasing $\sqrt r\,m$ improves the bound on
the probability of missing a watermark at a fixed
false-positive level.

Substituting $m=(1-2\eta_s)^3b$, estimating $b$ by $\widehat b_{k,a}(s)$, setting $r=r_s$, and taking the minimum over edits yields the heuristic dimension selector~\eqref{eq:dimension-score}, which we use as a fast surrogate for the power of the PRC detector. In our experiments, the detector calibrates its threshold empirically on un-watermarked images rather than using $\tau_\alpha$, so the idealized channel model above is used solely to motivate~\eqref{eq:dimension-score}.
\paragraph{Efficient computation.}
Computing $\widehat b_{k,a}(s)$ by enumerating all triples
takes cubic time in $s$. Instead, let
\[
L_{k,i,a}(s)\defeq
\sum_{j\in[s]}\signagree_{k,i,a,j}.
\]
Since $\signagree_{k,i,a,j}^2=1$ (and hence $\signagree_{k,i,a,j}^3=\signagree_{k,i,a,j}$), expanding the cube and collecting the single-index terms ($L_{k,i,a}(s)$) and two-index terms ($3(s-1)L_{k,i,a}(s)$) gives
\[
6\sum_{1\le j<\ell<r\le s}
\signagree_{k,i,a,j}
\signagree_{k,i,a,\ell}
\signagree_{k,i,a,r}
=
L_{k,i,a}(s)^3-(3s-2)L_{k,i,a}(s).
\]
Consequently,
\begin{equation}\label{eq:empirical-parity}
\widehat b_{k,a}(s)
=
\frac{1}{N_{\mathrm{val}}}
\sum_{i\in[N_{\mathrm{val}}]}
\frac{L_{k,i,a}(s)^3-(3s-2)L_{k,i,a}(s)}
{s(s-1)(s-2)}.
\end{equation}
For each $k$, once the coordinate agreements are available,
prefix sums evaluate \eqref{eq:empirical-parity} for all
candidate dimensions in $O(d)$ time per image and edit.

\paragraph{PRC parameters.}
For parity-check sparsity $t=3$ and the fixed internal key-generation
parameter $F=10^{-5}$, the PRC construction uses
\[
\lambda_{s,3}\defeq
\left\lfloor\log_2\binom{s}{3}\right\rfloor,
\qquad
r_s\defeq s-2\lambda_{s,3}-17,
\qquad
\eta_s\defeq 1-2^{-1/\lambda_{s,3}}.
\]
Here $17$ is the value of  $\lceil\log_2(1/F)\rceil$, which is the constant offset in the number of unconstrained initial coordinates reserved by Gunn et~al.'s key generator~\cite[Algorithm~1]{prc} (see Appendix~\ref{app:gaussian-prc}; $F$ does not govern our calibrated operating false-positive rate $\alpha$).
For each $k\in\{0,4,8,16,32\}$, we select $s_k$ by maximizing
\eqref{eq:dimension-score} over $s\in[44,d]$ as in~\eqref{eq:dimension-choice},
breaking ties in favor of smaller $s$.
We then select $k$ based on the mean detection AUC
of the resulting watermarks on validation images,
as described in Section~\ref{sec:dimension}.

%% file: paper_sections/rank_calibration.tex
\section{False-positive calibration}\label{app:rank-calibration}
Once the basis, keys, and scoring rule are fixed, we choose a threshold from independent un-watermarked scores. The following standard rank argument gives the false-positive guarantee in Section~\ref{sec:prc-prelim} without assuming a Gaussian score distribution.

\paragraph{Threshold selection.}
We choose the detection threshold $\tau$ to control the false-positive rate. Fix the basis, dimension, key, and scoring rule, and compute scores $(S_i)_{i\in[N]}$ on independent un-watermarked calibration images. For a target rate $\alpha\in(0,1)$ with $N+1\ge1/\alpha$, set $\tau\defeq S_{(\ell)}$, where $S_{(\ell)}$ is the $\ell$th smallest score and $\ell\defeq \lceil(1-\alpha)(N+1)\rceil$. For an independent un-watermarked image from the same distribution, the standard rank argument in Lemma~\ref{lem:cal} gives
\begin{equation}\label{eq:prelim-rank}
    \Prob\{S_{\mathrm{new}}>\tau\}
    \leq\frac{N+1-\ell}{N+1}\leq\alpha.
\end{equation}
The probability is over the calibration sample and the new image.

\begin{lemma}[Rank calibration]\label{lem:cal}
Let $(S_i)_{i\in[N+1]}$ be exchangeable real scores from a fixed scoring rule, fix $\ell\in[N]$, and let $S_{(\ell)}$ be the $\ell$th smallest of the first $N$ scores. Then
\[
\Prob\{S_{N+1}>S_{(\ell)}\}\le\frac{N+1-\ell}{N+1}.
\]
Equality holds when the scores are almost surely distinct.
\end{lemma}
\begin{proof}
Break ties using independent continuous random variables. Exchangeability makes the resulting rank of $S_{N+1}$ uniform on $[N+1]$. Strictly exceeding the calibration order statistic implies that this rank exceeds $\ell$, an event of probability $(N+1-\ell)/(N+1)$. With distinct scores, the implication is an equivalence.
\end{proof}

Choosing $\ell$ so that $(N+1-\ell)/(N+1)\le\alpha$ controls the false-positive probability at level $\alpha$, averaged over the calibration scores and a new exchangeable score.

%% file: paper_sections/computational_guarantee.tex
\section{Computational undetectability}\label{sec:distribution}\label{app:computational-guarantee}
\subsection{Proof of Proposition~\ref{prop:subspace-law}}
\begin{proof}
Condition on $\muu$. By the Gaussian decomposition in Section~\ref{sec:bases}, the coordinates $\muu^\top\vz$ are independent standard normals and independent of $(\Id_d-\muu\muu^\top)\vz$. Their signs are independent uniform elements of $\{-1,+1\}$, independent of their magnitudes. Replacing those signs by the independent uniform sign vector $\vc$ therefore satisfies $\vc\odot|\muu^\top\vz|\eqdist\muu^\top\vz$ jointly with $(\Id_d-\muu\muu^\top)\vz$, which preserves the joint distribution of the two orthogonal projections and therefore of their sum $\vz'=\muu(\vc\odot|\muu^\top\vz|)+(\Id_d-\muu\muu^\top)\vz\sim\Normal(\zeros,\Id_d)$.
\end{proof}
\subsection{Computational undetectability}\label{app:prc-undetectability}
We apply the argument of Gunn et~al.~\cite[Theorem~1]{prc}.
Select the basis $\muu$ and dimension $s$ before drawing a fresh deployment key.
Conditional on this choice, assume that polynomially many PRC codewords under
one key are computationally indistinguishable from independent uniform signs.
Embedding~\eqref{eq:subspace-embed} and image generation are efficient
randomized computations: given oracle access to sign vectors $\vc\in\{-1,+1\}^s$ (either PRC codewords or independent uniform signs), an efficient reduction answers each adaptive prompt query $p$ by requesting a fresh $\vc$, drawing $\vz\sim\Normal(\zeros,\Id_d)$, forming $\vz'$ via~\eqref{eq:subspace-embed}, and returning $\Gen(\vz')$. Thus, any efficient distinguisher for the resulting
images, even with adaptive prompt queries, would distinguish the codewords
with the same advantage. With uniform signs, Proposition~\ref{prop:subspace-law}
recovers the standard Gaussian latent distribution. Our construction therefore
inherits the PRC's computational undetectability.

Christ and Gunn~\cite{prccodes} establish the required PRC pseudorandomness
under the learning parity with noise (LPN) and planted XOR hardness
assumptions, for the parameter ranges in their theorem.
For finite-precision implementations, the reduction compares PRC and uniform
signs in the same computation; any discrepancy between the uniform-sign
reference and the un-watermarked generator contributes separately to the
distinguishing advantage.

\subsection{Classifier AUC and distinguishing advantage}\label{app:classifier-advantage}
The classifiers in Section~\ref{sec:classification-results} provide
an empirical test of the undetectability requirement in
Section~\ref{sec:properties} and Appendix~\ref{app:watermark-properties}.
For a fixed score function $h$, let $I^+$ and $I^-$ be independent
watermarked and un-watermarked images with the same prompt distribution.
Write
\[
 A(h)\defeq\Prob\{h(I^+)>h(I^-)\}
       +\tfrac12\Prob\{h(I^+)=h(I^-)\}.
\]
Given an image $I$, sample an independent un-watermarked reference
$I^-$ and output one if $h(I)>h(I^-)$, breaking ties with a fair coin.
This test outputs one with probability $A(h)$ on watermarked images
and $1/2$ on un-watermarked images, by symmetry of the two independent
un-watermarked scores. Its distinguishing advantage is therefore
$|A(h)-1/2|$. The test is polynomial-time whenever the score function
and the un-watermarked sampler are polynomial-time.

To apply this observation to the oracle definition, the classifier's
training procedure must use the access allowed there. One may train
on oracle outputs and independently generated ordinary outputs, then
evaluate on separate oracle queries. A formal violation requires
non-negligible advantage as the security parameter grows, averaged
over key generation and the randomness of the entire procedure.
Our experiments use fixed parameters and four key settings per dataset.
They demonstrate efficient empirical distinguishability for TreeRing,
RingID, and HSTR under the stated protocol. They do not measure this
asymptotic dependence, and near-chance classifier AUC does not itself
prove computational undetectability.

%% file: paper_sections/implementation_details.tex
\section{Released implementations and evaluation adaptations}\label{app:implementations}

\paragraph{Source implementations.}
We use the released \texttt{SFWMark} code for HSTR and RingID and \texttt{PRC-Watermark} for \GZSPRC{} and the TreeRing baseline evaluated by Gunn et~al. The source repositories are \url{https://github.com/thomas11809/SFWMark} (revision \texttt{78666128}) and \url{https://github.com/XuandongZhao/PRC-Watermark} (revision \texttt{3f372c1d}). Full commit identifiers and source-file hashes are retained with the experiment configuration. Our Fourier-subspace and learned-subspace constructions use the PRC routines and diffusion pipeline from \texttt{PRC-Watermark} with the subspace and dimension selection described in Sections~\ref{sec:learn-subspace} and~\ref{sec:dimension}.

\paragraph{Generation.}
All methods use Stable Diffusion 2.1-base at $512\times512$ resolution, FP32 arithmetic, and 50 generation steps. For the released baselines, we retain the following generation settings.
\begin{center}
\small
\begin{tabular}{p{0.26\textwidth}>{\raggedright\arraybackslash}p{0.32\textwidth}>{\raggedright\arraybackslash}p{0.30\textwidth}}\toprule
Setting & \GZSPRC{}, TreeRing, and our methods & HSTR and RingID\\\midrule
Scheduler & DPM-Solver++, order 1 & DDIM, $\eta=0$\\
Guidance scale & $3.0$ & $7.5$\\
Timestep spacing & \texttt{linspace} & \texttt{leading}\\
First / last model timestep & $999$ / $20$ & $981$ / $1$\\
Diffusers version & \texttt{0.21.4} & \texttt{0.32.2}\\\bottomrule
\end{tabular}
\end{center}
Both profiles use the same discrete noise schedule. First-order deterministic DPM-Solver and DPM-Solver++ coincide with deterministic DDIM when the timesteps and model predictions agree~\cite{dpmsolver,dpmsolverpp,ddim}. The two released configurations nevertheless differ in timestep spacing and guidance. We therefore retain an un-watermarked control for each generation profile when evaluating image quality and classifier distinguishability.

\paragraph{Recovery budget.}
Every method uses one VAE posterior-mode encoding per image, 50 inversion steps, and an empty recovery prompt. We disable the optional VAE decoder refinement in the Gunn pipeline. \GZSPRC{} and our methods retain the released inversion routine with \texttt{inv\_order=0} and guidance $3.0$. TreeRing retains the Gunn repository's DDIM inversion with guidance $1.0$. HSTR and RingID retain the SFW routine with guidance $0$.

\paragraph{Gaussian Shading++.}
We reproduce GS++ from its paper~\cite{shadepp}, adapting the released
Gaussian Shading code~\cite{shade}.\footnote{\url{https://github.com/bsmhmmlf/Gaussian-Shading}, revision \texttt{09c678fa}.}
The first two latent channels encode a random 32-bit seed in an
8,192-coordinate PRC; the other two encode a 256-bit message, with
32 repetitions per bit. Our numerical PRC choices use Gunn's triangular
construction with sparsity $3$, 8,124 parity checks, encoding noise
$1-2^{-1/36}$, and eight belief-propagation iterations followed by
order-zero ordered-statistics decoding. The seed code has no fixed test
bits or one-time pad. We derive a ChaCha20 key by hashing the seed and
secret with SHA-256, and use the posterior-expectation decoder with
noise variance $3/2$. Detection takes the largest bit agreement over
2,048 registered messages; the image-specific seed and message are
not supplied to the detector.

GS++ generation uses the Gunn pipeline's first-order DPM-Solver++
profile with guidance $7.5$. Recovery uses the same pipeline with
guidance $3.0$ and the common budget above, in place of the Exact
Inversion procedure used in the GS++ paper. We fix these implementation
choices before evaluation and use four independently drawn deployment
keys for robustness, quality, and classifier measurements.

\paragraph{Watermark presence detection.}
The detector receives the registered secret key or template bank, but neither the realized PRC codeword nor the template identity used for an image. Each template method searches all 2,048 registered templates. In particular, TreeRing extends the released single-template comparison to a bank of independently generated templates while retaining its random Fourier pattern, radius 10, channel 0, and complex $L^1$ distance. HSTR and RingID retain their released pattern construction, masks, channel comparison, and complex $L^1$ distance, evaluated over the full bank. This common presence-detection task differs from verification supplied with the correct template.

For \GZSPRC{}, we retain the full-dimensional spatial embedding, posterior variance $1.5$, and soft parity-check evidence. We express the released detection inequality as a scalar score and calibrate its threshold empirically. We evaluate the PRC detector without the additional message-decoding route used by the released decoding script. Our subspace methods use zero-bit PRCs and the coordinatewise recovery error variance estimates described in the main text.

In Algorithm~\ref{alg:subspace-watermark}, we replace each fitted variance
$\sigmadetectcoord{j}^2$ by $\max\{10^{-8},\sigmadetectcoord{j}^2\}$.
We set an empirical correlation in Appendix~\ref{app:basis-estimation}
to zero when its denominator is zero. Before evaluating $\atanh$ in
\eqref{eq:prelim-stat}, we clip each $q_H$ to have absolute value
at most $1-10^{-12}$. If the score's denominator is zero,
we return $S=0$.

All methods use separate calibration sources to set their detection thresholds at the same nominal $1\%$ mixture FPR. For template methods, calibration follows the full bank search. We replace the released fixed or internally derived decision thresholds with these calibrated thresholds, and evaluate all methods on the same frozen source groups and edit conditions. Basis fitting, recovery error variance estimation,
hyperparameter selection, calibration, and final
evaluation use disjoint data splits.

%% file: paper_sections/experimental_details.tex
\section{Experimental protocol}\label{app:experimental-details}

\paragraph{Detection metrics.}
For independent watermarked and un-watermarked scores $S^+$ and $S^-$, the true-positive rate (TPR), false-positive rate (FPR), and area under the receiver operating characteristic curve (AUC) are
\[
\begin{aligned}
\operatorname{TPR}(\tau)&\defeq \Prob\{S^+>\tau\},
&\operatorname{FPR}(\tau)&\defeq \Prob\{S^->\tau\},\\
\operatorname{AUC}&\defeq \Prob\{S^+>S^-\}+\tfrac12\Prob\{S^+=S^-\}.
\end{aligned}
\]

\paragraph{Separating the data.}
We split the data before fitting any method. All captions of a COCO photograph stay in the same split. We also keep together prompts that match after text normalization or produce the same token sequence, including matches across datasets. Sources inspected during earlier method development are excluded from the test set. Basis learning, estimation of coordinatewise recovery error variances, method validation, calibration, and testing use disjoint source groups.

\paragraph{Training.}
The 2,500 images used to learn the basis were generated from SDP prompts and comprise 2,100 un-watermarked images and 400 \GZSPRC{} images from earlier generations. We compute each recovery error relative to the image's saved initial latent. Sixteen equally weighted edits per image give 40,000 error vectors. These images are used only to learn the candidate bases, which are reused for both MS-COCO and SDP. A separate set of 256 un-watermarked images per dataset estimates the coordinate error variances under $\widehat\vz=\vz+\vxi$. Applying all 16 edits to each image gives $N_{\mathrm{var}}=256\cdot16=4096$ equally weighted receiver error vectors in Algorithm~\ref{alg:subspace-watermark}.

\paragraph{Validation.}
We use 256 separate images per dataset to choose the dimension $s$ by the criterion in Section~\ref{sec:dimension}. We compare $k\in\{0,4,8,16,32\}$ using watermarked images generated from 32 of these validation prompts, selecting the value with the largest mean detection AUC across the 16 edits and breaking ties in favor of smaller $k$. Each candidate uses four temporary PRC keys for marked validation. The selected values are $k=8$ on both datasets, with $s=1351$ on COCO and $s=1301$ on SDP. After fixing these choices, we draw four fresh deployment keys per dataset for the learned method's robustness evaluation. The Fourier construction uses $s=1019$ and $s=1136$, respectively.

\paragraph{Calibration and testing.}
The calibration set contains 2,000 un-watermarked images per dataset with 125 assigned to each edit. Images are also balanced across the four fixed key settings used in the experiment. Each setting specifies a PRC key for GZS-PRC and our
subspace methods, or a template bank for TreeRing,
RingID, and HSTR.  We set each method's threshold using these calibration scores. The rank guarantee in Appendix~\ref{app:rank-calibration} assumes exchangeability; for this stratified benchmark, we target the nominal mixture FPR and report the realized test FPR separately. All bases, dimensions, error variances, keys, template banks, and thresholds are fixed before testing.

The test set uses the same prompts across methods. A watermarked image and its un-watermarked control may share a test prompt. Neither is used for training, validation, or calibration. Each watermarked image receives all 16 edits, while each un-watermarked image receives one assigned edit. We report the mean detection rate across edits. The 95\% confidence intervals use 2,000 bootstrap resamples of test images, keeping all edits of each image together.

\paragraph{Edit parameters.}
Table~\ref{tab:edit-parameters} specifies the 16 transformations. The first eleven follow the released SFW attack operators. We retain their Gaussian-noise conversion to \texttt{uint8}, including wraparound, and the same implementation for every method. The added crop--resize operators remove the stated border on each side and resize bicubically to $512\times512$. Central zoom samples coordinates at scale $0.95$ about the image center. Translation and smooth warp use bilinear interpolation with nearest-boundary extension. For pixel coordinates $(x,y)\in[0,511]^2$, the smooth warp samples the input at
\[
\left(x+6\sin\!\left(2\pi\left(1.37\frac{y}{511}+0.31\right)\right),\;
y+6\sin\!\left(2\pi\left(1.91\frac{x}{511}+0.73\right)\right)\right).
\]

\begin{table}[htbp]\centering\small
\begin{tabular}{ll}\toprule
Edit & Parameter\\\midrule
Brightness & Multiplicative factor $6$\\
Contrast & Factor $0.5$\\
JPEG & Quality $25$\\
Gaussian blur & Radius $5$\\
Gaussian noise & Standard-deviation parameter $0.05$\\
BM3D & Noise parameter $0.1$\\
VAE-B & Ball\'e hyperprior compression, quality $3$\\
VAE-C & Cheng anchor compression, quality $3$\\
Diffusion regeneration & Released regeneration model, noise step $60$\\
Center crop & Area-ratio parameter $0.5$\\
Random crop & Area-ratio parameter $0.7$\\\midrule
Crop--resize (15 px) & Remove $15$ pixels from each border\\
Crop--resize (6 px) & Remove $6$ pixels from each border\\
Central zoom & Coordinate scale $0.95$ about the center\\
Smooth warp & Sinusoidal displacement of amplitude $6$ pixels\\
Translation & Horizontal shift of $6$ pixels\\\bottomrule
\end{tabular}
\caption{The fixed edit suite. All outputs retain $512\times512$ resolution.}\label{tab:edit-parameters}
\end{table}

\paragraph{Subspace diagnostics.}
Figures~\ref{fig:inversion-error} and~\ref{fig:data-variance} use 24 un-watermarked images per dataset from the variance-estimation set, with the deployed Fourier and learned bases. Variances are computed across images in each direction and averaged over consecutive blocks of 256 Fourier directions in increasing frequency order. Trajectories include the VAE data latent and all 50 inversion updates. We compare edited and clean trajectories; final recovery error instead compares the edited recovered latent with the saved initial latent. The full-space comparison uses $\mp=\Id_d$ and $s=d$. Pointwise $95\%$ intervals use 2,000 bootstrap resamples of images, retaining all edits and inversion steps of an image together and holding the bases fixed.

\paragraph{Quality measurements and image examples.}
The quality cohorts use common prompt groups across all seven watermark methods. They are drawn from the development image pool separately from the held-out detection cohort. We use Inception features from the same network for every image and retain the same 5,000-photograph COCO reference. The learned method's image-quality and classifier studies use the four keys per dataset retained from marked validation; robustness uses the fresh deployment keys described above. The displayed images and edits are saved experiment outputs, resized only for layout. For Figure~\ref{fig:watermarked-examples}, we select two neutral prompts from the development pool after inspecting the outputs of all seven methods. The edit examples in Figure~\ref{fig:edit-examples} and Appendix~\ref{app:image-examples} use three un-watermarked development images with different subjects. These selections do not enter any quantitative metric or fitted choice.

\paragraph{Classifier data.}
Training, validation, and test prompts are disjoint. Validation and test prompts are matched across classes. Training prompts are fully matched on COCO; on SDP, 1,500 of the 2,000 prompts per class are shared. Testing uses the last 512 prompts of the 1,024-prompt robustness set, excluded from classifier development. Image classifiers reuse the latent classifiers' test prompts; all image-model choices use training and validation data.

\paragraph{Latent-classifier training.}
We train ResNet-18 from scratch on $4\times64\times64$ clean recovered latents, with four input channels and one output. Fourier inputs use a centered orthonormal two-dimensional transform per channel followed by $\log(1+|\cdot|^2)$. Training-set means and variances standardize raw inputs by channel and Fourier inputs by coordinate. All methods use AdamW with batch size 32 and weight decay $10^{-4}$. Raw models train for 40 epochs at learning rate $10^{-4}$; Fourier models train for 20 epochs at $10^{-3}$. We select the epoch with the highest validation AUC for each configuration.

\paragraph{Image-classifier training.}
The image ResNet uses bilinearly resized $256\times256$ RGB inputs, standardized by training-set channel means and variances. We train from scratch for 20 epochs with AdamW, learning rate $10^{-3}$, weight decay $10^{-4}$, and batch size 32. For the other two classifiers, we compute Fourier log-power from the $512\times512$ RGB images and average $4\times4$ frequency blocks. We standardize each feature on training data and rank features by the absolute difference between the two training-class means. Validation AUC selects the feature count from $\{32,128,512,2048\}$ and logistic-regression parameter $C\in\{0.01,0.1,1\}$. The neural classifier uses these same features, a hidden layer of width 32 with ReLU activations and dropout $0.5$, and one output. It trains for 40 epochs with AdamW, learning rate $10^{-3}$, weight decay $10^{-2}$, and batch size 64. Validation AUC selects each neural model's epoch; labels fix the score direction.

The sample standard deviations in Tables~\ref{tab:classification} and~\ref{tab:image-classification} measure variation across three training seeds on a fixed test set, not test-sampling uncertainty.

%% file: paper_sections/additional_experiments.tex
\section{Additional experimental results}\label{app:additional-experiments}
We give the subspace diagnostics supporting Section~\ref{sec:frequency}, controls for receiver fitting and subspace choice, and complete per-edit and classifier results. Appendix~\ref{app:experimental-details} specifies the common protocol.

\subsection{Complete aggregate results}\label{app:aggregate-results}
Table~\ref{tab:current-detection} gives the detection confidence intervals
and realized false-positive rates accompanying
Table~\ref{tab:robustness-distinguishability}.
Table~\ref{tab:classifier-summary} reports the image-quality and classifier
comparison with variation across training seeds. The classifier inputs
and training procedure are specified in Appendix~\ref{app:experimental-details}.
\input{paper_sections/experiment_tables/detection}
\input{paper_sections/experiment_tables/classifier_summary}
\FloatBarrier

\subsection{Data variance and recovery error}\label{app:subspace-diagnostics}
\begin{figure}[!htbp]\centering
\includegraphics[width=.96\textwidth]{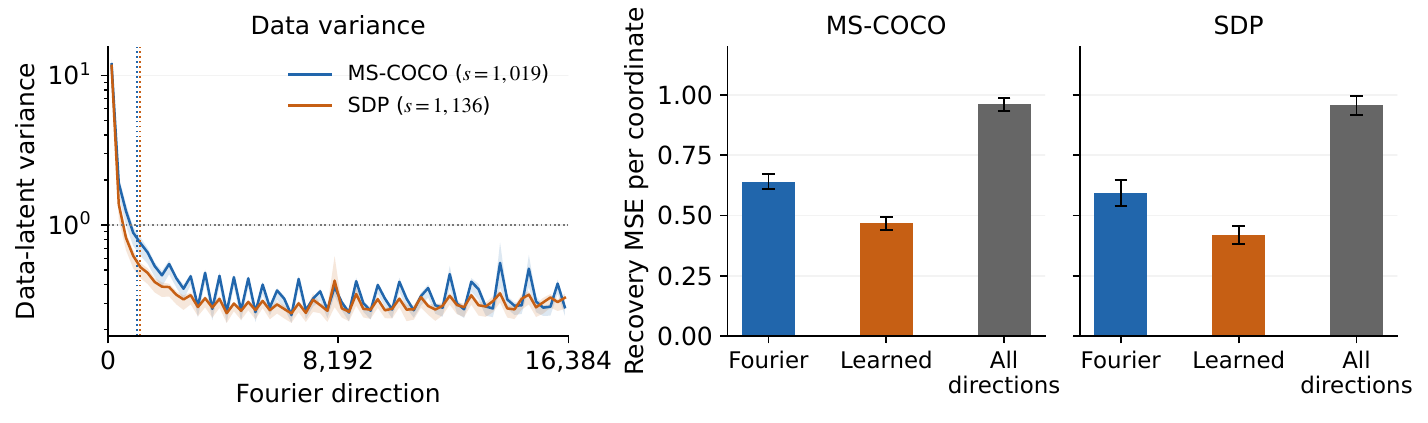}
\caption{Data variance and recovery error on MS-COCO and SDP (24 un-watermarked development images each). Left, variance averaged over blocks of 256 Fourier directions; vertical lines mark selected dimensions and the horizontal line marks variance one. Right, final recovery error $s^{-1}\E\normtwo{\mp(\widehat\vz-\vz)}^2$ averaged over all 16 edits, using the bases in Figure~\ref{fig:inversion-error}. Shading and error bars give pointwise $95\%$ image-bootstrap intervals.}\label{fig:data-variance}\label{fig:recovery-error}
\end{figure}

The learned bases use $k=8$, with $s=1351$ on MS-COCO and $s=1301$ on SDP; the Fourier bases use $s=1019$ and $s=1136$. Figure~\ref{fig:data-variance} shows that data-latent variance is concentrated in low-frequency Fourier directions. The selected Fourier and learned directions have mean variance $4.00$ and $2.38$ on MS-COCO, and $3.29$ and $2.01$ on SDP. These are variances of the data latent $\vx_0$; the initial latent $\vz\sim\Normal(\zeros,\Id_d)$ has variance one in every unit direction.

The right panels of Figure~\ref{fig:recovery-error} compare final recovery error with the saved initial latent, including clean-image recovery error. Both selected subspaces have smaller per-coordinate error than the full space.

The change during inversion depends on the edit. Under 15-pixel crop--resize on MS-COCO, the Fourier perturbation decreases from $0.879$ to $0.799$, while the full-space perturbation increases from $0.702$ to $1.788$. Under 6-pixel crop--resize and translation, both selected perturbations increase, but remain below the full-space error at the start and end.

\subsection{Detection by edit}\label{app:per-edit-results}
All rows below use the mixture-calibrated thresholds from Section~\ref{sec:current-comparison}. The clean condition is excluded from averages over edits.
\input{paper_sections/experiment_tables/per_edit}
\FloatBarrier

\input{paper_sections/hstr_protocol_comparison}

\input{paper_sections/receiver_control}
\input{paper_sections/subspace_controls}

\FloatBarrier

\input{paper_sections/attack_examples}

\subsection{Complete classifier results}\label{app:classifier-results}
\paragraph{Recovered latents.}
We train ResNet-18 classifiers~\cite{resnet} to distinguish watermarked from un-watermarked images using their recovered latents, without access to the watermark key or template bank. We compare two inputs: the raw recovered latent and its Fourier power spectrum after the transformation $p\mapsto\log(1+p)$. For every method and dataset, we train with 2,000 images per class, select the training epoch on 256 validation images per class, and evaluate on 512 separate test images per class. Each configuration uses three training seeds. Appendix~\ref{app:experimental-details} gives the architecture, optimization settings, and data splits.

Table~\ref{tab:classification} shows that the three PRC methods remain close to chance, with mean AUCs from $0.488$ to $0.519$ across both datasets and input representations. Fourier-power inputs distinguish TreeRing even when raw-latent inputs do not, giving AUCs of $0.772$ on COCO and $0.790$ on SDP. The same representation gives $0.995$ and $0.988$ for RingID, and $0.970$ and $0.958$ for HSTR. GS++ remains near chance for both latent representations, with mean AUCs between $0.500$ and $0.507$.

\paragraph{Images.}
We train an RGB ResNet-18 and linear and neural classifiers on image Fourier-power features, using 2,000 training images per class and the same validation and test splits as above.

Table~\ref{tab:image-classification} shows that the RGB ResNet distinguishes RingID, with AUC $0.931$ on COCO and $0.949$ on SDP, while the learned-subspace PRC gives $0.494$ and $0.498$. HSTR gives $0.507$ and $0.666$, with substantial variation across SDP training seeds (standard deviation $0.143$). TreeRing is more distinguishable from recovered latents than from images. GS++ gives RGB AUCs of $0.486$ and $0.488$; its image Fourier classifiers also remain near chance.

\input{paper_sections/experiment_tables/classification}
\input{paper_sections/experiment_tables/image_classification}

%% file: paper_sections/experiment_tables/detection.tex
\begin{table}[htbp]\centering\small
\setlength{\tabcolsep}{3.5pt}
\begin{tabular}{lrrrrrr}\toprule
& \multicolumn{3}{c}{MS-COCO} & \multicolumn{3}{c}{SDP}\\
\cmidrule(lr){2-4}\cmidrule(lr){5-7}
Method & TPR (\%) [95\% CI] & AUC & FPR (\%) & TPR (\%) [95\% CI] & AUC & FPR (\%)\\\midrule
\GZSPRC{} & 66.6 [66.2, 67.0] & 0.859 & 0.68 & 67.3 [66.9, 67.6] & 0.858 & 1.27\\
TreeRing & 92.4 [91.9, 93.0] & 0.982 & 0.59 & 93.4 [92.8, 93.9] & 0.980 & 0.59\\
RingID & 98.9 [98.7, 99.1] & 0.999 & 1.37 & 98.3 [98.1, 98.5] & 0.997 & 0.98\\
HSTR & 68.5 [67.7, 69.4] & 0.947 & 0.88 & 72.3 [71.3, 73.3] & 0.957 & 0.88\\
GS++ & 62.1 [61.6, 62.7] & 0.814 & 0.78 & 60.3 [59.7, 60.8] & 0.799 & 0.88\\
Fourier-subspace PRC & 84.0 [83.1, 84.9] & 0.967 & 1.27 & 89.3 [88.5, 90.1] & 0.979 & 0.88\\
Learned-subspace PRC & 95.0 [94.5, 95.4] & 0.990 & 1.27 & 96.3 [96.0, 96.6] & 0.990 & 1.07\\
\bottomrule\end{tabular}
\caption{Detection on 1,024 watermarked images and 1,024 un-watermarked controls per method and dataset. TPR and AUC average 16 edits; thresholds target $1\%$ FPR. Brackets give $95\%$ confidence intervals from resampling images.} \label{tab:current-detection}
\end{table}

%% file: paper_sections/experiment_tables/classifier_summary.tex
\begin{table}[htbp]\centering\small
\begin{tabular}{lrrrrr}\toprule
& MS-COCO & \multicolumn{2}{c}{MS-COCO AUC} & \multicolumn{2}{c}{SDP AUC}\\
\cmidrule(lr){3-4}\cmidrule(lr){5-6}
Method & FID $\downarrow$ & Latent Fourier & RGB & Latent Fourier & RGB\\\midrule
\GZSPRC{} & 50.52 & $0.510 \pm 0.005$ & $0.508 \pm 0.013$ & $0.498 \pm 0.018$ & $0.505 \pm 0.002$\\
TreeRing & 49.98 & $0.772 \pm 0.006$ & $0.507 \pm 0.004$ & $0.790 \pm 0.011$ & $0.532 \pm 0.008$\\
RingID & 58.40 & $0.995 \pm 0.002$ & $0.931 \pm 0.005$ & $0.988 \pm 0.002$ & $0.949 \pm 0.005$\\
HSTR & 56.41 & $0.970 \pm 0.003$ & $0.507 \pm 0.018$ & $0.958 \pm 0.002$ & $0.666 \pm 0.143$\\
GS++ & 56.65 & $0.503 \pm 0.027$ & $0.486 \pm 0.009$ & $0.500 \pm 0.012$ & $0.488 \pm 0.034$\\
Fourier-subspace PRC & 49.83 & $0.503 \pm 0.003$ & $0.512 \pm 0.023$ & $0.488 \pm 0.016$ & $0.522 \pm 0.028$\\
Learned-subspace PRC & 49.85 & $0.491 \pm 0.021$ & $0.494 \pm 0.014$ & $0.495 \pm 0.025$ & $0.498 \pm 0.013$\\
\bottomrule\end{tabular}
\caption{MS-COCO FID (1,000 prompts) and ResNet-18 AUC without the watermark key (2,000 training and 512 test images per class). AUCs are means $\pm$ standard deviations over three seeds; chance is $0.5$.}\label{tab:classifier-summary}
\end{table}

%% file: paper_sections/experiment_tables/per_edit.tex
\begin{table}[!htbp]\centering\small
\begin{tabular}{lrrrrrrr}\toprule
Edit & \GZSPRC{} & TreeRing & RingID & HSTR & GS++ & Fourier & Learned\\\midrule
Clean & 100.0 & 100.0 & 100.0 & 100.0 & 100.0 & 100.0 & 100.0\\
\midrule
Brightness & 75.5 & 66.0 & 98.5 & 63.8 & 77.1 & 52.1 & 58.2\\
Contrast & 100.0 & 100.0 & 100.0 & 100.0 & 100.0 & 100.0 & 100.0\\
JPEG & 97.6 & 92.1 & 99.5 & 78.8 & 90.6 & 83.3 & 97.4\\
Gaussian blur & 99.9 & 100.0 & 100.0 & 100.0 & 100.0 & 100.0 & 100.0\\
Gaussian noise & 90.3 & 90.7 & 87.5 & 27.8 & 51.5 & 61.0 & 89.5\\
BM3D & 99.9 & 93.0 & 100.0 & 98.4 & 98.8 & 98.2 & 100.0\\
VAE-B & 92.9 & 87.0 & 99.2 & 77.3 & 85.8 & 78.8 & 97.8\\
VAE-C & 93.6 & 82.5 & 99.5 & 81.1 & 87.5 & 80.9 & 97.9\\
Diffusion regeneration & 100.0 & 100.0 & 99.6 & 79.5 & 98.7 & 90.2 & 83.6\\
Center crop & 100.0 & 90.1 & 100.0 & 100.0 & 100.0 & 72.1 & 100.0\\
Random crop & 100.0 & 100.0 & 100.0 & 100.0 & 100.0 & 99.5 & 100.0\\
\midrule
Crop--resize (15 px) & 0.9 & 91.3 & 99.2 & 24.7 & 1.1 & 69.9 & 96.7\\
Crop--resize (6 px) & 12.2 & 97.5 & 99.9 & 56.0 & 0.7 & 89.8 & 100.0\\
Central zoom (0.95) & 1.0 & 96.1 & 100.0 & 23.2 & 0.7 & 83.9 & 99.8\\
Smooth warp (6 px) & 1.8 & 92.8 & 99.3 & 9.2 & 1.1 & 85.0 & 98.6\\
Translation (6 px) & 0.4 & 100.0 & 100.0 & 76.3 & 0.6 & 99.5 & 100.0\\
\midrule
HSTR edit suite (mean) & 95.4 & 91.0 & 98.5 & 82.4 & 90.0 & 83.3 & 93.1\\
Five added edits (mean) & 3.2 & 95.5 & 99.7 & 37.9 & 0.8 & 85.6 & 99.0\\
All 16 edits (mean) & 66.6 & 92.4 & 98.9 & 68.5 & 62.1 & 84.0 & 95.0\\
\bottomrule\end{tabular}
\caption{Detection rate (\%) on MS-COCO, with 1,024 watermarked images per method and thresholds calibrated on the uniform 16-edit mixture. Means exclude the clean condition.}\label{tab:peredit-coco}
\end{table}
\begin{table}[!htbp]\centering\small
\begin{tabular}{lrrrrrrr}\toprule
Edit & \GZSPRC{} & TreeRing & RingID & HSTR & GS++ & Fourier & Learned\\\midrule
Clean & 100.0 & 100.0 & 100.0 & 100.0 & 100.0 & 100.0 & 100.0\\
\midrule
Brightness & 69.0 & 62.7 & 95.1 & 67.3 & 68.1 & 48.8 & 59.3\\
Contrast & 100.0 & 100.0 & 100.0 & 100.0 & 100.0 & 99.9 & 100.0\\
JPEG & 97.7 & 87.5 & 99.4 & 65.3 & 85.4 & 88.9 & 98.9\\
Gaussian blur & 100.0 & 100.0 & 100.0 & 100.0 & 100.0 & 99.9 & 100.0\\
Gaussian noise & 94.4 & 92.4 & 82.2 & 40.8 & 48.7 & 81.2 & 93.7\\
BM3D & 99.8 & 92.3 & 100.0 & 98.6 & 99.2 & 99.1 & 100.0\\
VAE-B & 94.3 & 87.4 & 98.6 & 73.2 & 79.0 & 86.5 & 98.6\\
VAE-C & 95.2 & 81.3 & 99.7 & 76.0 & 82.3 & 89.1 & 99.2\\
Diffusion regeneration & 100.0 & 99.8 & 99.0 & 76.4 & 97.2 & 93.9 & 92.4\\
Center crop & 100.0 & 94.1 & 100.0 & 100.0 & 99.7 & 80.1 & 99.9\\
Random crop & 100.0 & 100.0 & 100.0 & 100.0 & 100.0 & 99.8 & 100.0\\
\midrule
Crop--resize (15 px) & 1.3 & 98.6 & 99.3 & 43.8 & 0.3 & 80.4 & 99.3\\
Crop--resize (6 px) & 20.2 & 99.6 & 100.0 & 76.9 & 1.5 & 97.5 & 100.0\\
Central zoom (0.95) & 1.4 & 99.2 & 99.9 & 42.1 & 1.3 & 90.8 & 99.8\\
Smooth warp (6 px) & 2.6 & 99.1 & 100.0 & 22.0 & 1.2 & 93.8 & 99.4\\
Translation (6 px) & 0.9 & 100.0 & 100.0 & 74.3 & 0.7 & 99.4 & 100.0\\
\midrule
HSTR edit suite (mean) & 95.5 & 90.7 & 97.6 & 81.6 & 87.2 & 87.9 & 94.7\\
Five added edits (mean) & 5.3 & 99.3 & 99.8 & 51.8 & 1.0 & 92.4 & 99.7\\
All 16 edits (mean) & 67.3 & 93.4 & 98.3 & 72.3 & 60.3 & 89.3 & 96.3\\
\bottomrule\end{tabular}
\caption{Detection rate (\%) on SDP, with 1,024 watermarked images per method and thresholds calibrated on the uniform 16-edit mixture. Means exclude the clean condition.}\label{tab:peredit-sdp}
\end{table}

%% file: paper_sections/hstr_protocol_comparison.tex
\subsection{HSTR evaluation protocol}\label{app:hstr-protocol}
We apply HSTR's verification protocol~\cite{sfw} to 1,000 of our saved test images per dataset, with 1,000 un-watermarked controls for each condition. Verification supplies the embedded template and chooses a threshold from each condition's test ROC curve at empirical FPR below $1\%$. Averaging over clean images and the eleven released edits gives TPRs of $96.4\%$ on MS-COCO and $96.1\%$ on SDP, close to the reported $97.1\%$ and $96.3\%$.

Our presence-detection task withholds the image-specific watermark. A PRC detector receives its registered secret key, but neither the realized randomized codeword nor a pool of candidate keys or codewords to search. Template detectors likewise receive no template identity, so they search all 2,048 registered templates. We calibrate the resulting search score on separate un-watermarked images. This compares detection without supplying an image-specific reference.

\input{paper_sections/experiment_tables/hstr_protocol}

Table~\ref{tab:hstr-protocol} changes one protocol component at a time. The largest reductions come from searching the template bank and adding the five spatial edits. Their contributions depend on the order shown. The final row recovers the HSTR results in Table~\ref{tab:current-detection}.
\FloatBarrier

%% file: paper_sections/experiment_tables/hstr_protocol.tex
\begin{table}[htbp]
\centering\small
\begin{tabular}{@{}lrr@{}}
\toprule
Protocol change & MS-COCO & SDP \\
\midrule
Known template; per-condition test ROC & 96.4 & 96.1 \\
Search all 2,048 templates & 85.7 & 85.4 \\
Use one threshold from the pooled eleven-edit test ROC & 83.7 & 81.6 \\
Replace test nulls with separate calibration nulls & 83.3 & 81.7 \\
Use the finite-sample calibration rank & 83.1 & 81.2 \\
Expand calibration from eleven to sixteen edits & 83.8 & 83.2 \\
Exclude clean images from the average & 82.3 & 81.7 \\
Add the five spatial edits to the average & 68.4 & 72.4 \\
Use all 1,024 test images & 68.5 & 72.3 \\
\bottomrule
\end{tabular}
\caption{HSTR mean TPR (\%) under cumulative protocol changes. The first row averages clean images and eleven edits.}\label{tab:hstr-protocol}
\end{table}

%% file: paper_sections/receiver_control.tex
\subsection{Full-dimensional receiver control}\label{app:receiver-control}
To isolate the effect of receiver fitting, we keep \GZSPRC{}'s full-dimensional embedding, keys, generated images, and recovered latents fixed. We replace the shared variance $1.5$ in its soft decisions with coordinatewise mean squared recovery errors, estimated from the same 256-image receiver-training set and 16 equally weighted edits used by our method. The gain remains one. Each receiver is calibrated separately on the 2,000-image calibration set, targeting $1\%$ mixture FPR.

We evaluate both receivers on the same 1,024 test prompts per dataset used in Section~\ref{sec:robustness-results}, with all fitting and calibration restricted to their separate data splits. Table~\ref{tab:receiver-control} shows that fitting the receiver raises mean detection by $0.46$ percentage points on MS-COCO and $0.62$ on SDP. The resulting rates, $67.1\%$ and $67.9\%$, remain below the learned-subspace rates of $95.0\%$ and $96.3\%$ in Table~\ref{tab:current-detection}.

\input{paper_sections/experiment_tables/receiver_control}
\FloatBarrier

%% file: paper_sections/experiment_tables/receiver_control.tex
\begin{table}[!htbp]\centering\small
\begin{tabular}{lrrrr}\toprule
& \multicolumn{2}{c}{MS-COCO} & \multicolumn{2}{c}{SDP}\\
\cmidrule(lr){2-3}\cmidrule(lr){4-5}
Receiver & Detection & FPR & Detection & FPR\\\midrule
Shared variance & $66.6\;[66.2, 67.0]$ & $0.68$ & $67.3\;[66.9, 67.6]$ & $1.27$\\
Fitted variances & $67.1\;[66.7, 67.4]$ & $0.88$ & $67.9\;[67.6, 68.3]$ & $1.17$\\
\bottomrule\end{tabular}
\caption{Full-dimensional PRC detection and false-positive rates (\%). Brackets give $95\%$ source-bootstrap intervals for mean detection.}\label{tab:receiver-control}
\end{table}

%% file: paper_sections/subspace_controls.tex
\subsection{Subspace choice and dimension}\label{app:subspace-controls}
We compare random, Fourier, and learned subspaces at the same dimension to isolate the benefit of choosing stable directions. Each construction uses the same PRC parameters and the coordinatewise receiver from Appendix~\ref{app:receiver-control}, estimated in its own basis. Fourier and learned subspaces use prefixes of their fixed ordered bases, with $k=8$ for the learned basis. The random construction uses three independent Haar-distributed orthonormal frames, with nested prefixes at $s=1024$ and $s=2048$. At each dimension, the constructions share PRC keys and encoding randomness. The keys are drawn after fixing the bases and dimensions, and each detector is calibrated separately on the same 2,000 calibration images, targeting $1\%$ mixture FPR.

We evaluate all constructions on the first 256 test prompts per dataset, with the same 16 edits as in the main experiment. The learned subspace has the highest mean TPR at each matched dimension (Table~\ref{tab:matched-subspaces}). At $s=1024$, learning raises mean detection over Fourier by $12.8$ percentage points on MS-COCO and $8.4$ on SDP; the paired $95\%$ source-bootstrap intervals are $[11.2,14.5]$ and $[7.0,10.0]$. At $s=2048$, the gains are $12.6$ and $7.7$ points. Random subspaces give mean detection rates of $52.8$--$60.5\%$. The sample standard deviations across the three random frames are $0.65/0.78$ percentage points on MS-COCO and $1.45/0.34$ on SDP, for $s=1024/2048$.

\input{paper_sections/experiment_tables/matched_subspaces}

\begin{figure}[!htbp]\centering
\includegraphics[width=.92\textwidth]{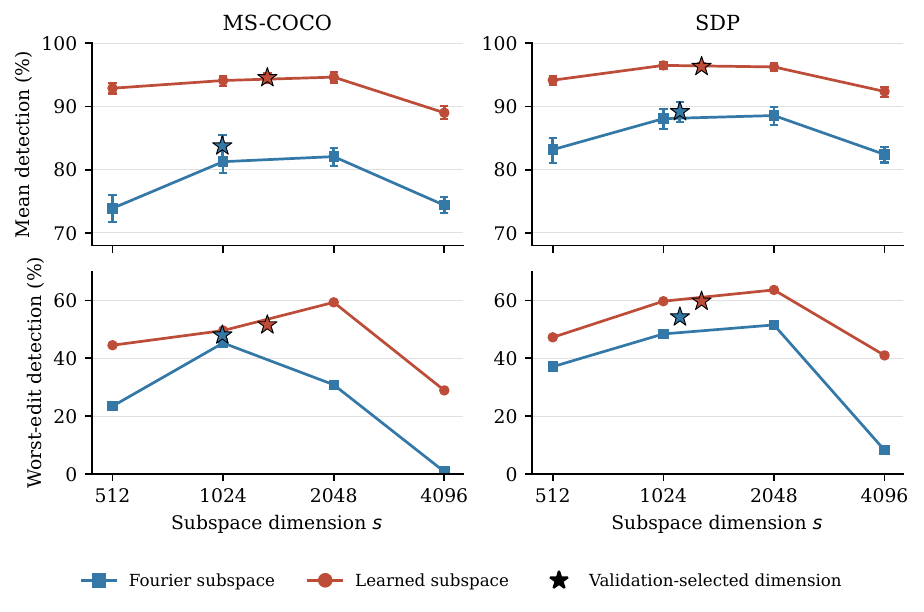}
\caption{Detection versus subspace dimension on 256 MS-COCO and 256 SDP test prompts. Top, mean TPR across 16 edits, with $95\%$ source-bootstrap intervals; bottom, the lowest per-edit TPR. Stars mark the validation-selected dimensions.}\label{fig:dimension-detection}
\end{figure}

Figure~\ref{fig:dimension-detection} varies $s$ over $512,1024,2048,4096$ while holding each ordered basis fixed. Learned-subspace detection remains high around $s=1024$--$2048$ and decreases at $s=4096$, consistent with the tradeoff in Section~\ref{sec:dimension}: additional coordinates provide more parity checks but can introduce larger recovery errors. The validation-selected dimensions lie in this high-detection range. Their plotted rates use the same 256 test prompts, retaining the Fourier deployment keys and the learned method's fresh deployment keys from the main experiment. All dimensions and bases are fixed before this comparison; the test sweep does not change the deployed construction.

\FloatBarrier

%% file: paper_sections/experiment_tables/matched_subspaces.tex
\begin{table}[!htbp]\centering\small
\begin{tabular}{lllr r}\toprule
Dataset & $s$ & Subspace & Mean TPR [95\% CI] & FPR\\\midrule
MS-COCO & 1024 & Random & $52.8$ [$ 51.4, 54.1$] & $1.43$\\
 &  & Fourier & $81.3$ [$ 79.4, 83.0$] & $0.68$\\
 &  & Learned & $94.1$ [$ 93.3, 94.9$] & $0.59$\\
\midrule
MS-COCO & 2048 & Random & $59.8$ [$ 58.8, 60.8$] & $1.37$\\
 &  & Fourier & $82.1$ [$ 80.7, 83.5$] & $0.98$\\
 &  & Learned & $94.7$ [$ 93.8, 95.4$] & $0.78$\\
\midrule
SDP & 1024 & Random & $54.6$ [$ 53.4, 55.9$] & $0.91$\\
 &  & Fourier & $88.1$ [$ 86.4, 89.6$] & $0.59$\\
 &  & Learned & $96.5$ [$ 96.0, 97.0$] & $2.15$\\
\midrule
SDP & 2048 & Random & $60.5$ [$ 59.5, 61.5$] & $1.01$\\
 &  & Fourier & $88.6$ [$ 87.1, 90.0$] & $0.98$\\
 &  & Learned & $96.3$ [$ 95.6, 96.9$] & $1.27$\\
\bottomrule\end{tabular}
\caption{Detection at matched subspace dimensions (\%). Intervals use 2,000 source-bootstrap resamples. Random-subspace rates average three frames, retaining all three in each resampled source. FPR uses 1,024 un-watermarked images per dataset.}\label{tab:matched-subspaces}
\end{table}

%% file: paper_sections/attack_examples.tex
\subsection{Image transformations}\label{app:image-examples}
\begin{figure}[!htbp]\centering
\begin{minipage}{.88\textwidth}\small
\textbf{Prompt:} ``There is a teddy bear looking outside of a window.''
\end{minipage}\par\smallskip
\includegraphics[width=.88\textwidth]{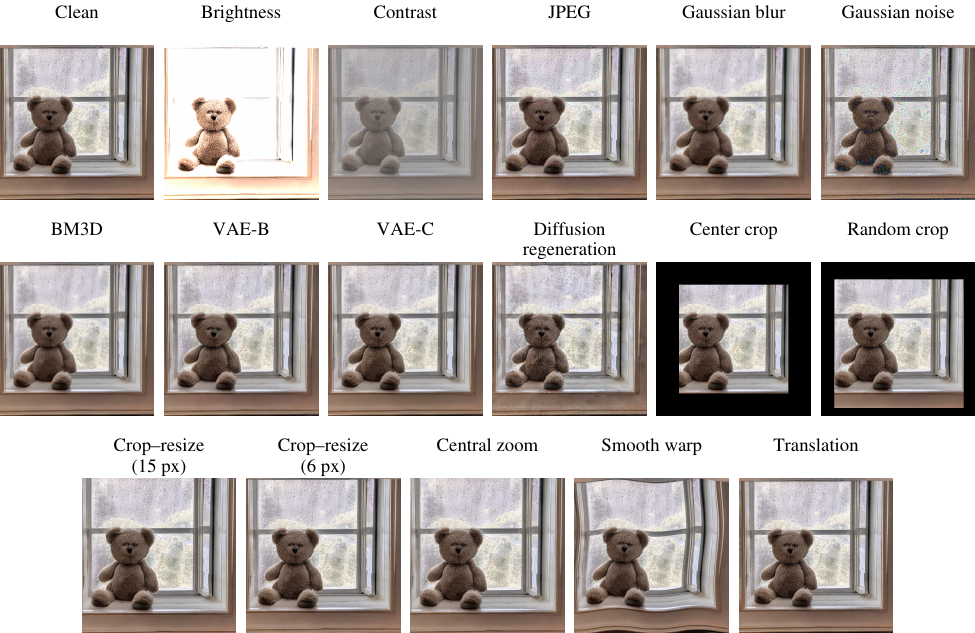}
\caption{All 16 edits of an un-watermarked MS-COCO image, with the clean image for comparison.}\label{fig:edit-gallery}
\end{figure}

\begin{figure}[!htbp]\centering
\begin{minipage}{.88\textwidth}\small
\textbf{Prompt:} ``Man in glasses has his arms raised to catch the frisbee''
\end{minipage}\par\smallskip
\includegraphics[width=.88\textwidth]{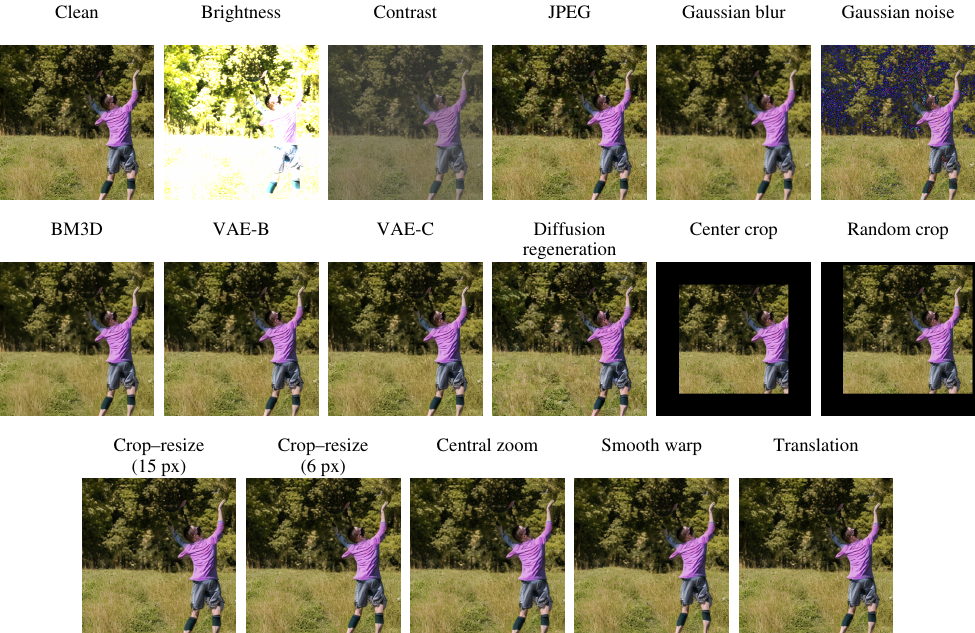}
\caption{All 16 edits of an un-watermarked MS-COCO image, with the clean image for comparison.}\label{fig:additional-edit-examples}
\end{figure}

\begin{figure}[!htbp]\centering
\begin{minipage}{.88\textwidth}\small
\textbf{Prompt:} ``A bird perched on top of a wooden wheel near plants.''
\end{minipage}\par\smallskip
\includegraphics[width=.88\textwidth]{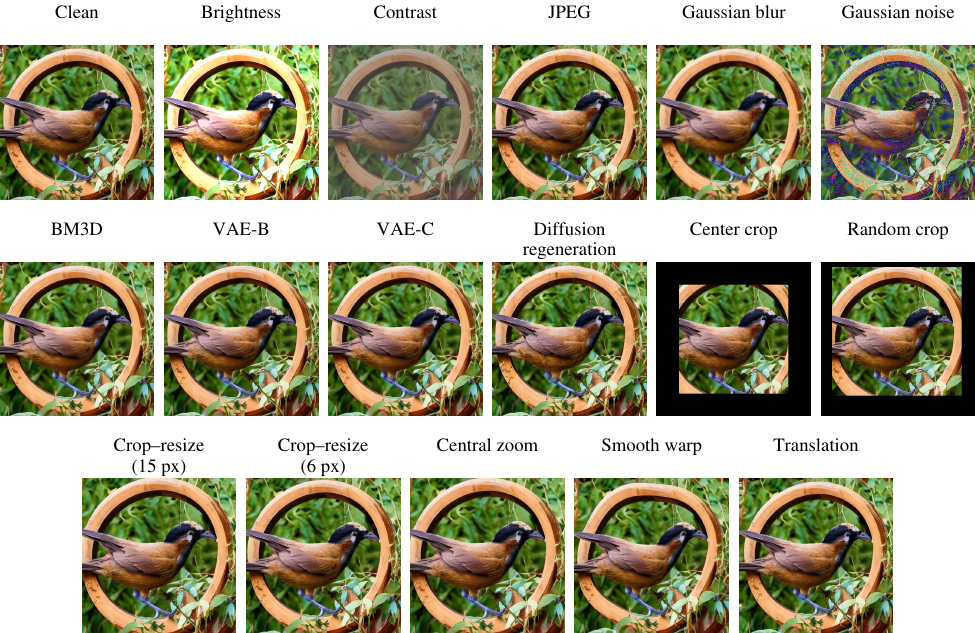}
\caption{All 16 edits of an un-watermarked MS-COCO image, with the clean image for comparison.}\label{fig:edit-gallery-bird}
\end{figure}

Figures~\ref{fig:edit-gallery}--\ref{fig:edit-gallery-bird} show the clean image and all 16 edits for three MS-COCO prompts, using the settings in Table~\ref{tab:edit-parameters}.

\FloatBarrier

%% file: paper_sections/experiment_tables/classification.tex
\begin{table}[tbp]\centering\small
\begin{tabular}{lrr}\toprule
Method & Raw latent & Fourier power\\\midrule
\multicolumn{3}{l}{\textit{MS-COCO}}\\
\GZSPRC{} & $0.508 \pm 0.016$ & $0.510 \pm 0.005$\\
TreeRing & $0.487 \pm 0.029$ & $0.772 \pm 0.006$\\
RingID & $0.815 \pm 0.024$ & $0.995 \pm 0.002$\\
HSTR & $0.825 \pm 0.035$ & $0.970 \pm 0.003$\\
GS++ & $0.507 \pm 0.011$ & $0.503 \pm 0.027$\\
Fourier-subspace PRC & $0.501 \pm 0.014$ & $0.503 \pm 0.003$\\
Learned-subspace PRC & $0.506 \pm 0.016$ & $0.491 \pm 0.021$\\
\midrule
\multicolumn{3}{l}{\textit{SDP}}\\
\GZSPRC{} & $0.519 \pm 0.038$ & $0.498 \pm 0.018$\\
TreeRing & $0.484 \pm 0.024$ & $0.790 \pm 0.011$\\
RingID & $0.797 \pm 0.028$ & $0.988 \pm 0.002$\\
HSTR & $0.799 \pm 0.013$ & $0.958 \pm 0.002$\\
GS++ & $0.503 \pm 0.033$ & $0.500 \pm 0.012$\\
Fourier-subspace PRC & $0.490 \pm 0.024$ & $0.488 \pm 0.016$\\
Learned-subspace PRC & $0.517 \pm 0.014$ & $0.495 \pm 0.025$\\
\bottomrule\end{tabular}
\caption{Recovered-latent classifier AUC with 2,000 training and 512 test images per class and dataset. Values are means $\pm$ standard deviations across three training seeds; chance AUC is $0.5$.}\label{tab:classification}
\end{table}

%% file: paper_sections/experiment_tables/image_classification.tex
\begin{table}[tbp]\centering\small
\begin{tabular}{lrrr}\toprule
Method & RGB ResNet & Fourier linear & Fourier neural\\\midrule
\multicolumn{4}{l}{\textit{MS-COCO}}\\
\GZSPRC{} & $0.508 \pm 0.013$ & $0.488$ & $0.515 \pm 0.020$\\
TreeRing & $0.507 \pm 0.004$ & $0.544$ & $0.536 \pm 0.003$\\
RingID & $0.931 \pm 0.005$ & $0.574$ & $0.574 \pm 0.005$\\
HSTR & $0.507 \pm 0.018$ & $0.502$ & $0.520 \pm 0.002$\\
GS++ & $0.486 \pm 0.009$ & $0.517$ & $0.503 \pm 0.014$\\
Fourier-subspace PRC & $0.512 \pm 0.023$ & $0.516$ & $0.518 \pm 0.012$\\
Learned-subspace PRC & $0.494 \pm 0.014$ & $0.509$ & $0.480 \pm 0.008$\\
\midrule
\multicolumn{4}{l}{\textit{SDP}}\\
\GZSPRC{} & $0.505 \pm 0.002$ & $0.476$ & $0.509 \pm 0.002$\\
TreeRing & $0.532 \pm 0.008$ & $0.554$ & $0.567 \pm 0.011$\\
RingID & $0.949 \pm 0.005$ & $0.619$ & $0.615 \pm 0.006$\\
HSTR & $0.666 \pm 0.143$ & $0.544$ & $0.552 \pm 0.006$\\
GS++ & $0.488 \pm 0.034$ & $0.471$ & $0.502 \pm 0.013$\\
Fourier-subspace PRC & $0.522 \pm 0.028$ & $0.517$ & $0.527 \pm 0.003$\\
Learned-subspace PRC & $0.498 \pm 0.013$ & $0.458$ & $0.477 \pm 0.005$\\
\bottomrule\end{tabular}
\caption{Image-classifier AUC with 2,000 training and 512 test images per class. Neural results are means $\pm$ standard deviations across three training seeds.}\label{tab:image-classification}
\end{table}

%% file: paper_sections/related_work_appendix.tex
\section{Further related work}\label{app:related-work}
\paragraph{Where the watermark is embedded.}
Image watermarking can be viewed as communication through an image transformation channel. Cox et~al.~\cite{cox1997} embed a weak spread-spectrum signal in perceptually significant spectral components. Learned methods jointly train an encoder and decoder. HiDDeN~\cite{hidden} targets image distortions, StegaStamp~\cite{stegastamp} includes printing and photography, and Watermark Anything~\cite{wam} marks images after generation. Access to a generator permits embedding during generation. Stable Signature~\cite{stablesignature} fine-tunes the latent decoder, while Tree-Ring~\cite{tree} places a Fourier pattern in the initial latent and recovers it by inversion. Our construction also uses the initial latent without training an image encoder or changing the generator's weights.

\paragraph{Distortion-free watermarks and undetectability.}
The embedding location affects the output distribution as well as detection. RingID~\cite{ring} identifies a distribution shift contributing to Tree-Ring's detection performance. Hermitian-symmetric watermarking~\cite{sfw} improves Fourier consistency and generation quality, while Gaussian Shading~\cite{shade} targets distortion-free watermarking through latent sampling. Pseudorandom codes~\cite{prccodes} and the image construction of Gunn et~al.~\cite{prc} address the stronger requirement of computational undetectability across repeated outputs. We use their coding and security framework but learn a subspace from recovery errors and embed a PRC codeword there. The use of frequency structure follows Tree-Ring and subsequent Fourier constructions~\cite{tree,ring,sfw}.

\paragraph{Concrete PRC security.}
Recent work studies the security of practical PRC implementations. Lister~\cite{prcplus} examines key expansion and forgery resistance, while Wang et~al.~\cite{prccryptanalysis} give concrete attacks on LDPC-based PRCs. Our computational guarantee is conditional on PRC pseudorandomness; the classifier experiments measure distinguishability at the implemented parameters.

\paragraph{Editing and inversion.}
Zhao et~al.~\cite{regeneration} show that regeneration can remove the pixel-level watermarks they study. WAVES~\cite{waves} evaluates conventional, regeneration, and adversarial attacks jointly with post-attack image quality. For PRC watermarks, Francati et~al.~\cite{codinglimits} find that crop--resize changes roughly half of the recovered latent signs and prevents codeword decoding. Our experiments separately measure watermark detection, using recovery errors after editing to choose the subspace. Other methods improve recovery by correcting geometry or changing the sampling rule. AnchorMark~\cite{anchor} embeds an anchor to estimate and correct rotation during extraction. T2SMark~\cite{tts} uses tail-truncated sampling to improve sign reliability and session randomization to maintain sampling diversity.